\pdfoutput=1
\documentclass[11pt]{article}
\usepackage{graphicx} % Required for inserting images
\usepackage{diagbox}
\usepackage{authblk}
\makeatletter
\renewcommand\AB@authnote[1]{\textsuperscript{#1}\hspace{5pt}}

\makeatother
\usepackage{hyperref}
\usepackage{algorithm}
\usepackage{algpseudocode}
\usepackage{notation-2}
\usepackage{arxiv-2}
\usepackage{amssymb}
\usepackage{mathrsfs}
\usepackage{float}
\usepackage{setspace}
\usepackage{lmodern}

\renewcommand{\tilde}[1]{\widetilde{#1}}

\renewcommand{\hat}[1]{\widehat{#1}}

\title{\normalfont
    \makebox[\linewidth][c]{%
        Optimal Ex-Post Monotone Allocation in Adversarial Multi-Armed Bandits%
    }%
}
\DeclareRobustCommand{\paperAuthors}{%
    \normalfont\large
    \setstretch{1}
    \begin{tabular}{@{}c@{\hspace{7em}}c@{}}
        Haichen Hu & David Simchi-Levi \\
        MIT & MIT \\
        \texttt{huhc@mit.edu} & \texttt{dslevi@mit.edu}
    \end{tabular}%
}

\author{\paperAuthors}
\begin{document}
\maketitle
\singlespacing

\begin{abstract}
We study adversarial multi-armed bandits with an ex-post
monotonicity constraint motivated by truthful mechanism design
in online advertising. Each arm is associated with a fixed
bid, and the learner seeks to maximize its cumulative
bid-weighted reward subject to the constraint that increasing
an arm's bid cannot decrease its expected cumulative raw
reward for any fixed reward realization and other bids.
We propose \textsc{MonoFTRL}, a Follow-the-Regularized-Leader-based
algorithm that combines a novel randomized
importance-weighted reward estimator with a modified Tsallis
regularizer. The estimator allows us to characterize how
changes in an arm's bid affect subsequent allocation
decisions, while the modified regularizer controls the
sensitivity of arm selection probabilities to changes in
the estimated rewards. For any number of arms \(k\geq 2\)
and time horizon \(T\geq 1\), \textsc{MonoFTRL} achieves
a worst-case regret of \(O(\sqrt{kT\log(2k)})\) while
satisfying ex-post monotonicity over every prefix of the
horizon. Our regret bound is optimal in \(T\) and minimax
optimal up to a factor of \(\sqrt{\log(2k)}\),
thereby resolving the open problem posed by \citet{slivkins}
for adversarial rewards.
\end{abstract}
\noindent\textbf{Keywords:} Adversarial bandits,
ex-post monotonicity, truthful mechanism design, online advertising.
\section{Introduction}
\label{sec:introduction}

Multi-armed bandits
\citep{auer2002finite,auer,li2010contextual,tsallis,hu2025contextual}
and reinforcement learning
\citep{azar2017minimax,xu2018dispatch,jin2020linear,qian2024offline,hu2026double,hu2026sobolev}
are widely used in applications ranging from personalized news
recommendation to ride dispatch and have motivated extensive
theoretical research on sequential decision making. In practice, bandit algorithms must often satisfy a variety
of constraints, including resource budgets
\citep{badanidiyuru2014resourceful,badanidiyuru2018knapsacks},
limits on switching between arms \citep{simchilevi2019switching},
fairness requirements \citep{joseph2016fairness}, and safety
constraints
\citep{amani2019safety,pacchiano2021stochastic,pacchiano2025contextual,hu2025eluder}.
In online markets, an additional constraint arises when the
agents competing for an allocation can influence the learner's
decisions through their bids.

Consider a platform that repeatedly allocates a single ad slot
among advertisers who each submit a bid per click
\citep{devanur2009price,bss}. The platform observes clicks only
on the ads it displays and uses this feedback to guide future
allocations. For truthful bidding to be optimal for every
possible realization of clicks, raising an advertiser's bid
must never reduce her expected cumulative number of clicks,
holding the other bids fixed. This requirement is subtle
because a higher bid changes what the platform can learn.
For example, a higher bid may win an advertiser an early
impression that generates no click. In response, the platform
may display a competing ad to a later user who would have
clicked on the advertiser's ad.

Motivated by this incentive constraint, \citet{slivkins}
formulated the problem of \emph{monotone multi-armed bandit
allocation}. Each arm has a fixed bid. In each round, the
learner observes only the raw reward of the selected arm and
earns that reward multiplied by the arm's bid. In the advertising
example, the raw reward is a click indicator, and under truthful
bidding, the bid-weighted reward equals the social welfare
generated by the impression. An allocation rule
is \emph{ex-post monotone} if, for every fixed reward table and
every fixed profile of the other bids, an arm's expected
cumulative raw reward is nondecreasing in its own bid.

For stochastic rewards, \citet{bks} designed an ex-post monotone
allocation rule with regret \(O(\sqrt{kT\log T})\), where \(k\)
is the number of arms and \(T\) is the number of rounds.
For adversarial rewards, \citet{bss} obtained a regret bound
of \(O((k\log k)^{1/3}T^{2/3})\) by separating exploration
from exploitation and choosing arms and learning independently of
the bids in exploration rounds. However, in classical adversarial bandits, the minimax regret lower bound is \(\Omega(\min\{T,\sqrt{kT}\})\) \citep{auer}.
In a recent manuscript, \citet{omar} showed
that for $k=2$, a suitably tuned EXP3 with
uniform exploration is ex-post monotone and achieves
\(O(\sqrt{T})\) regret. However, for general \(k\), the following question by
\citet{slivkins} and \citet{babaioff2010truthful} remains open:
\begin{quote}
\emph{For general $k$ arms, can an ex-post monotone
bandit algorithm achieve \(\widetilde O(\sqrt{T})\)
regret when an
adversary chooses the rewards in advance?}
\end{quote}
We resolve the open problem posed by \citet{slivkins} for
adversarial rewards by introducing \textsc{MonoFTRL}.
For any \(k\geq 2\) and \(T\geq 1\), \textsc{MonoFTRL}
achieves a worst-case regret of \(O(\sqrt{kT\log(2k)})\)
while satisfying ex-post monotonicity over every prefix
of the horizon. Our regret bound is optimal in \(T\) and
minimax optimal up to a factor of \(\sqrt{\log(2k)}\) compared with the lower bound established by
\citet{auer}.
To achieve both guarantees, we introduce a randomized
importance-weighted reward estimator that allows us to
characterize how changes in an arm's bid affect subsequent
allocation decisions. We then incorporate this estimator
into a Follow-the-Regularized-Leader (FTRL) algorithm with
a modified Tsallis regularizer designed to control the
sensitivity of arm selection probabilities to changes in
the estimated rewards. Together, these two designs enable
the learner to utilize feedback from both exploration and
exploitation while preserving ex-post monotonicity.
\section{Literature Review}
\label{sec:related-work}

\paragraph{Truthful Mechanisms for Online Advertising.}
A fundamental challenge in designing truthful mechanisms for
online advertising arises from the limited feedback available
to the platform. The classical payment characterization for
single-parameter mechanisms requires evaluating the allocations
an agent would receive at lower bids
\citep{myerson1981optimal,archer2001truthful}.
In online advertising, such counterfactual allocations may
depend on clicks that the platform never observes.
This information constraint has motivated research on the
characterization of truthful bandit mechanisms and the design
of randomized payment rules \citep{bss,bks}.

A related line of research studies the economic cost of
learning click rates in terms of platform revenue
\citep{devanur2009price,feng2023improved,zhang2024online}
and social welfare in more general auction formats, including
multi-slot and two-stage auctions
\citep{gatti2015truthful,li2024truthful}.
The interaction between strategic reporting and learning
also arises when the platform procures services. In such
settings, providers' reported costs influence which providers
are selected and what the platform learns
about their service quality
\citep{patra2026truthful,chen2026contextual}.

\paragraph{Monotone Multi-Armed Bandit Allocations.}
Most closely related to our work is the monotone bandit
allocation problem formulated by \citet{slivkins}.
The central difficulty is that changing an arm's bid affects
both its current allocation and the feedback available for
future decisions. Early work addresses this difficulty by
restricting the observations used for learning to those
obtained through bid-independent exploration
\citep{bss,bks}.

Subsequent research has primarily focused on stochastic
environments, allowing for adversarial corruption of feedback
and contextual variation in click-through rates
\citep{abernethy2020bridging,abhishek2020designing}.
Other work considers a relaxed regret criterion that
disregards sufficiently small welfare losses
\citep{padmanabhan2022dominant}.

For adversarial rewards, \citet{omar} develops a coupling
argument that exploits the fact that, for two arms, the
selection probability of one arm determines that
of the other and solves the problem. Nevertheless, as discussed in \citet{omar}, extending this approach to general $k$ faces serious cross-arm spillover obstruction. Our work addresses the general \(k\)-arm setting by
characterizing how a change in one arm's bid affects the
subsequent allocation decisions across all arms.
Table~\ref{tab:monotone-allocations} summarizes the comparison of regret guarantees.
\begin{table}[htbp]
\centering
\caption{Regret bounds for ex-post monotone bandit allocation rules.}
\label{tab:monotone-allocations}
\small
\setlength{\tabcolsep}{3pt}
\renewcommand{\arraystretch}{1.22}
\begin{tabular*}{\linewidth}{@{\extracolsep{\fill}}llcc@{}}
\toprule
Reference & Rewards & Arms & Regret bound \\
\midrule
\citet{bss} & Adversarial bandits & Any \(k\)
& \(O((k\log k)^{1/3}T^{2/3})\) \\
\citet{bks} & Stochastic bandits & Any \(k\)
& \(O(\sqrt{kT\log T})\) \\
\citet{abhishek2020designing}\({}^{*}\) & Linear bandits & Any \(k\)
& \(O(k^2\sqrt{dT\log T})\) \\
\citet{omar}\({}^{\ddagger}\) & Adversarial & \(k=2\)
& \(O(\sqrt{T})\) \\
\midrule
\textbf{This work} & Adversarial & Any \(k\)
& \(O(\sqrt{kT\log(2k)})\) \\
\bottomrule
\end{tabular*}
\par\smallskip
\begin{minipage}{\linewidth}
\footnotesize
The adversarial bounds compare with the best fixed arm in hindsight.
The stochastic bounds use the arm with the highest expected
bid-weighted reward as the benchmark.\par
\({}^{*}\) The high-probability bound uses the best arm in expectation
for each \(d\)-dimensional context.\par
\({}^{\ddagger}\) GitHub manuscript.
\end{minipage}
\end{table}

\paragraph{Importance Weighting and Regularization.}
Our algorithm draws on importance weighting in bandit
learning and adaptive experiments
\citep{auer,neu2016importance,simchilevi2023experimental},
as well as regularization techniques for controlling the
stability of online learning algorithms
\citep{wei,abernethy2019online,tsallis,ao2025riemannian}.
We adapt these techniques to control the cumulative effect
of a bid change on future allocations.

\section{Problem Setup}
\label{sec:setup}

\subsection{Motivating Example: Online Advertising Mechanism Design}
\label{sec:advertising-mechanism}

Consider an advertiser competing with \(k-1\) other advertisers for a single ad slot on an online platform over \(T\) rounds. Each advertiser \(i\in[k]\) has a private valuation \(v_i\in[0,1]\) per click. Before the first round, the platform publicly announces and commits to a mechanism \(\mathcal M=(A,P)\) consisting of an allocation rule \(A=(A_t)_{t=1}^T\) and a pricing rule \(P=(P_t)_{t=1}^T\). Given the announced mechanism, each advertiser \(i\) submits a bid \(b_i\in[0,1]\) representing her reported valuation per click. The resulting bid profile \(b=(b_1,\ldots,b_k)\) remains fixed throughout the \(T\) rounds.

In each round \(t\), a user arrives at the platform. Let \(c_{t,i}\in\{0,1\}\) indicate whether the user would click on advertiser \(i\)'s ad if it were displayed. The entire click table \(c=(c_{t,i})_{t\in[T],i\in[k]}\) is fixed in advance and unknown to the platform. Let \(H_t\) denote the platform's history through round
\(t\), including all previously displayed ads, their
observed click outcomes, and all internal randomness
generated by the platform through round \(t\).
Let \(\mathcal H_t\) denote the space of all possible
histories, with \(H_0=\varnothing\).
Based on the submitted bids and its history, the platform
selects an ad according to the allocation rule
\[
A_t:[0,1]^k\times\mathcal H_{t-1}
\longrightarrow\Delta_k,
\]
where \(\Delta_k=\{u\in[0,1]^k:\sum_{i=1}^k u_i=1\}\)
denotes the probability simplex.
Specifically, the platform draws an advertiser
\(I_t\sim A_t(b,H_{t-1})\) and displays her ad.
The platform then observes only \(c_{t,I_t}\)
and updates its history to \(H_t\).

Following the observation of the click outcome, the platform determines how much each advertiser must pay to the platform in round \(t\) according to the pricing rule $P_t:[0,1]^k\times\mathcal H_t
\longrightarrow\mathbb R^k$.
The \(i\)-th component of \(P_t(b,H_t)\) is the amount
advertiser \(i\) pays to the platform in round \(t\).
After \(T\) rounds, her total payment is
\(\sum_{t=1}^T [P_t(b,H_t)]_i\).

An advertiser's bid influences both the number of clicks she receives and the amount she pays over the course of the interaction. Given a bid profile \(b\) and a click table \(c\), let
\[
R_{i,T}(A;b,c)
=
\EE_A\left[
\sum_{t=1}^T c_{t,i}\one_{\{I_t=i\}}
\right].
\]
denote advertiser \(i\)'s expected cumulative number of clicks, and let
\[
\Pi_{i,T}(\mathcal M;b,c)
=
\EE_{\mathcal M}\left[
\sum_{t=1}^T [P_t(b,H_t)]_i
\right].
\]
denote her expected total payment. An advertiser with valuation \(v_i\) chooses her bid to maximize her expected utility, $U_i(v_i;b,c)
=
v_iR_{i,T}(A;b,c)
-
\Pi_{i,T}(\mathcal M;b,c)$.

In reality, online platforms compete with one another for
advertisers' budgets. A platform that extracts a large
fraction of the value generated by clicks may leave
advertisers with little incentive to continue advertising
on the platform. Consequently, a platform concerned solely
with its long-term revenue must balance the revenue it
collects from current advertisers against its ability to
retain existing advertisers and attract new ones
\citep{bachrach2014optimising}. Motivated by this consideration,
we study a platform that seeks to maximize expected social
welfare over the \(T\) rounds, as in the seminal work of
\citet{bss}. Social welfare is defined as the sum of the
platform's revenue and the advertisers' utilities
\citep{bergemann2017first,roughgarden2017price}. In this paper, we have the following property.
\begin{proposition}
\label{prop:social-welfare}
For any mechanism \(\mathcal M=(A,P)\), valuation profile \(v\in[0,1]^k\), bid profile \(b\in[0,1]^k\), and click table \(c\in\{0,1\}^{T\times k}\), the expected social welfare over the \(T\) rounds equals the expected total value that advertisers derive from the clicks they receive. Specifically,
\[
\operatorname{SW}(\mathcal M;v,b,c)
=
\sum_{i=1}^k v_i R_{i,T}(A;b,c)
=
\EE_A\left[\sum_{t=1}^T v_{I_t}c_{t,I_t}\right].
\]
\end{proposition}

To maximize social welfare, the platform needs to assess how much each advertiser values a click. Since these valuations are private information, the platform relies on the bids submitted by advertisers when making allocation decisions. However, an advertiser may benefit from misreporting her valuation. For instance, she may have an incentive to understate her valuation if the resulting reduction in her expected payment exceeds the value of the clicks she forgoes. The platform, therefore, seeks to design a mechanism that incentivizes each advertiser to report her valuation truthfully, regardless of the bids submitted by the other advertisers.

\begin{definition}[Truthfulness]
\label{def:truthfulness}
A mechanism \(\mathcal M=(A,P)\) is truthful if, for every advertiser \(i\in[k]\), every valuation \(v_i\in[0,1]\), every bid profile \(b_{-i}\in[0,1]^{k-1}\) of the other advertisers, and every click table \(c\in\{0,1\}^{T\times k}\),
\[
U_i\big(v_i;(v_i,b_{-i}),c\big)
\ge
U_i\big(v_i;(b_i,b_{-i}),c\big)
\]
for all \(b_i\in[0,1]\), where the expectation is taken over the internal randomization of the mechanism.
\end{definition}

To understand how truthfulness restricts the platform's
decisions, consider two possible valuations per click
for the same advertiser. Suppose that a lower bid
generates more expected clicks than a higher bid.
If the advertiser is willing to pay for these additional
clicks by submitting the lower bid at the lower valuation,
then she has an even stronger incentive to do so at the
higher valuation. Indeed, she derives greater value from
each additional click while facing the same difference
in expected payments. Consequently, no pricing rule can
induce her to bid truthfully at both valuations.
This observation leads to the following necessary
condition on the allocation rule.

\begin{proposition}
\label{prop:truthfulness-monotonicity}
If a mechanism \(\mathcal M=(A,P)\) is truthful, then
its allocation rule \(A\) is ex-post monotone. That is,
for every advertiser \(i\in[k]\), every fixed click
table \(c\in\{0,1\}^{T\times k}\), and any two bid
profiles \(b,b'\in[0,1]^k\) satisfying
\(b_{-i}=b'_{-i}\) and \(b_i\leq b'_i\),
\[
R_{i,T}(A;b,c)
\le
R_{i,T}(A;b',c).
\]
\end{proposition}

Proposition~\ref{prop:truthfulness-monotonicity} establishes
that ex-post monotonicity is necessary for truthful bidding.
A natural question is whether the platform can focus solely
on designing an ex-post monotone allocation rule without
compromising expected social welfare. Building on the
payment transformation of \citet{bks}, we establish the
following proposition.

\begin{proposition}
\label{cor:optimal-welfare}
The following statements hold.
\begin{enumerate}
    \item[(i)] For every truthful mechanism
    \(\mathcal M\), there exists an ex-post monotone
    allocation rule \(A\) such that $\operatorname{SW}(\mathcal M;v,v,c)=
    \sum_{i=1}^k v_i R_{i,T}(A;v,c)$.

    \item[(ii)] For every ex-post monotone allocation
    rule \(A\) and every \(\epsilon>0\), there exists
    a truthful mechanism \(\widetilde{\mathcal M}\)
    such that $\left|
    \operatorname{SW}(\widetilde{\mathcal M};v,v,c)
    -
    \sum_{i=1}^k v_i R_{i,T}(A;v,c)
    \right|
    <\epsilon$.
\end{enumerate}
Both guarantees hold uniformly over all
\(v\in[0,1]^k\) and \(c\in\{0,1\}^{T\times k}\).
\end{proposition}

Proposition~\ref{cor:optimal-welfare} allows us to focus
solely on designing an ex-post monotone allocation rule
with an arbitrarily small loss in expected social welfare.
In the next subsection, we show that the resulting online
advertising problem is precisely the binary-reward case
of the adversarial multi-armed bandit problem with an
ex-post monotonicity constraint posed as an open problem
by \citet{slivkins}.

\subsection{Adversarial Multi-Armed Bandits with Monotonicity Constraints}
\label{sec:bandit-formulation}

Following \citet{slivkins}, we consider an adversarial
multi-armed bandit problem with \(k\) arms and a time
horizon of \(T\) rounds. Each arm \(i\in[k]\) is associated
with a fixed bid \(b_i\in[0,1]\). Before the interaction
begins, an oblivious adversary fixes a reward table
\(r=(r_{t,i})_{t\in[T],i\in[k]}\in[0,1]^{T\times k}\),
where \(r_{t,i}\) denotes the raw reward of arm \(i\)
in round \(t\). The learner observes the entire bid
profile \(b\) before the first round but has no prior
knowledge of the reward table \(r\).

A policy \(\pi=(\pi_t)_{t=1}^T\) is a sequence of mappings $\pi_t:[0,1]^k\times\mathcal H_{t-1}
\longrightarrow\Delta_k$, where \(\mathcal H_t\) denotes the space of all possible
histories through round \(t\). The history \(H_t\)
includes the previously selected arms, their observed
raw rewards, and all internal random draws made by the
learner through round \(t\), with \(H_0=\varnothing\).

Let \((\cF_t)_{t=1}^{T+1}\) denote the filtration defined
by \(\cF_t=\sigma(b,H_{t-1})\), representing the information
available to the learner before round \(t\).
Throughout the paper, we write
\(\EE_t[\cdot]=\EE[\cdot\mid\cF_t]\) and
\(\PP_t(\cdot)=\PP(\cdot\mid\cF_t)\).
In each round \(t\in[T]\), the learner selects an arm
\(I_t\in[k]\) according to
\[
\PP_t(I_t=i)=\pi_t(i\mid b,H_{t-1}),
\ \forall i\in[k].
\]
The learner then observes the raw reward
\(r_{t,I_t}\) and receives a
bid-weighted reward \(b_{I_t}r_{t,I_t}\).

The monotonicity constraint concerns the cumulative
raw reward collected from each arm. For every
\(i\in[k]\) and \(n\in[T]\), we define the expected
allocation to arm \(i\) through round \(n\) as
\begin{equation}
\label{eq:allocation}
R_{i,n}(\pi;b,r)
=
\EE_\pi\left[
\sum_{t=1}^n r_{t,i}\one_{\{I_t=i\}}
\right].
\end{equation}

\begin{definition}[Ex-Post Monotonicity]
\label{def:mono}
A policy \(\pi\) is ex-post monotone if, for every
arm \(i\in[k]\), every reward table
\(r\in[0,1]^{T\times k}\), and any bid profiles
\(b,b'\in[0,1]^k\) satisfying \(b_{-i}=b'_{-i}\)
and \(b_i\leq b'_i\),
\[
R_{i,T}(\pi;b,r)
\leq
R_{i,T}(\pi;b',r).
\]
\end{definition}

The term \emph{ex-post} emphasizes that increasing
an arm's bid while holding all other bids fixed cannot
decrease its expected allocation for any fixed reward
table, where the expectation is taken solely over the
internal randomization of the policy.

The learner seeks to maximize its expected cumulative
bid-weighted reward, subject to the ex-post monotonicity
constraint. Formally, we have the following
constrained online learning problem.
\begin{equation}
\label{eq:monotone-bandit}
\begin{aligned}
\underset{\pi}{\operatorname{maximize}}
\  &
\EE_{\pi}\left[\sum_{t=1}^T b_{I_t}r_{t,I_t}\right]
=
\sum_{i=1}^k b_i R_{i,T}(\pi;b,r)\\
\operatorname{subject\ to}
\  &
R_{i,T}(\pi;b,r)
\leq
R_{i,T}(\pi;b',r),\ \forall i\in[k],\ \forall r\in[0,1]^{T\times k},\\
&\forall b,b'\in[0,1]^k
\text{ such that }
b_{-i}=b'_{-i},\ b_i\leq b'_i.
\end{aligned}
\end{equation}

Since the reward table is unknown to the learner
and only the reward of the selected arm is observed
in each round, we evaluate the performance of a policy
relative to the optimal fixed policy in hindsight,
following the classical adversarial bandit literature
\citep{auer}. For any bid profile \(b\) and reward
table \(r\), the optimal fixed policy selects arm
\[
i^*\in\arg\max_{i\in[k]}
\sum_{t=1}^T b_i r_{t,i}
\]
in every round. The regret of a policy \(\pi\) over
\(T\) rounds is defined as
\[
\operatorname{Reg}_T(\pi;b,r)
:=
\sum_{t=1}^T b_{i^*}r_{t,i^*}
-
\EE_{\pi}\left[
\sum_{t=1}^T b_{I_t}r_{t,I_t}
\right],
\]
and its worst-case regret is $\operatorname{Reg}_T(\pi)
:=
\sup_{\substack{b\in[0,1]^k\\
r\in[0,1]^{T\times k}}}
\operatorname{Reg}_T(\pi;b,r)$.

A policy with sublinear worst-case regret ensures
that its average reward per round approaches or
exceeds that of the optimal fixed policy as \(T\)
grows. In classical adversarial multi-armed bandits,
algorithms such as EXP3 achieve
\(\widetilde O(\sqrt{T})\) regret for fixed \(k\)
\citep{auer}. Whether the same regret rate is
achievable under the additional constraint of
ex-post monotonicity is precisely the open problem
posed by \citet{slivkins}.

\paragraph{Application to Online Advertising.}
We now show how the online advertising problem in
Section~\ref{sec:advertising-mechanism} fits into
this framework. The platform acts as the learner,
each advertiser corresponds to an arm, and the
raw reward table is the click table,
i.e., \(r_{t,i}=c_{t,i}\) for every \(t\in[T]\)
and \(i\in[k]\).

Consider a truthful mechanism \(\mathcal M=(A,P)\)
and let \(\pi=A\). Since \(R_{i,T}(\pi;b,c)\)
is advertiser \(i\)'s expected cumulative number
of clicks, the necessary condition for truthfulness
in Proposition~\ref{prop:truthfulness-monotonicity}
coincides with the ex-post monotonicity constraint
in Definition~\ref{def:mono} with binary
reward tables.
Under truthful bidding, \(b_i=v_i\) for every
\(i\in[k]\). By Proposition~\ref{prop:social-welfare},
the learner's expected cumulative bid-weighted reward
equals the platform's expected social welfare,
\[
\EE_\pi[\sum_{t=1}^T b_{I_t}r_{t,I_t}]
=
\EE_A[\sum_{t=1}^T v_{I_t}c_{t,I_t}]
=
\operatorname{SW}(\mathcal M;v,v,c).
\]
Consequently, the regret admits the following
economic interpretation.
\[
\operatorname{Reg}_T(\pi;v,c)
=
\max_{i\in[k]}\sum_{t=1}^T v_i c_{t,i}
-
\operatorname{SW}(\mathcal M;v,v,c).
\]
It measures the difference between the social welfare
generated by displaying the best fixed ad in hindsight
to all \(T\) users and the expected social welfare
generated by the mechanism.

\section{The \textsc{MonoFTRL} Algorithm}\label{sec:algo}
In this section, we present \textsc{MonoFTRL}, a Follow-the-Regularized-Leader (FTRL)-based 
algorithm for adversarial bandits with ex-post
monotonicity constraints. We use $\pi^\dagger$ to denote this allocation policy. The algorithm consists of two key
components, a randomized importance-weighted reward estimator
and a regularized arm selection rule based on a modified
Tsallis regularizer. We first explain the intuition behind
these two components and then describe them in detail.

To understand the difficulty of achieving ex-post monotonicity, 
consider again the online advertising example. Suppose the 
platform maintains a score for each advertiser based on her 
estimated cumulative bid-weighted reward and displays ads with 
higher scores more frequently. Under standard importance 
weighting, a click on advertiser \(i\)'s ad in round \(t\) 
contributes \(b_i/q_{t,i}\) to her estimated cumulative reward, 
where \(q_{t,i}\) denotes the probability of displaying her ad. 
While a higher bid directly increases this contribution, it may 
also increase her future display probabilities, thereby reducing 
the weight assigned to subsequent clicks. This feedback effect 
makes it difficult to determine how an increase in her bid 
affects her expected cumulative number of clicks.

To address this challenge, we introduce additional randomness 
into the importance-weighted reward estimator. Our construction 
preserves the unbiasedness of the estimator and allows us to 
characterize the propagation of score perturbations through a 
martingale. However, controlling the fluctuations of this 
martingale presents a second challenge. In particular, a single 
click on a rarely displayed ad can lead to a substantial score 
update due to its large importance weight. We therefore design 
a modified Tsallis regularizer that makes the selection 
probabilities of infrequently selected arms less sensitive to 
changes in their scores. Together, these two designs enable us 
to achieve ex-post monotonicity while retaining a regret bound 
of \(O(\sqrt{kT\log(2k)})\).

\subsection{Randomized Importance-Weighted Reward Estimation}
\label{sec:reward-estimation}

We begin by addressing the feedback effect discussed 
above. Let $q_{t,i}=\pi_t^\dagger(i\mid b,H_{t-1})>0$ denote the conditional probability that \textsc{MonoFTRL}
selects arm \(i\) in round \(t\). Under 
standard importance weighting, upon selecting arm \(i\), the 
learner estimates its bid-weighted reward by \(b_i r_{t,i}/q_{t,i}\). 
Our key idea is to randomize the magnitude of this estimate 
while preserving its conditional expectation.

Specifically, after selecting arm \(I_t\) and observing
 \(r_{t,I_t}\), the learner draws
\(V_t\sim\operatorname{Unif}[0,1]\) independently of
\(I_t\) and \(\cF_t\). The learner then constructs the
randomized importance-weighted reward estimator
\(\widehat g_t=(\widehat g_{t,1},\ldots,\widehat g_{t,k})
\in\RR^k\), whose coordinates are given by
\begin{equation}
\label{eq:randomized-estimator}
\widehat g_{t,i}
=
\frac{2V_t b_i r_{t,i}}{q_{t,i}}\one_{\{I_t=i\}},
\  i\in[k].
\end{equation}
Conditional on \(\cF_t\) and \(I_t=i\), the resulting estimate is
uniformly distributed over the interval 
\([0,2b_i r_{t,i}/q_{t,i}]\), whose midpoint coincides with the 
standard importance-weighted estimate.

\begin{lemma}
\label{lem:randomized-estimator}
For every \(t\in[T]\) and \(i\in[k]\), the estimator defined 
in \eqref{eq:randomized-estimator} satisfies
\[
\EE_t[\widehat g_{t,i}]=b_i r_{t,i},
\ 
\EE_t[\widehat g_{t,i}^2]
=\frac{4b_i^2r_{t,i}^2}{3q_{t,i}},
\ 
0\leq\widehat g_{t,i}\leq\frac{2b_i r_{t,i}}{q_{t,i}}.
\]
\end{lemma}

Lemma~\ref{lem:randomized-estimator} shows that our additional 
randomization preserves the unbiasedness of the standard 
importance-weighted estimator while increasing its conditional 
second moment by only a constant factor of \(4/3\). This randomization also 
allows us to obtain a martingale representation of the 
propagation of score perturbations. However, the second moment 
of the estimator still scales inversely with the selection 
probability \(q_{t,i}\). Consequently, a single observation 
from an infrequently selected arm may induce a substantial 
change in its score. This motivates the design of a regularizer 
that controls the sensitivity of selection probabilities to 
such changes.

\subsection{Regularized Arm Selection}
\label{sec:regularized-arm-selection}

As established in Lemma~\ref{lem:randomized-estimator}, a single
observation from an infrequently selected arm may lead to a
substantial reward estimate. The extent to which such an
observation affects future allocation decisions depends on how
the learner translates cumulative reward estimates into
selection probabilities. This motivates our second algorithmic
design, a modified Tsallis regularizer.

We begin with the classical FTRL
framework. At the beginning of each round \(t\), the learner
maintains a score vector
\(x_t=(x_{t,1},\ldots,x_{t,k})\in\RR^k\), where $x_{t,i}=\eta\sum_{s=1}^{t-1}\widehat g_{s,i},
\ \forall i\in[k]$, and \(\eta>0\) is the learning rate.

Given any score vector \(x\in\RR^k\), the FTRL framework
determines a probability distribution
\(p(x)=(p_1(x),\ldots,p_k(x))\in\Delta_k\) by solving
\begin{equation}
\label{eq:ftrl}
p(x)=\argmax_{u\in\Delta_k}
\{
\langle u,x\rangle-\sum_{i=1}^k\phi(u_i)\},
\end{equation}
where the regularizer is separable and \(\phi\) is strictly convex.

The choice of \(\phi\) determines how sensitive the allocation
is to changes in the scores. Recall that a single click on a
rarely displayed ad may lead to a substantial score update.
To limit the impact of such updates on future allocation
decisions, we impose stronger regularization on arms whose
selection probabilities fall below the uniform allocation
probability \(1/k\). Specifically, we choose
\begin{equation}
\label{eq:modified-tsallis}
\phi(v)=
\begin{cases}
\displaystyle
\left(2-\frac{\sqrt{k}}{2}\right)v
-\frac{9}{2k^{1/6}}v^{1/3},
& 0\leq v<1/k,\\[6pt]
\displaystyle
2v-4\sqrt{v}-\frac{1}{\sqrt{k}},
& 1/k\leq v\leq1.
\end{cases}
\end{equation}

To ensure sufficient exploration, the learner mixes
\(p(x)\) with the uniform distribution. For any
\(x\in\RR^k\), let
\(q(x)=(q_1(x),\ldots,q_k(x))\in\Delta_k\)
denote the resulting sampling distribution, where
\begin{equation}
\label{eq:sampling-distribution}
q_i(x)=\alpha p_i(x)+\beta,
\ \alpha=1-k\beta,
\ 0<\beta\leq\frac{1}{2k}.
\end{equation}
At the beginning of round \(t\), we write
\(p_t=p(x_t)\) and \(q_t=q(x_t)\).
In particular, for every \(i\in[k]\), $p_{t,i}=p_i(x_t),
\ q_{t,i}=q_i(x_t)=\alpha p_{t,i}+\beta.$ The learner selects arm \(I_t\) according to \(q_t\).

For any differentiable function of the score vector
\(x\in\RR^k\), we use \(\partial_{x_j}\) to denote
the partial derivative with respect to its \(j\)-th
coordinate and \(\nabla_x\) to denote the gradient
with respect to \(x\).

The following lemma characterizes the curvature of our
regularizer and its implications for the sensitivity of
the resulting allocation rule.
\begin{lemma}
\label{lem:selection-sensitivity}
The function \(\phi\) defined in \eqref{eq:modified-tsallis}
is finite and strictly convex on \([0,1]\), with
\(\phi'(0+)=-\infty\) and inverse curvature
\begin{equation}
\label{eq:inverse-curvature}
\frac{1}{\phi''(v)}
=\min\left\{k^{1/6}v^{5/3},v^{3/2}\right\},
\ 0<v<1.
\end{equation}
For \(k\geq2\), the solution \(p(x)\) to \eqref{eq:ftrl}
is unique, interior, and continuously differentiable in \(x\).
For every \(i,j\in[k]\),
\begin{equation}
\label{eq:selection-gradient}
\partial_{x_j}p_i(x)
=
\frac{1}{\phi''(p_i(x))}
\left(\one_{\{i=j\}}
-\frac{1/\phi''(p_j(x))}
{\sum_{\ell=1}^k 1/\phi''(p_\ell(x))}\right).
\end{equation}
In particular, we have
\(\partial_{x_i}p_i(x)>0,
\ \partial_{x_j}p_i(x)<0
\ \text{for }j\neq i\), and
\begin{equation}
\label{eq:gradient-norm}
\|\nabla_x p_i(x)\|_1
=
2\partial_{x_i}p_i(x).
\end{equation}
\end{lemma}

Lemma~\ref{lem:selection-sensitivity} has several implications
for our algorithm. First, the finiteness of \(\phi\) at zero
allows us to compare the learner's performance with that of
the optimal fixed policy, which assigns zero probability to
all but one arm. Meanwhile, \(\phi'(0+)=-\infty\) ensures that
the FTRL solution remains in the interior of the probability
simplex.

Second, the signs of the partial derivatives admit a natural
economic interpretation. Holding all other scores fixed,
an increase in an advertiser's score raises her display
probability, whereas an increase in a competitor's score
lowers it. Furthermore, \eqref{eq:gradient-norm} implies that
the aggregate sensitivity to all competitors' scores equals
the sensitivity to her own score.

We next establish a stability property of our regularizer
that is particularly useful for controlling the feedback
effect discussed above.

\begin{lemma}
\label{lem:selection-stability}
For every \(x\in\RR^k\) and \(i\in[k]\),
\begin{equation}
\label{eq:selection-stability}
\frac{1}{q_i(x)^3\phi''(p_i(x))^2}
\leq8\min\left\{1,(kp_i(x))^{1/3}\right\}.
\end{equation}
\end{lemma}

To understand the significance
of Lemma~\ref{lem:selection-stability}, consider the sensitivity
of the importance weight \(1/q_i(x)\) to changes in the scores.
Since arm \(i\) is selected with probability \(q_i(x)\),
combining Lemmas~\ref{lem:selection-sensitivity}
and~\ref{lem:selection-stability} gives
\[
\begin{aligned}
q_i(x)\|\nabla_x(\frac{1}{q_i(x)})\|_1^2
&=\frac{\alpha^2\|\nabla_x p_i(x)\|_1^2}{q_i(x)^3}
=\frac{4\alpha^2(\partial_{x_i}p_i(x))^2}{q_i(x)^3}\leq\frac{4\alpha^2}{q_i(x)^3\phi''(p_i(x))^2}
\leq32\min\{1,(kp_i(x))^{\frac13}\}.
\end{aligned}
\]

This stability guarantee plays a central role in establishing
ex-post monotonicity. While increasing an advertiser's score
directly raises her display probability, it also affects
subsequent score updates through the importance weights.
The above bound allows us to control the conditional second
moments of the martingale increments that characterize the
propagation of score perturbations. We subsequently use this
control to establish that the indirect feedback effect cannot
outweigh the positive direct effect in expectation over the
entire horizon.

We now present the complete \textsc{MonoFTRL} algorithm,
which combines the randomized importance-weighted reward
estimator introduced in Section~\ref{sec:reward-estimation}
with the regularized arm selection rule developed in
Section~\ref{sec:regularized-arm-selection}. At the beginning
of each round, the learner determines the selection probabilities
based on the cumulative scores of all arms. Upon observing the
raw reward of the selected arm, the learner constructs the
randomized reward estimate and updates the corresponding score
to inform its subsequent allocation decisions.

For \(T\geq4k\log(2k)\), we choose the learning
rate and exploration parameters as $\eta=\frac{\eta_0}{\sqrt{T\log(2k)}}, \beta=\sqrt{\frac{\log(2k)}{kT}},
 \alpha=1-k\beta$, where \(\eta_0=1/100\).
This choice ensures that \(\alpha\geq1/2\), as required by
Lemma~\ref{lem:selection-stability}. For \(T<4k\log(2k)\), the
learner simply selects an arm uniformly at random in each
round. This policy is trivially ex-post monotone and already
achieves the desired regret bound since
\(T<2\sqrt{kT\log(2k)}\). For each \(i\in[k]\), let \(e_i\) denote the \(i\)-th standard basis vector of \(\RR^k\).
The complete procedure is summarized in
Algorithm~\ref{alg:main}.

\begin{algorithm}[htbp]
\caption{\textsc{MonoFTRL} ($\pi^\dagger$) for Ex-Post Monotone Bandit Allocation}
\label{alg:main}
\begin{algorithmic}[1]
\Require Number of arms \(k\), time horizon \(T\), bid profile
\(b\in[0,1]^k\), and constant \(\eta_0=1/100\).
\State \textbf{Initialization:}
\(x_1\gets 0\in\RR^k\).
\If{\(T<4k\log(2k)\)}
    \For{\(t=1,\ldots,T\)}
        \State Draw \(I_t\) uniformly at random from \([k]\).
        \State Observe the raw reward \(r_{t,I_t}\).
    \EndFor
\Else
    \State Set \(\eta\gets \eta_0/\sqrt{T\log(2k)}\),
    \(\beta\gets\sqrt{\log(2k)/(kT)}\), and
    \(\alpha\gets1-k\beta\).
    \For{\(t=1,\ldots,T\)}
        \State \textbf{Regularized arm selection}
        \State \(p_t\gets\displaystyle
        \argmax_{u\in\Delta_k}
        \left\{\langle u,x_t\rangle-\sum_{i=1}^k\phi(u_i)\right\}\),
        with \(\phi\) given by \eqref{eq:modified-tsallis}.
        \State \(q_{t,i}\gets\alpha p_{t,i}+\beta\),
        \(\forall i\in[k]\).
        \State Draw \(I_t\sim q_t\) and observe
        \(r_{t,I_t}\).
        \State \textbf{Randomized reward estimation}
        \State Draw \(V_t\sim\operatorname{Unif}[0,1]\)
        independently of \(I_t\) and the past.
        \State \(\displaystyle
        \widehat g_t\gets
        \frac{2V_t b_{I_t}r_{t,I_t}}{q_{t,I_t}}e_{I_t}\).
        \State \textbf{Score update}
        \State \(x_{t+1}\gets x_t+\eta\widehat g_t\).
    \EndFor
\EndIf
\end{algorithmic}
\end{algorithm}

\section{Theoretical Guarantee}
\label{sec:theoretical-guarantee}

In this section, we show that Algorithm~\ref{alg:main} achieves
the optimal regret rate in the time horizon for any fixed
number of arms while satisfying ex-post monotonicity. We first show that \textsc{MonoFTRL}
satisfies ex-post monotonicity and then establish its
worst-case regret bound.

Our first result concerns the monotonicity of the proposed
policy. Recall that Definition~\ref{def:mono} requires the
expected cumulative raw reward of each arm to be nondecreasing
in its own bid over the entire horizon. The following theorem
establishes that our policy satisfies this requirement over
every prefix of the horizon.

\begin{theorem}[Ex-Post Monotonicity]
\label{thm:monotonicity}
Fix \(\eta_0=1/100\). The following holds for every
\(k\geq2\) and \(T\geq1\).
Let \(\pi^\dagger\) denote the policy induced by Algorithm~\ref{alg:main}
with parameter \(\eta_0\). For every fixed reward table
\(r\in[0,1]^{T\times k}\), every arm \(i\in[k]\), and any two
bid profiles \(b,b'\in[0,1]^k\) satisfying \(b_{-i}=b'_{-i}\)
and \(b_i\leq b'_i\), we have
\begin{equation}
\label{eq:main-monotonicity}
R_{i,n}(\pi^\dagger;b,r)
\leq
R_{i,n}(\pi^\dagger;b',r),
\ \forall n\in[T].
\end{equation}
\end{theorem}

Theorem~\ref{thm:monotonicity} characterizes how the
allocation responds to changes in the submitted bids. Our
second result establishes how well our policy performs
relative to the optimal fixed policy in hindsight.
\begin{theorem}
\label{thm:regret}
Let \(\pi^\dagger\) be the policy induced by
Algorithm~\ref{alg:main} with \(\eta_0=1/100\).
There exists an absolute constant \(C>0\) such that,
for every \(k\geq2\) and \(T\geq1\), the worst-case
regret satisfies
\begin{equation}
\label{eq:main-regret}
\operatorname{Reg}_T(\pi^\dagger)
\leq C\min\left\{T,\sqrt{kT\log(2k)}\right\}.
\end{equation}
\end{theorem}
Together, Theorems~\ref{thm:monotonicity} and~\ref{thm:regret}
resolve the open problem posed by \citet{slivkins} for
adversarial rewards. For every fixed \(k\),
\textsc{MonoFTRL} achieves \(O(\sqrt{T})\) worst-case
regret while satisfying ex-post monotonicity over every
prefix of the horizon. Since setting all bids equal to
one recovers the classical adversarial bandit problem,
the minimax lower bound of
\(\Omega(\min\{T,\sqrt{kT}\})\) established by
\citet{auer} applies to our setting as well.
Thus, our regret bound is optimal in \(T\) and minimax
optimal up to a factor of \(\sqrt{\log(2k)}\).
The proofs of both theorems are provided in
Appendix~\ref{app:proofs_thm}, with the proofs of the
supporting lemmas in Appendix~\ref{app:monotonicity-lemmas}.

\section{Discussion}
We study the adversarial multi-armed bandits with a monotone allocation constraint. We develop an ex-post monotone allocation
rule that achieves a regret bound of
\(O(\sqrt{kT\log(2k)})\), thereby resolving the open problem posed by \citet{slivkins} for
adversarial rewards. Our approach combines a randomized
importance-weighted reward estimator with a modified Tsallis
regularizer. There are several interesting questions remaining open. A natural open question is whether the factor
\(\sqrt{\log(2k)}\) can be removed while preserving ex-post
monotonicity, thereby matching the minimax regret rate of
classical adversarial bandits. Another direction is to explore
whether our randomized reward estimator can facilitate the design
of monotone allocation rules in other online markets, such as
multi-slot advertising auctions and repeated procurement
auctions, where the platform must learn from partial feedback
while accounting for the strategic behavior of market participants. Finally, designing optimal ex-post monotone algorithms for other models such as linear bandits is an interesting problem. We leave the investigation of these directions to future work.
\bibliographystyle{plainnat}
\bibliography{refs}
\appendix
\section{Proofs in Section \ref{sec:setup}}

\begin{proof}[Proof of Proposition \ref{prop:social-welfare}]
Since each advertiser's payment constitutes revenue for the platform, the payment terms cancel when we aggregate the platform's revenue and the advertisers' utilities. By the definition of social welfare,
\[
\begin{aligned}
\operatorname{SW}(\mathcal M;v,b,c)
&=
\sum_{i=1}^k \Pi_{i,T}(\mathcal M;b,c)
+
\sum_{i=1}^k U_i(v_i;b,c)\\
&=
\sum_{i=1}^k \Pi_{i,T}(\mathcal M;b,c)
+
\sum_{i=1}^k
\left[
v_iR_{i,T}(A;b,c)-\Pi_{i,T}(\mathcal M;b,c)
\right]\\
&=
\sum_{i=1}^k v_iR_{i,T}(A;b,c)=
\EE_A\left[
\sum_{t=1}^T\sum_{i=1}^k
v_i c_{t,i}\one_{\{I_t=i\}}
\right]=
\EE_A\left[
\sum_{t=1}^T v_{I_t}c_{t,I_t}
\right].
\end{aligned}
\]
The last equality follows from the fact that the platform displays exactly one ad in each round.
\end{proof}

\begin{proof}[Proof of Proposition \ref{prop:truthfulness-monotonicity}]
Fix \(i\), \(c\), and \(b_{-i}\). For \(b_i<b'_i\), apply
truthfulness to advertiser \(i\) first at valuation \(b_i\)
with deviation \(b'_i\), and then at valuation \(b'_i\)
with deviation \(b_i\). For each fixed bid profile and click table,
the expected payment does not depend on the advertiser's
true valuation. Hence
\[
\begin{aligned}
b_iR_{i,T}(A;b,c)-\Pi_{i,T}(\mathcal M;b,c)
&\ge
b_iR_{i,T}(A;b',c)-\Pi_{i,T}(\mathcal M;b',c),\\
b'_iR_{i,T}(A;b',c)-\Pi_{i,T}(\mathcal M;b',c)
&\ge
b'_iR_{i,T}(A;b,c)-\Pi_{i,T}(\mathcal M;b,c).
\end{aligned}
\]
Adding the two inequalities eliminates the payment terms and yields
\[
(b'_i-b_i)
\big(
R_{i,T}(A;b',c)-R_{i,T}(A;b,c)
\big)
\ge 0.
\]
Since \(b'_i>b_i\), we conclude that $R_{i,T}(A;b',c)\ge R_{i,T}(A;b,c)$.
The case \(b'_i=b_i\) holds with equality.
\end{proof}

To prove Proposition~\ref{cor:optimal-welfare}, we first
restate the following result of \citet{bks} using our
notation.

\begin{theorem}[{\citealp[Theorem~7.1]{bks}}]
\label{thm:payment-transformation}
For any ex-post monotone allocation rule \(A\) and any
\(\mu\in(0,1)\), there exists a truthful mechanism
\(\widetilde{\mathcal M}=(\widetilde A,\widetilde P)\),
determined by \(A\) and \(\mu\), such that
\[
\left|
\sum_{i=1}^k v_i R_{i,T}(A;v,c)
-
\operatorname{SW}(\widetilde{\mathcal M};v,v,c)
\right|
\leq \mu kT
\]
for every \(v\in[0,1]^k\) and
\(c\in\{0,1\}^{T\times k}\).
\end{theorem}

\begin{proof}[Proof of Proposition~\ref{cor:optimal-welfare}]
For part (i), fix any truthful mechanism
\(\mathcal M=(A,P)\).
By Proposition~\ref{prop:truthfulness-monotonicity},
its allocation rule \(A\) is ex-post monotone.
Under truthful bidding,
Proposition~\ref{prop:social-welfare} implies that
\[
\operatorname{SW}(\mathcal M;v,v,c)
=
\sum_{i=1}^k v_i R_{i,T}(A;v,c)
\]
for every \(v\in[0,1]^k\) and
\(c\in\{0,1\}^{T\times k}\).

For part (ii), fix any ex-post monotone allocation rule
\(A\) and any \(\epsilon>0\).
To ensure that the absolute difference in expected social
welfare is strictly less than \(\epsilon\), choose
\[
\mu=\min\left\{\frac{1}{2},
\frac{\epsilon}{2kT}\right\}\in(0,1).
\]
By Theorem~\ref{thm:payment-transformation}, there exists
a truthful mechanism \(\widetilde{\mathcal M}\) such that
\[
\begin{aligned}
\left|
\operatorname{SW}(\widetilde{\mathcal M};v,v,c)
-\sum_{i=1}^k v_i R_{i,T}(A;v,c)
\right|\leq \mu kT\leq \frac{\epsilon}{2}<\epsilon
\end{aligned}
\]
for every \(v\in[0,1]^k\) and
\(c\in\{0,1\}^{T\times k}\).
Since \(\mu\) is independent of \(v\) and \(c\),
the same mechanism \(\widetilde{\mathcal M}\) satisfies
the inequality uniformly over all valuation profiles
and click tables.
\end{proof}

\section{Proofs in Section \ref{sec:algo}}
\begin{proof}[Proof of Lemma \ref{lem:randomized-estimator}]
Since \(V_t\) is independent of \(I_t\) and \(\cF_t\), and
\(\mathbb P(I_t=i\mid\cF_t)=q_{t,i}\), for \(m\in\{1,2\}\),
we have
\[
\begin{aligned}
\EE_t[\widehat g_{t,i}^{\,m}]
&=
\left(\frac{b_i r_{t,i}}{q_{t,i}}\right)^m
\EE_t[(2V_t)^m\one_{\{I_t=i\}}] =
\left(\frac{b_i r_{t,i}}{q_{t,i}}\right)^m
q_{t,i}\int_0^1(2v)^m\,dv =
\frac{2^m}{m+1}
\frac{(b_i r_{t,i})^m}{q_{t,i}^{m-1}}.
\end{aligned}
\]
Substituting \(m=1\) and \(m=2\) establishes the first two 
claims. The last claim follows directly from \(V_t\in[0,1]\) 
and the nonnegativity of \(b_i r_{t,i}\).
\end{proof}

\begin{proof}[Proof of Lemma \ref{lem:selection-sensitivity}]
We first establish the curvature properties of \(\phi\)
and then derive the sensitivity formula by differentiating
the first-order optimality conditions of \eqref{eq:ftrl}.

Differentiating \eqref{eq:modified-tsallis} gives
\[
\phi'(v)=
\begin{cases}
\displaystyle
2-\frac{\sqrt{k}}{2}
-\frac{3}{2k^{1/6}}v^{-2/3},
& 0<v<1/k,\\[6pt]
\displaystyle
2-2v^{-1/2},
& 1/k\leq v<1,
\end{cases}
\]
and
\[
\phi''(v)=
\begin{cases}
k^{-1/6}v^{-5/3},
& 0<v<1/k,\\
v^{-3/2},
& 1/k\leq v<1.
\end{cases}
\]
At \(v=1/k\), both branches give
\[
\phi(1/k)=\frac2k-\frac5{\sqrt k},\
\phi'(1/k)=2-2\sqrt k,\
\phi''(1/k)=k^{3/2}.
\]
Since \(\phi''(v)>0\) on \((0,1)\),
the function is strictly convex, and taking the reciprocal
of \(\phi''(v)\) yields \eqref{eq:inverse-curvature}.
Moreover, \(\phi(0)=0\) and \(\phi'(0+)=-\infty\).

Since the objective in \eqref{eq:ftrl} is continuous and
strictly concave on the compact simplex \(\Delta_k\),
it admits a unique maximizer \(p(x)\).

We next show that \(p_i(x)>0\) for every \(i\in[k]\).
Suppose, to the contrary, that \(p_i(x)=0\) for some
\(i\in[k]\). Since \(\sum_{j=1}^k p_j(x)=1\), there exists
\(j\neq i\) such that \(p_j(x)>0\).
For any \(h\in(0,p_j(x))\), transferring probability
mass \(h\) from arm \(j\) to arm \(i\) gives a feasible
solution \(p(x)+h(e_i-e_j)\in\Delta_k\).
By the optimality of \(p(x)\) in \eqref{eq:ftrl},
\[
\begin{aligned}
&p_i(x)x_i+p_j(x)x_j-\phi(p_i(x))-\phi(p_j(x))\geq hx_i+(p_j(x)-h)x_j-\phi(h)-\phi(p_j(x)-h).
\end{aligned}
\]
Substituting \(p_i(x)=0\), rearranging terms, and
dividing both sides by \(h>0\), we obtain
\[
\frac{\phi(h)-\phi(0)}{h}
\geq x_i-x_j+
\frac{\phi(p_j(x))-\phi(p_j(x)-h)}{h}.
\]
Letting \(h\downarrow0\), we obtain $-\infty=\phi'(0+)
\geq x_i-x_j+\phi'(p_j(x)-)>-\infty$, a contradiction.

Therefore, \(p_i(x)>0\) for every
\(i\in[k]\). Since \(k\geq2\) and the probabilities
sum to one, we conclude that \(0<p_i(x)<1\) for every
\(i\in[k]\).

By the first-order optimality conditions, there exists a
scalar \(\lambda=\lambda(x)\) such that
\begin{equation}
\label{eq:ftrl-optimality}
\phi'(p_i(x))=x_i-\lambda,
\ \forall i\in[k],
\ \sum_{i=1}^k p_i(x)=1.
\end{equation}
Since \(\phi'\) is strictly increasing on \((0,1)\), we can
solve for the coordinates and substitute them into the
simplex constraint to obtain
\[
p_i(x)=(\phi')^{-1}(x_i-\lambda),\
\sum_{i=1}^k(\phi')^{-1}(x_i-\lambda)=1.
\]
At the solution, the derivative of the left side of the
scalar equation with respect to \(\lambda\) is
\[
\frac{\partial}{\partial\lambda}
\sum_{i=1}^k(\phi')^{-1}(x_i-\lambda)
=
-\sum_{i=1}^k\frac{1}{\phi''(p_i(x))}<0.
\]
The implicit function theorem therefore implies that
\(\lambda(x)\) and \(p(x)\) are continuously differentiable.

Differentiating \eqref{eq:ftrl-optimality} with respect to
\(x_j\) yields
\[
\partial_j p_i(x)
=
\frac{\one_{\{i=j\}}-\partial_j\lambda(x)}{\phi''(p_i(x))}.
\]
Summing over \(i\) and using
\(\sum_{i=1}^k\partial_j p_i(x)=0\), we obtain
\[
\partial_j\lambda(x)
=
\frac{1/\phi''(p_j(x))}{\sum_{i=1}^k 1/\phi''(p_i(x))}.
\]
Substituting this expression back establishes
\eqref{eq:selection-gradient}. Since \(k\geq2\) and
\(\phi''(p_i(x))>0\) for every \(i\), we have
\(0<\partial_j\lambda(x)<1\). Thus
\(\partial_i p_i(x)>0\) and \(\partial_j p_i(x)<0\)
for \(j\neq i\).
Finally, summing the expression for \(\partial_j\lambda(x)\)
over \(j\) gives \(\sum_j\partial_j\lambda(x)=1\), so
\[
\begin{aligned}
\|\nabla p_i(x)\|_1
&=\partial_i p_i(x)-\sum_{j\neq i}\partial_j p_i(x)=\partial_i p_i(x)
+\frac{1-\partial_i\lambda(x)}{\phi''(p_i(x))}
=2\partial_i p_i(x).
\end{aligned}
\]
\end{proof}

\begin{proof}[Proof of Lemma \ref{lem:selection-stability}]
By \eqref{eq:sampling-distribution}, we have
\(\alpha=1-k\beta\geq1/2\), and hence
\(q_i(x)=\alpha p_i(x)+\beta\geq p_i(x)/2\).
Combining this inequality with \eqref{eq:inverse-curvature}
yields
\[
\begin{aligned}
\frac{1}{q_i(x)^3\phi''(p_i(x))^2}
&\leq\frac{8}{p_i(x)^3\phi''(p_i(x))^2}=8\frac{\min\{k^{1/3}p_i(x)^{10/3},p_i(x)^3\}}{p_i(x)^3}
=8\min\{1,(kp_i(x))^{1/3}\}.
\end{aligned}
\]
\end{proof}

\section{Proofs in Section \ref{sec:theoretical-guarantee}}
\label{app:proofs_thm}
\begin{proof}[Proof of Theorem~\ref{thm:monotonicity}]
Fix an arm \(i\in[k]\), a reward table \(r\in[0,1]^{T\times k}\),
the other bids \(b_{-i}\), and a round \(n\in[T]\).
Our goal is to prove that $\frac{\partial R_{i,n}(\pi^\dagger;b,r)}{\partial b_i}\geq0$ for every \(b_i\in(0,1)\).

If \(T<4k\log(2k)\), the learner selects each
arm uniformly at random in every round. Consequently, $R_{i,n}(\pi^\dagger;b,r)=\frac{1}{k}\sum_{t=1}^n r_{t,i}$, which is independent of \(b_i\). It remains to consider
\(T\geq4k\log(2k)\), in which case $\eta=\frac{\eta_0}{\sqrt{T\log(2k)}},
\ \beta=\sqrt{\frac{\log(2k)}{kT}},
\ \alpha=1-k\beta\geq\frac12$.

By \eqref{eq:randomized-estimator}, the score update is $x_{t+1}=x_t+\eta\widehat g_t
=x_t+\frac{2\eta V_t b_{I_t}r_{t,I_t}}{q_{t,I_t}}e_{I_t}$.

At score vector \(x_t\), increasing \(b_i\) increases
the score increment of arm \(i\) when it is selected.
However, the resulting change in \(x_{t+1}\) affects all
subsequent selection probabilities and importance weights.

We first express the derivative of the expected cumulative raw
reward with respect to \(b_i\) in terms of its derivatives with
respect to the scores. We then characterize the propagation of
a score perturbation through a martingale and bound its
fluctuations to establish the nonnegativity of these derivatives.
The proofs of the three auxiliary lemmas are
deferred to Appendix \ref{app:monotonicity-lemmas}.

\emph{Step I. Reducing bid monotonicity to score monotonicity.}
To characterize how a change in \(b_i\) affects the
expected cumulative raw reward of arm \(i\), we first
consider the expected raw reward collected from this
arm over the remaining rounds, starting from an
arbitrary score vector.

Recall that the arm \(i\), the reward table \(r\), and
the terminal round \(n\) are fixed. For each \(t\in[n]\),
\(x\in\RR^k\), and \(b\in[0,1]^k\), suppose that the
learner starts round \(t\) with score vector \(x\)
and bid profile \(b\). From round \(t\) through round
\(n\), the learner follows the arm selection and score
update rules of Algorithm~\ref{alg:main}, with the
parameters \(\eta\), \(\alpha\), and \(\beta\) determined
by the original time horizon \(T\).

Define \(f_t:\RR^k\times[0,1]^k\to\RR\) such that
\(f_t(x,b)\) denotes the expected cumulative raw reward
collected from arm \(i\) over rounds \(t,\ldots,n\)
under this initialization. Specifically,
\[
f_t(x,b)
=
\EE_{\pi^\dagger}\left[
\sum_{s=t}^n r_{s,i}\one_{\{I_s=i\}}
\right].
\]
Since Algorithm~\ref{alg:main} initializes \(x_1=0\),
we have $R_{i,n}(\pi^\dagger;b,r)=f_1(0,b)$.
The algorithm uses the past only through the current scores
and the fixed bids. Starting at \(x\), the expected raw reward
from arm \(i\) in round \(t\) is \(r_{t,i}q_i(x)\).
If \(I_t=j\) and \(V_t=v\), the next score vector is
\(x+2\eta v b_jr_{t,j}e_j/q_j(x)\).
Since \(V_t\) is uniform on \([0,1]\) and independent of
\(I_t\) and the past, setting \(f_{n+1}\equiv0\) gives
\begin{equation}
\label{eq:continuation-recursion}
f_t(x,b)
=
r_{t,i}q_i(x)
+
\sum_{j=1}^k q_j(x)\int_0^1
f_{t+1}\left(
x+\frac{2\eta v b_jr_{t,j}}{q_j(x)}e_j,b
\right)\ dv.
\end{equation}

At fixed \(x\), the selection probabilities \(q_j(x)\) do not
depend on \(b_i\). Moreover,
\[
\frac{\partial}{\partial b_i}
\left(x+\frac{2\eta v b_jr_{t,j}}{q_j(x)}e_j\right)
=
\one_{\{j=i\}}\frac{2\eta v r_{t,i}}{q_i(x)}e_i.
\]
The bid \(b_i\) also enters \(f_{t+1}\) directly through its
second argument.

We first justify differentiating \eqref{eq:continuation-recursion}
in \((x,b_i)\). The terminal function \(f_{n+1}\equiv0\)
is continuously differentiable. Suppose that \(f_{t+1}\)
is continuously differentiable on \(\RR^k\times(0,1)\).
By Lemma~\ref{lem:selection-sensitivity} and
\eqref{eq:sampling-distribution}, each \(q_j\) is
continuously differentiable. Since \(q_j(x)\geq\beta>0\),
\[
\left\|\frac{2\eta v b_jr_{t,j}}{q_j(x)}e_j\right\|_\infty
\leq\frac{2\eta}{\beta},
\ \ v\in[0,1].
\]
Thus, as \((x,b_i)\) varies over a compact subset of
\(\RR^k\times(0,1)\), the arguments of \(f_{t+1}\) remain
in a compact set. The integrand and its first derivatives
in \((x,b_i)\) are therefore continuous and bounded uniformly
over \(v\in[0,1]\). Differentiating under the integral shows
that \(f_t\) is continuously differentiable on
\(\RR^k\times(0,1)\).

We now differentiate \eqref{eq:continuation-recursion}
with respect to \(b_i\). Recall that \(f_t(x,b)\)
depends on two arguments, the initial score vector
\(x\) and the bid profile \(b\). Throughout the proof,
we use
\[
(\partial_{b_i}f_t)(x,b)
=\frac{\partial f_t(x,b)}{\partial b_i},
\ \ 
(\partial_{x_i}f_t)(x,b)
=\frac{\partial f_t(x,b)}{\partial x_i}.
\]
The first partial derivative measures how the expected
cumulative raw reward of arm \(i\) changes with its bid
\(b_i\), holding \(x\) and \(b_{-i}\) fixed. The second
measures how this reward changes with the initial score
of arm \(i\), holding the bid profile \(b\) and all
other scores fixed.

Observe that in \eqref{eq:continuation-recursion},
\(b_i\) affects the continuation reward \(f_{t+1}\)
through both the bid profile and the updated score
vector. The latter depends on \(b_i\) only when arm
\(i\) is selected in round \(t\).

For fixed \(x\in\RR^k\), \(j\in[k]\), and \(v\in[0,1]\),
applying the chain rule gives
\[
\begin{aligned}
&\frac{d}{d b_i}
f_{t+1}\left(
x+\frac{2\eta v b_jr_{t,j}}{q_j(x)}e_j,b
\right)\\
=&(\partial_{b_i}f_{t+1})\left(
x+\frac{2\eta v b_jr_{t,j}}{q_j(x)}e_j,b
\right)+\left\langle
\nabla_x f_{t+1}\left(
x+\frac{2\eta v b_jr_{t,j}}{q_j(x)}e_j,b
\right),
\frac{\partial}{\partial b_i}
\left(x+\frac{2\eta v b_jr_{t,j}}{q_j(x)}e_j\right)
\right\rangle\\
&=(\partial_{b_i}f_{t+1})\left(
x+\frac{2\eta v b_jr_{t,j}}{q_j(x)}e_j,b
\right)+\one_{\{j=i\}}\frac{2\eta v r_{t,i}}{q_i(x)}
(\partial_{x_i}f_{t+1})\left(
x+\frac{2\eta v b_jr_{t,j}}{q_j(x)}e_j,b
\right).
\end{aligned}
\]
The last equality follows from the derivative of the
updated score vector calculated above.

Since \(q_j(x)\) is independent of \(b_i\) for fixed
\(x\), substituting the above derivative into
\eqref{eq:continuation-recursion} gives
\[
\begin{aligned}
(\partial_{b_i}f_t)(x,b)
&=\sum_{j=1}^k q_j(x)\int_0^1
(\partial_{b_i}f_{t+1})\left(
x+\frac{2\eta v b_jr_{t,j}}{q_j(x)}e_j,b
\right)\ dv\\
&\ +\sum_{j=1}^k q_j(x)\int_0^1
\one_{\{j=i\}}\frac{2\eta v r_{t,i}}{q_i(x)}
(\partial_{x_i}f_{t+1})\left(
x+\frac{2\eta v b_jr_{t,j}}{q_j(x)}e_j,b
\right)\ dv.
\end{aligned}
\]

We now evaluate both sides at the score vector \(x_t\)
generated by Algorithm~\ref{alg:main} starting from
\(x_1=0\). Although \(x_t\) depends on the bid profile
through previous score updates, the partial derivatives
above are taken before substituting \(x=x_t\).
In particular, throughout the proof, we write
\[
\frac{\partial f_t(x_t,b)}{\partial b_i}
:=
\left.
\frac{\partial f_t(x,b)}{\partial b_i}
\right|_{x=x_t},
\ 
\frac{\partial f_t(x_t,b)}{\partial x_i}
:=
\left.
\frac{\partial f_t(x,b)}{\partial x_i}
\right|_{x=x_t}.
\]
Conditional on \(\cF_t\), the joint distribution of
\(I_t\) and \(V_t\) satisfies $\PP_t(I_t=j,V_t\in dv)=q_{t,j}\ dv,
\ v\in[0,1]$.
Moreover, on \(\{I_t=j\}\), the score update is $x_{t+1}
=x_t+\frac{2\eta V_t b_jr_{t,j}}{q_{t,j}}e_j$. Thus, evaluating the two integrals above at \(x=x_t\)
and expressing them as conditional expectations, we obtain
\[
\begin{aligned}
\frac{\partial f_t(x_t,b)}{\partial b_i}
&=\EE_t\left[
\frac{\partial f_{t+1}(x_{t+1},b)}{\partial b_i}
\right]+\eta r_{t,i}\EE_t\left[
\frac{2V_t\one_{\{I_t=i\}}}{q_{t,i}}
\frac{\partial f_{t+1}(x_{t+1},b)}{\partial x_i}
\right].
\end{aligned}
\]
Since \(x_1=0\) and each score increment is at most
\(2\eta/\beta\), we have \(\norm{x_t}_\infty\leq
2(t-1)\eta/\beta\). For fixed \(b_i\in(0,1)\), the
continuous derivatives in the preceding identity are
therefore bounded along every trajectory.
By the tower property and \(f_{n+1}\equiv0\),
\[
\begin{aligned}
\sum_{t=1}^n\EE\left[
\partial_{b_i}f_t(x_t,b)
-\EE_t[\partial_{b_i}f_{t+1}(x_{t+1},b)]\right]&=\sum_{t=1}^n\left(
\EE[\partial_{b_i}f_t(x_t,b)]
-\EE[\partial_{b_i}f_{t+1}(x_{t+1},b)]\right)\\
&=\partial_{b_i}f_1(0,b)
-\EE[\partial_{b_i}f_{n+1}(x_{n+1},b)]
=\partial_{b_i}f_1(0,b).
\end{aligned}
\]
Substituting the recursion for \(\partial_{b_i}f_t\)
into the first line and using the tower property on
the term involving \(\partial_{x_i}f_{t+1}\), we obtain
\begin{equation}
\label{eq:bid-derivative}
\begin{aligned}
\frac{\partial R_{i,n}(\pi^\dagger;b,r)}{\partial b_i}
&=
\frac{\partial f_1(0,b)}{\partial b_i}=
\eta\sum_{t=1}^n r_{t,i}
\EE\left[
\frac{2V_t\one_{\{I_t=i\}}}{q_{t,i}}
\frac{\partial f_{t+1}(x_{t+1},b)}{\partial x_i}
\right].
\end{aligned}
\end{equation}
Since \(r_{t,i}\) and \(V_t\) are nonnegative and \(q_{t,i}>0\), it suffices to
prove that, for every \(u\in[n]\), almost surely, we have
\begin{equation}
\label{eq:score-monotonicity-goal}
\frac{\partial f_u(x_u,b)}{\partial x_i}\geq0.
\end{equation}

\emph{Step II. Characterizing the propagation of a score perturbation.}

Fix \(u\in[n]\). Recall from Step I that our goal is
to establish $\frac{\partial f_u(x_u,b)}{\partial x_i}\geq0$.
By \eqref{eq:continuation-recursion}, the expected raw
reward collected from arm \(i\) in round \(u\) is
\(r_{u,i}q_i(x_u)\). By
Lemma~\ref{lem:selection-sensitivity}, we have $$\left.
\frac{\partial}{\partial x_i}
\big(r_{u,i}q_i(x)\big)
\right|_{x=x_u}
=
\alpha r_{u,i}\partial_{x_i}p_i(x_u)
\geq0.$$
However, increasing the score of arm \(i\) also changes
the selection probabilities and importance weights in
subsequent rounds. It remains to determine whether these
changes can offset the increase in the expected raw
reward in round \(u\).

We will characterize the effect of an initial score
perturbation on subsequent allocations through a
martingale. To control its fluctuations in
Lemma~\ref{lem:score-moment}, we first need to quantify
how much the selection probabilities can change after
a single score update.

Suppose that arm \(j\) is selected in round \(t\).
By Lemma~\ref{lem:randomized-estimator}, $x_{t+1}=x_t+\eta\widehat g_{t,j}e_j, 0\leq\eta\widehat g_{t,j}
\leq\frac{2\eta}{q_{t,j}}$.
By the fundamental theorem of calculus, we have $p_i(x_{t+1})-p_i(x_t)
=
\int_0^{\eta\widehat g_{t,j}}
\partial_{x_j}p_i(x_t+s e_j)\ ds$.
By Lemma~\ref{lem:selection-sensitivity}, the integrand
is positive when \(j=i\) and negative when \(j\neq i\).
To compare the increase in \(p_i\) induced by its own
score updates with the decrease induced by competing
arms' score updates, we need an upper bound on
\(\partial_{x_i}p_i(x_t+s e_i)\) and a lower bound on
\(|\partial_{x_j}p_i(x_t+s e_j)|\) for \(j\neq i\).
The following lemma establishes both bounds in terms
of the corresponding derivatives before the update.

\begin{lemma}
\label{lem:one-step-stability}
For \(0<\eta_0\leq1/16\), every \(x\in\RR^k\), every
\(j\in[k]\), and every \(0\leq s\leq2\eta/q_j(x)\),
\[
\begin{aligned}
\partial_{x_i}p_i(x+s e_i)
&\leq 4^{5/3}\partial_{x_i}p_i(x)
\ \text{if }j=i,\ 
\left|\partial_{x_j}p_i(x+s e_j)\right|
\geq (4k)^{-5/3}\left|\partial_{x_j}p_i(x)\right|
\ \text{if }j\neq i.
\end{aligned}
\]
If \(0<\eta_0\leq1/100\), we have the sharper bounds
\[
\begin{aligned}
p_j(x+s e_j)
\leq1.02p_j(x),\ 
\partial_{x_j}p_j(x+s e_j)
\leq1.05\partial_{x_j}p_j(x),\ 
|\partial_{x_j}p_i(x+s e_j)|\geq0.95|\partial_{x_j}p_i(x)|
\ \forall i\neq j.
\end{aligned}
\]
\end{lemma}
For our choice of \(\eta_0=1/100\),
Lemma~\ref{lem:one-step-stability} implies that, on
the event \(\{I_t=j\}\),
\[
\begin{aligned}
p_i(x_{t+1})-p_i(x_t)
&=\int_0^{\eta\widehat g_{t,j}}
\partial_{x_j}p_i(x_t+s e_j)\ ds\leq
\begin{cases}
1.05\eta\widehat g_{t,i}
\partial_{x_i}p_i(x_t),
& j=i,\\
-0.95\eta\widehat g_{t,j}
|\partial_{x_j}p_i(x_t)|,
& j\neq i.
\end{cases}
\end{aligned}
\]
Since \(p_i(x_{n+1})\geq0\), the cumulative decrease
in \(p_i\) over rounds \(u,\ldots,n\) cannot exceed
\(p_i(x_u)\) plus its cumulative increase.
We now return to
\eqref{eq:score-monotonicity-goal}.
To characterize
\(\partial f_u(x_u,b)/\partial x_i\), recall from
\eqref{eq:continuation-recursion} that the expected
continuation reward in round \(t\) is
\[
\sum_{j=1}^k q_j(x)\int_0^1
f_{t+1}\left(
x+\frac{2\eta v b_jr_{t,j}}{q_j(x)}e_j,b
\right)\ dv.
\]
Differentiating this expression with respect to \(x\)
requires accounting for changes in both the selection
probability \(q_j(x)\) outside the integral and the
importance weight \(1/q_j(x)\) inside the integral.

The additional randomization in
\eqref{eq:randomized-estimator} allows us to combine
these two effects through integration by parts with
respect to \(v\). In particular, the resulting
expression involves the factor \(1-2V_t\), which
satisfies $\EE[1-2V_t\mid\cF_t,I_t]
=\int_0^1(1-2v)\ dv=0$.
This zero conditional mean allows us to represent
the propagation of an initial score perturbation
through a martingale.

Recall that \(e_i\) denotes the \(i\)-th standard basis
vector of \(\RR^k\). Since we are interested in the
partial derivative with respect to the score of arm
\(i\) at the beginning of round \(u\), the initial
direction of the perturbation is \(e_i\).
The following lemma characterizes how this direction
evolves over subsequent rounds along the score
trajectory generated by Algorithm~\ref{alg:main}
starting from \(x_1=0\).
%Differentiating the expected continuation reward in \eqref{eq:continuation-recursion} accounts for changes in both the sampling distribution and the importance weights. The additional randomization in our reward estimator allows us to represent these changes through a martingale.

\begin{lemma}
\label{lem:martingale-representation}
Fix \(u\in[n]\). Starting from \(Y_u=e_i\), define
\[
Y_{t+1}
=
Y_t+
\frac{2\eta b_{I_t}r_{t,I_t}(1-2V_t)}{q_{t,I_t}^2}
\dotp{\nabla_x q_{I_t}(x_t)}{Y_t}e_{I_t},
\ 
t=u,\ldots,n.
\]
Then \(\{Y_t\}_{t=u}^{n+1}\) is a martingale satisfying
\(\EE_t[Y_{t+1}]=Y_t\), and
\begin{equation}
\label{eq:score-representation}
\frac{\partial f_u(x_u,b)}{\partial x_i}
=
\alpha\EE_u\left[
\sum_{t=u}^n r_{t,i}
\dotp{\nabla_x p_i(x_t)}{Y_t}
\right].
\end{equation}
\end{lemma}

By Lemma~\ref{lem:martingale-representation}, our goal
in \eqref{eq:score-monotonicity-goal} reduces to
establishing $\alpha\EE_u\left[
\sum_{t=u}^n r_{t,i}
\dotp{\nabla_x p_i(x_t)}{Y_t}
\right]\geq0$.

Since \(Y_u=e_i\) and \((Y_t)_{t=u}^{n+1}\) is a
martingale, we have $\EE_u[Y_t]=Y_u=e_i,
\ \forall t=u,\ldots,n+1$.
Moreover, by Lemma~\ref{lem:selection-sensitivity}, we have $\dotp{\nabla_x p_i(x_t)}{e_i}
=\partial_{x_i}p_i(x_t)>0$.

However, both \(Y_t\) and \(\nabla_x p_i(x_t)\) depend
on the random arm selections and reward estimates
generated in rounds \(u,\ldots,t-1\). Consequently,
the martingale property alone does not imply that
$\EE_u\left[\dotp{\nabla_x p_i(x_t)}{Y_t}\right]
=
\EE_u\left[\dotp{\nabla_x p_i(x_t)}{e_i}\right]$. To account for this dependence, we decompose
\(Y_t=e_i+(Y_t-e_i)\) and obtain
\begin{equation}
\label{eq:perturbation-decomposition}
\dotp{\nabla_x p_i(x_t)}{Y_t}
=
\partial_{x_i}p_i(x_t)
+
\dotp{\nabla_x p_i(x_t)}{Y_t-e_i}.
\end{equation}
The first term is positive and captures the effect
of the initial perturbation in the direction \(e_i\).
The second term captures the effect of subsequent
score updates and may be negative. We therefore need
to control the deviation of \(Y_t\) from its initial
value \(e_i\) to establish
\eqref{eq:score-monotonicity-goal}.

\emph{Step III. Bounding the effect of score perturbations.}

To control the second term in
\eqref{eq:perturbation-decomposition}, we first apply
H\"older's inequality and the gradient identity
\eqref{eq:gradient-norm} in
Lemma~\ref{lem:selection-sensitivity} to obtain
$\left|\dotp{\nabla_x p_i(x_t)}{Y_t-e_i}\right|
\leq
\norm{\nabla_x p_i(x_t)}_1
\norm{Y_t-e_i}_\infty=2\partial_{x_i}p_i(x_t)
\norm{Y_t-e_i}_\infty$. Substituting this bound into
\eqref{eq:perturbation-decomposition}, we have
\[
\begin{aligned}
\dotp{\nabla_x p_i(x_t)}{Y_t}
&=\partial_{x_i}p_i(x_t)
+\dotp{\nabla_x p_i(x_t)}{Y_t-e_i}\geq\partial_{x_i}p_i(x_t)
\left(1-2\norm{Y_t-e_i}_\infty\right).
\end{aligned}
\]

Recall from Lemma~\ref{lem:martingale-representation}
that the score derivative is given by
\eqref{eq:score-representation}. Since \(r_{t,i}\geq0\)
and \(\partial_{x_i}p_i(x_t)\geq0\), we obtain
\begin{equation}
\label{eq:score-lower-bound}
\begin{aligned}
\frac{\partial f_u(x_u,b)}{\partial x_i}
&=\alpha\EE_u\left[
\sum_{t=u}^n r_{t,i}
\dotp{\nabla_x p_i(x_t)}{Y_t}
\right]\geq\alpha\EE_u\left[
\sum_{t=u}^n r_{t,i}\partial_{x_i}p_i(x_t)
\left(1-2\norm{Y_t-e_i}_\infty\right)
\right]\\
&\geq\alpha\EE_u\left[
\sum_{t=u}^n r_{t,i}\partial_{x_i}p_i(x_t)
\right]-2\alpha\EE_u\left[
\left(\max_{u\leq s\leq n+1}
\norm{Y_s-e_i}_\infty\right)
\sum_{t=u}^n r_{t,i}\partial_{x_i}p_i(x_t)
\right].
\end{aligned}
\end{equation}
The last inequality holds by bounding
\(\norm{Y_t-e_i}_\infty\) in each round by the maximum
deviation over \(u\le s\le n+1\). Consequently, to establish
\eqref{eq:score-monotonicity-goal}, it suffices to prove
\begin{equation}
\label{eq:weighted-deviation-goal}
\begin{aligned}\EE_u\left[
\left(\max_{u\leq s\leq n+1}
\norm{Y_s-e_i}_\infty\right)
\sum_{t=u}^n r_{t,i}\partial_{x_i}p_i(x_t)
\right]\leq\frac12
\EE_u\left[
\sum_{t=u}^n r_{t,i}\partial_{x_i}p_i(x_t)
\right].
\end{aligned}
\end{equation}

If \(\sum_{t=u}^n r_{t,i}=0\), then \(r_{t,i}=0\)
for every \(t=u,\ldots,n\), and both sides of
\eqref{eq:weighted-deviation-goal} vanish.
Suppose henceforth that
\(\sum_{t=u}^n r_{t,i}>0\).

To bound the expectation of the product in
\eqref{eq:weighted-deviation-goal}, we apply conditional
H\"older's inequality with exponents \(m>1\) and
\(m/(m-1)\). We obtain
\[
\begin{aligned}
&\EE_u\left[
\max_{u\leq s\leq n+1}
\norm{Y_s-e_i}_\infty
\sum_{t=u}^n r_{t,i}\partial_{x_i}p_i(x_t)
\right]\leq
\EE_u\left[
\max_{u\leq s\leq n+1}
\norm{Y_s-e_i}_\infty^m
\right]^{\frac1m}
\EE_u\left[
\left(\sum_{t=u}^n
r_{t,i}\partial_{x_i}p_i(x_t)\right)^{\frac{m}{m-1}}
\right]^{\frac{m-1}{m}}.
\end{aligned}
\]
We first bound the second term. By
\eqref{eq:selection-gradient} and
\eqref{eq:inverse-curvature}, $0\leq\partial_{x_i}p_i(x_t)
\leq\frac{1}{\phi''(p_{t,i})}
\leq p_{t,i}^{3/2}\leq1$.
Therefore,
\[
\begin{aligned}
&\left(\sum_{t=u}^n
r_{t,i}\partial_{x_i}p_i(x_t)\right)^{\frac{m}{m-1}}=\left(\sum_{t=u}^n
r_{t,i}\partial_{x_i}p_i(x_t)\right)^{\frac{1}{m-1}}
\sum_{t=u}^n r_{t,i}\partial_{x_i}p_i(x_t)\leq
\left(\sum_{t=u}^n r_{t,i}\right)^{\frac{1}{m-1}}
\sum_{t=u}^n r_{t,i}\partial_{x_i}p_i(x_t).
\end{aligned}
\]
Taking conditional expectations given \(\cF_u\) and
raising both sides to the power \((m-1)/m\), we obtain
\[
\begin{aligned}
&\EE_u\left[
\left(\sum_{t=u}^n
r_{t,i}\partial_{x_i}p_i(x_t)\right)^{\frac{m}{m-1}}
\right]^{\frac{m-1}{m}}\leq
\left(\sum_{t=u}^n r_{t,i}\right)^{\frac{1}{m}}
\EE_u\left[
\sum_{t=u}^n r_{t,i}\partial_{x_i}p_i(x_t)
\right]^{\frac{m-1}{m}},
\end{aligned}
\]
where we used the fact that the reward table is fixed.

Substituting this upper bound into H\"older's inequality
gives
\begin{equation}
\label{eq:weighted-deviation-holder}
\begin{aligned}
&\EE_u\left[
\left(\max_{u\leq s\leq n+1}
\norm{Y_s-e_i}_\infty\right)
\sum_{t=u}^n r_{t,i}\partial_{x_i}p_i(x_t)
\right]\\
&\leq
\EE_u\left[
\max_{u\leq s\leq n+1}
\norm{Y_s-e_i}_\infty^m
\right]^{1/m}
\left(\sum_{t=u}^n r_{t,i}\right)^{1/m}
\EE_u\left[
\sum_{t=u}^n r_{t,i}\partial_{x_i}p_i(x_t)
\right]^{(m-1)/m}.
\end{aligned}
\end{equation}

Comparing the right-hand sides of
\eqref{eq:weighted-deviation-holder} and
\eqref{eq:weighted-deviation-goal}, it suffices to
establish that
\[
\EE_u\left[
\max_{u\leq s\leq n+1}
\norm{Y_s-e_i}_\infty^m
\right]^{1/m}
\left(\sum_{t=u}^n r_{t,i}\right)^{1/m}
\leq\frac12
\EE_u\left[
\sum_{t=u}^n r_{t,i}\partial_{x_i}p_i(x_t)
\right]^{1/m}.
\]
Raising both sides to the power \(m\) and dividing by
\(\sum_{t=u}^n r_{t,i}>0\), we obtain the equivalent
condition
\[
\EE_u\left[
\max_{u\leq s\leq n+1}
\norm{Y_s-e_i}_\infty^m
\right]
\leq
\left(\frac12\right)^m
\frac{
\EE_u\left[
\sum_{t=u}^n r_{t,i}\partial_{x_i}p_i(x_t)
\right]}
{\sum_{t=u}^n r_{t,i}}.
\]
The following lemma establishes a slightly stronger
bound with \(29/60<1/2\) for \(m=19\log(2k)\).

\begin{lemma}
\label{lem:score-moment}
For \(m=19\log(2k)\), every \(0<\eta_0\leq1/100\), and
every \(u\in[n]\) with \(\sum_{t=u}^n r_{t,i}>0\), we have
almost surely
\begin{equation}
\label{eq:relative-moment}
\EE_u\left[\max_{u\leq s\leq n+1}\norm{Y_s-e_i}_\infty^m\right]
\leq
\left(\frac{29}{60}\right)^m
\frac{\EE_u\left[\sum_{t=u}^n r_{t,i}\partial_{x_i}p_i(x_t)\right]}
{\sum_{t=u}^n r_{t,i}}.
\end{equation}
\end{lemma}

Taking the \(m\)-th root of both sides of
\eqref{eq:relative-moment}, we obtain
\[
\EE_u\left[
\max_{u\leq s\leq n+1}
\norm{Y_s-e_i}_\infty^m
\right]^{1/m}
\leq
\frac{29}{60}
\left(
\frac{
\EE_u\left[
\sum_{t=u}^n r_{t,i}\partial_{x_i}p_i(x_t)
\right]}
{\sum_{t=u}^n r_{t,i}}
\right)^{1/m}.
\]
Substituting this bound into
\eqref{eq:weighted-deviation-holder}, we obtain
\[
\begin{aligned}
&\EE_u\left[
\left(\max_{u\leq s\leq n+1}
\norm{Y_s-e_i}_\infty\right)
\sum_{t=u}^n r_{t,i}\partial_{x_i}p_i(x_t)
\right]\\
\leq&\frac{29}{60}
\left(
\frac{
\EE_u\left[
\sum_{t=u}^n r_{t,i}\partial_{x_i}p_i(x_t)
\right]}
{\sum_{t=u}^n r_{t,i}}
\right)^{1/m}
\left(\sum_{t=u}^n r_{t,i}\right)^{1/m}
\EE_u\left[
\sum_{t=u}^n r_{t,i}\partial_{x_i}p_i(x_t)
\right]^{(m-1)/m}\\
=&\frac{29}{60}
\EE_u\left[
\sum_{t=u}^n r_{t,i}\partial_{x_i}p_i(x_t)
\right]^{1/m+(m-1)/m}=\frac{29}{60}
\EE_u\left[
\sum_{t=u}^n r_{t,i}\partial_{x_i}p_i(x_t)
\right],
\end{aligned}
\]
which establishes \eqref{eq:weighted-deviation-goal}
since \(29/60<1/2\). Returning to \eqref{eq:score-lower-bound}, we conclude
that
\[
\begin{aligned}
\frac{\partial f_u(x_u,b)}{\partial x_i}
&\geq\alpha\EE_u\left[
\sum_{t=u}^n r_{t,i}\partial_{x_i}p_i(x_t)
\right]-2\alpha\cdot\frac{29}{60}
\EE_u\left[
\sum_{t=u}^n r_{t,i}\partial_{x_i}p_i(x_t)
\right]=\frac{\alpha}{30}
\EE_u\left[
\sum_{t=u}^n r_{t,i}\partial_{x_i}p_i(x_t)
\right]\geq0.
\end{aligned}
\]
Since \(u\in[n]\) was arbitrary,
\eqref{eq:score-monotonicity-goal} holds almost surely
for every \(u\in[n]\).

Finally, since \(f_{n+1}\equiv0\), substituting the
nonnegativity of the score derivatives into
\eqref{eq:bid-derivative} yields
\[
\frac{\partial R_{i,n}(\pi^\dagger;b,r)}{\partial b_i}
=
\eta\sum_{t=1}^n r_{t,i}
\EE\left[
\frac{2V_t\one_{\{I_t=i\}}}{q_{t,i}}
\frac{\partial f_{t+1}(x_{t+1},b)}{\partial x_i}
\right]
\geq0.
\]
It remains to verify continuity at \(b_i=0,1\).
Starting from \(f_{n+1}\equiv0\), suppose that \(f_{t+1}\)
is continuous in \((x,b_i)\) on \(\RR^k\times[0,1]\).
The updated scores are continuous in \((x,b_i)\) for each
\(v\in[0,1]\) since \(q_j(x)\geq\beta\).
Moreover, \(0\leq f_{t+1}\leq n-t\) because each remaining
round contributes at most one unit of raw reward.
Dominated convergence in \eqref{eq:continuation-recursion}
proves continuity of \(f_t\) on the same domain.
By backward induction, \(R_{i,n}(\pi^\dagger;b,r)=f_1(0,b)\)
is continuous on \([0,1]\) as a function of \(b_i\).
The mean value theorem and the nonnegative derivative
on \((0,1)\) now imply
\[
R_{i,n}(\pi^\dagger;b,r)
\leq
R_{i,n}(\pi^\dagger;b',r)
\]
for any two bid profiles \(b,b'\in[0,1]^k\) satisfying
\(b_{-i}=b'_{-i}\) and \(b_i\leq b'_i\).
Since \(i\), \(r\), and \(n\) were arbitrary, the proposed
policy is ex-post monotone for every prefix of the horizon.
\end{proof}

\begin{proof}[Proof of Theorem~\ref{thm:regret}]
Fix \(b\in[0,1]^k\) and \(r\in[0,1]^{T\times k}\).
Fix any \(i^*\in\argmax_{i\in[k]}\sum_{t=1}^T b_i r_{t,i}\).
Our goal is to bound
\[
\operatorname{Reg}_T(\pi^\dagger;b,r)
=\sum_{t=1}^T b_{i^*}r_{t,i^*}
-\EE_{\pi^\dagger}\left[\sum_{t=1}^T b_{I_t}r_{t,I_t}\right]
\]
uniformly over \(b\) and \(r\).
Since \(0\leq b_jr_{t,j}\leq1\), the regret is at most \(T\).
If \(T<4k\log(2k)\), then \(T<2\sqrt{kT\log(2k)}\).
It therefore suffices to prove the square-root bound for
\(T\geq4k\log(2k)\).

We first express both rewards in terms of \(\widehat g_t\).
All expectations below are taken under \(\pi^\dagger\).
Since \(i^*\) is fixed before the learner's random draws,
Lemma~\ref{lem:randomized-estimator} gives
\(\EE_t[\widehat g_{t,i^*}]=b_{i^*}r_{t,i^*}\).
Since \(q_t\) is \(\cF_t\)-measurable, the same lemma gives
\[
\begin{aligned}
\EE_t[\dotp{q_t}{\widehat g_t}]
&=\sum_{j=1}^k q_{t,j}\EE_t[\widehat g_{t,j}]
=\sum_{j=1}^k q_{t,j}b_jr_{t,j}=\sum_{j=1}^k\PP_t(I_t=j)b_jr_{t,j}
=\EE_t[b_{I_t}r_{t,I_t}].
\end{aligned}
\]
Taking expectations and summing over \(t\), we obtain $\operatorname{Reg}_T(\pi^\dagger;b,r)
=\EE\left[\sum_{t=1}^T
\left(\widehat g_{t,i^*}-\dotp{q_t}{\widehat g_t}\right)
\right]$.
To separate the effects of score updates and uniform
exploration, we compare the sampling distribution \(q_t\)
with the FTRL distributions \(p_t=p(x_t)\) and
\(p_{t+1}=p(x_{t+1})\) before and after the update.
For \(t=T\), we evaluate \(p(x_{T+1})\) using the final
score vector. Adding and subtracting
\(\dotp{p_{t+1}}{\widehat g_t}\) and
\(\dotp{p_t}{\widehat g_t}\), we obtain
\begin{equation}
\label{eq:regret-decomposition}
\begin{aligned}
\operatorname{Reg}_T(\pi^\dagger;b,r)
&=\underbrace{\EE\left[\sum_{t=1}^T
\left(\widehat g_{t,i^*}-\dotp{p_{t+1}}{\widehat g_t}\right)
\right]}_{\text{Term I}}+\underbrace{\EE\left[\sum_{t=1}^T
\dotp{p_{t+1}-p_t}{\widehat g_t}\right]}_{\text{Term II}}
+\underbrace{\EE\left[\sum_{t=1}^T
\dotp{p_t-q_t}{\widehat g_t}\right]}_{\text{Term III}}.
\end{aligned}
\end{equation}

\emph{Step I. Bounding Term I by FTRL optimality.}

To compare \(p_{t+1}\) with the best fixed arm, we first
relate \(\dotp{p_{t+1}}{\widehat g_t}\) to the change in
the optimal value of \eqref{eq:ftrl}. Since \(p_t\) is
optimal at \(x_t\) and \(p_{t+1}\in\Delta_k\),
\[
\dotp{p_t}{x_t}-\sum_{j=1}^k\phi(p_{t,j})
\geq
\dotp{p_{t+1}}{x_t}-\sum_{j=1}^k\phi(p_{t+1,j}).
\]
Using \(x_{t+1}-x_t=\eta\widehat g_t\) and rearranging
the preceding inequality, we obtain
\[
\begin{aligned}
\eta\dotp{p_{t+1}}{\widehat g_t}
&=\dotp{p_{t+1}}{x_{t+1}}-\dotp{p_{t+1}}{x_t}\geq(\dotp{p_{t+1}}{x_{t+1}}
-\sum_{j=1}^k\phi(p_{t+1,j}))
-(\dotp{p_t}{x_t}-\sum_{j=1}^k\phi(p_{t,j})).
\end{aligned}
\]
Summing over \(t=1,\ldots,T\) cancels all intermediate
optimal values. Since \(x_1=0\), symmetry and strict
convexity of \(\phi\) imply \(p_{1,j}=1/k\) for all \(j\).
Hence
\[
\begin{aligned}
\eta\sum_{t=1}^T\dotp{p_{t+1}}{\widehat g_t}
&\geq \dotp{p_{T+1}}{x_{T+1}}
-\sum_{j=1}^k\phi(p_{T+1,j})
-\dotp{p_1}{x_1}+\sum_{j=1}^k\phi(p_{1,j})\\
&=\dotp{p_{T+1}}{x_{T+1}}
-\sum_{j=1}^k\phi(p_{T+1,j})
+k\phi(1/k).
\end{aligned}
\]
At \(x_{T+1}\), comparing \(p_{T+1}\) with the feasible
vector \(e_{i^*}\) in \eqref{eq:ftrl} gives
\[
\begin{aligned}
\dotp{p_{T+1}}{x_{T+1}}-\sum_{j=1}^k\phi(p_{T+1,j})\geq x_{T+1,i^*}-\phi(1)-(k-1)\phi(0)=\eta\sum_{t=1}^T\widehat g_{t,i^*}-\phi(1),
\end{aligned}
\]
where the equality uses \(\phi(0)=0\) and
\(x_{T+1}=\eta\sum_{t=1}^T\widehat g_t\).
Combining the last two inequalities and rearranging gives
\[
\eta\sum_{t=1}^T
\left(\widehat g_{t,i^*}-\dotp{p_{t+1}}{\widehat g_t}\right)
\leq\phi(1)-k\phi(1/k).
\]
Taking expectations, dividing by \(\eta\), and using
\eqref{eq:modified-tsallis}, we obtain
\begin{equation}
\label{eq:regret-term-I}
\begin{aligned}
\text{Term I}
&\leq\frac{\phi(1)-k\phi(1/k)}{\eta}=\frac{-2-1/\sqrt{k}-k(2/k-5/\sqrt{k})}{\eta}
=\frac{5\sqrt{k}-4-1/\sqrt{k}}{\eta}
\leq\frac{5\sqrt{k}}{\eta}.
\end{aligned}
\end{equation}

\emph{Step II. Bounding Term II using one-step stability.}

The distribution \(p_{t+1}\) depends on \(\widehat g_t\)
through the score update. We therefore bound
\(\dotp{p_{t+1}-p_t}{\widehat g_t}\) before taking
conditional expectations.

On the event \(\{I_t=j\}\), the update is
\(x_{t+1}=x_t+\eta\widehat g_{t,j}e_j\).
By Lemma~\ref{lem:selection-sensitivity}, \(p_j\) is
continuously differentiable. Applying the fundamental
theorem of calculus along \(x_t+s e_j\), we obtain
\[
(p_{t+1,j}-p_{t,j})\widehat g_{t,j}
=\widehat g_{t,j}\int_0^{\eta\widehat g_{t,j}}
\partial_{x_j}p_j(x_t+s e_j)\ ds.
\]
For \(j\neq I_t\), both sides vanish because
\(\widehat g_{t,j}=0\). Summing over \(j\) gives
\[
\dotp{p_{t+1}-p_t}{\widehat g_t}
=\sum_{j=1}^k\widehat g_{t,j}
\int_0^{\eta\widehat g_{t,j}}
\partial_{x_j}p_j(x_t+s e_j)\ ds.
\]

By Lemma~\ref{lem:randomized-estimator},
\(0\leq\eta\widehat g_{t,j}\leq2\eta/q_j(x_t)\).
Since \(\eta_0=1/100\), the sharper diagonal bound in
Lemma~\ref{lem:one-step-stability} applies throughout
each interval of integration. By \eqref{eq:selection-gradient},
for every \(0\leq s\leq\eta\widehat g_{t,j}\),
\[
\partial_{x_j}p_j(x_t+s e_j)
\leq1.05\partial_{x_j}p_j(x_t)
\leq\frac{1.05}{\phi''(p_{t,j})}.
\]
Since \(\widehat g_{t,j}\geq0\), we obtain
\[
\begin{aligned}
\dotp{p_{t+1}-p_t}{\widehat g_t}
&\leq\sum_{j=1}^k\widehat g_{t,j}
\int_0^{\eta\widehat g_{t,j}}
\frac{1.05}{\phi''(p_{t,j})}\ ds
=1.05\eta\sum_{j=1}^k
\frac{\widehat g_{t,j}^2}{\phi''(p_{t,j})}.
\end{aligned}
\]
Since \(p_t\) is \(\cF_t\)-measurable, the conditional
second moment in Lemma~\ref{lem:randomized-estimator} gives
\[
\begin{aligned}
\EE_t[\dotp{p_{t+1}-p_t}{\widehat g_t}]
&\leq1.05\eta\sum_{j=1}^k
\frac{\EE_t[\widehat g_{t,j}^2]}{\phi''(p_{t,j})}=1.05\eta\sum_{j=1}^k
\frac{4b_j^2r_{t,j}^2}{3q_{t,j}\phi''(p_{t,j})}
=1.4\eta\sum_{j=1}^k
\frac{b_j^2r_{t,j}^2}{q_{t,j}\phi''(p_{t,j})}.
\end{aligned}
\]

By \eqref{eq:inverse-curvature},
\(1/\phi''(p_{t,j})\leq p_{t,j}^{3/2}\).
Since \(T\geq4k\log(2k)\), we have
\(k\beta=\sqrt{k\log(2k)/T}\leq1/2\), so
\(q_{t,j}=(1-k\beta)p_{t,j}+\beta\geq p_{t,j}/2\).
Using \(b_jr_{t,j}\leq1\) and the Cauchy-Schwarz
inequality, we obtain
\[
\begin{aligned}
\sum_{j=1}^k\frac{b_j^2r_{t,j}^2}{q_{t,j}\phi''(p_{t,j})}
&\leq2\sum_{j=1}^k\frac{p_{t,j}^{3/2}}{p_{t,j}}
=2\sum_{j=1}^k\sqrt{p_{t,j}}\leq2\sqrt{k\sum_{j=1}^k p_{t,j}}=2\sqrt{k}.
\end{aligned}
\]
Thus \(\EE_t[\dotp{p_{t+1}-p_t}{\widehat g_t}]
\leq1.4\eta\cdot2\sqrt{k}=2.8\eta\sqrt{k}\).
By the tower property,
\begin{equation}
\label{eq:regret-term-II}
\text{Term II}
=\sum_{t=1}^T\EE\left[
\EE_t[\dotp{p_{t+1}-p_t}{\widehat g_t}]
\right]
\leq2.8\eta T\sqrt{k}.
\end{equation}

\emph{Step III. Bounding Term III and completing the proof.}

Both \(p_t\) and \(q_t\) are \(\cF_t\)-measurable.
By Lemma~\ref{lem:randomized-estimator} and
\eqref{eq:sampling-distribution},
\[
\begin{aligned}
\EE_t[\dotp{p_t-q_t}{\widehat g_t}]
&=\sum_{j=1}^k(p_{t,j}-q_{t,j})\EE_t[\widehat g_{t,j}]=\sum_{j=1}^k(k\beta p_{t,j}-\beta)b_jr_{t,j}\leq k\beta\sum_{j=1}^k p_{t,j}=k\beta,
\end{aligned}
\]
where the inequality uses \(0\leq b_jr_{t,j}\leq1\).
Taking expectations and summing over \(t\) gives
\begin{equation}
\label{eq:regret-term-III}
\text{Term III}
=\sum_{t=1}^T\EE\left[
\EE_t[\dotp{p_t-q_t}{\widehat g_t}]
\right]
\leq k\beta T.
\end{equation}

Substituting \eqref{eq:regret-term-I},
\eqref{eq:regret-term-II}, and \eqref{eq:regret-term-III}
into \eqref{eq:regret-decomposition} and using the choices
of \(\eta\) and \(\beta\) in Algorithm~\ref{alg:main}, we obtain
\[
\begin{aligned}
\operatorname{Reg}_T(\pi^\dagger;b,r)
&\leq\frac{5\sqrt{k}}{\eta}+2.8\eta T\sqrt{k}+k\beta T=\frac{5}{\eta_0}\sqrt{kT\log(2k)}
+2.8\eta_0\sqrt{\frac{kT}{\log(2k)}}
+\sqrt{kT\log(2k)}\\
&=\left(\frac{5}{\eta_0}
+\frac{2.8\eta_0}{\log(2k)}+1\right)\sqrt{kT\log(2k)}.
\end{aligned}
\]
Since \(k\geq2\), we have \(\log(2k)\geq\log4\).
Thus the absolute constant $C=\frac{5}{\eta_0}+\frac{2.8\eta_0}{\log4}+1$ bounds the coefficient for every \(k\geq2\).
Since \(\eta_0=1/100\), we have \(C>2\), so the same
bound holds for \(T<4k\log(2k)\).
Combining the square-root bound with the bound of \(T\)
and taking the supremum over \(b\) and \(r\), we conclude
that
\[
\begin{aligned}
\operatorname{Reg}_T(\pi^\dagger)
&=\sup_{\substack{b\in[0,1]^k\\r\in[0,1]^{T\times k}}}
\operatorname{Reg}_T(\pi^\dagger;b,r)\leq\min\left\{T,C\sqrt{kT\log(2k)}\right\}
\leq C\min\left\{T,\sqrt{kT\log(2k)}\right\}.
\end{aligned}\qedhere
\]
\end{proof}

\section{Proofs of Lemmas in Appendix \ref{app:proofs_thm}}
\label{app:monotonicity-lemmas}

In this section, \(k\geq2\) and \(T\geq4k\log(2k)\).
We use the parameters of Algorithm~\ref{alg:main}.
The derivative \(\partial_{x_j}\) is taken with respect to score
coordinate \(j\), and \(\PP_t\) denotes probability conditional
on \(\cF_t\).

\begin{proof}[Proof of Lemma~\ref{lem:one-step-stability}]
Fix \(x\in\RR^k\), \(j\in[k]\), and
\(0\leq s\leq2\eta/q_j(x)\).
To compare the derivatives of the selection probabilities
before and after increasing the score of arm \(j\) by \(s\),
recall from \eqref{eq:selection-gradient} that
\[
\begin{aligned}
\phi''(p_j(x))\partial_{x_j}p_j(x)
&=1-\frac{1/\phi''(p_j(x))}
{\sum_{\ell=1}^k1/\phi''(p_\ell(x))},\\
\phi''(p_i(x))|\partial_{x_j}p_i(x)|
&=\frac{1/\phi''(p_j(x))}
{\sum_{\ell=1}^k1/\phi''(p_\ell(x))}
\ \text{for }i\neq j.
\end{aligned}
\]

By Lemma~\ref{lem:selection-sensitivity}, we have $p_j(x+s e_j)\geq p_j(x),\
p_\ell(x+s e_j)\leq p_\ell(x)
\ \text{for every }\ell\neq j$.

Since \(\phi''(v)\) is decreasing in \(v\) by
\eqref{eq:inverse-curvature}, we obtain
\[
\begin{aligned}
\frac{1/\phi''(p_j(x+s e_j))}
{\sum_{\ell=1}^k1/\phi''(p_\ell(x+s e_j))}=&\left(1+\sum_{\ell\neq j}
\frac{\phi''(p_j(x+s e_j))}
{\phi''(p_\ell(x+s e_j))}\right)^{-1}\\
\geq&\left(1+\sum_{\ell\neq j}
\frac{\phi''(p_j(x))}
{\phi''(p_\ell(x))}\right)^{-1}=\frac{1/\phi''(p_j(x))}
{\sum_{\ell=1}^k1/\phi''(p_\ell(x))}.
\end{aligned}
\]
Substituting this inequality into the two derivative
identities above, we obtain
\[
\begin{aligned}
\phi''(p_j(x+s e_j))\partial_{x_j}p_j(x+s e_j)
&\leq\phi''(p_j(x))\partial_{x_j}p_j(x),\\
\phi''(p_i(x+s e_j))|\partial_{x_j}p_i(x+s e_j)|
&\geq\phi''(p_i(x))|\partial_{x_j}p_i(x)|
\ \text{for }i\neq j.
\end{aligned}
\]
Since \(\partial_{x_j}p_j(x)>0\) and
\(\partial_{x_j}p_i(x)<0\) for \(i\neq j\),
we conclude that
\[
\begin{aligned}
\frac{\partial_{x_j}p_j(x+s e_j)}
{\partial_{x_j}p_j(x)}
&\leq\frac{\phi''(p_j(x))}
{\phi''(p_j(x+s e_j))},\ \frac{|\partial_{x_j}p_i(x+s e_j)|}
{|\partial_{x_j}p_i(x)|}
\geq\frac{\phi''(p_i(x))}
{\phi''(p_i(x+s e_j))}
\ \text{for }i\neq j.
\end{aligned}
\]
To bound the two curvature ratios, we first establish
bounds on the changes in the selection probabilities.
By \eqref{eq:selection-gradient} and
\(1/\phi''(v)\leq v^{3/2}\), for every \(\ell\in[k]\),
\[
\left|\frac{d}{ds}p_\ell(x+s e_j)^{-1/2}\right|
=\frac{|\partial_{x_j}p_\ell(x+s e_j)|}
{2p_\ell(x+s e_j)^{3/2}}
\leq\frac{1}{2p_\ell(x+s e_j)^{3/2}\phi''(p_\ell(x+s e_j))}
\leq\frac12.
\]
Integrating from \(0\) to \(s\) yields
\begin{equation}
\label{eq:app-probability-change}
\left|p_\ell(x+s e_j)^{-1/2}-p_\ell(x)^{-1/2}\right|\leq s/2.
\end{equation}
For the selected coordinate, \(p_j(x)\leq2q_j(x)\) and
\(q_j(x)\geq\beta\) imply
\[
\frac{\sqrt{p_j(x)}}{q_j(x)}
\leq\frac{\sqrt{2q_j(x)}}{q_j(x)}
=\sqrt{\frac{2}{q_j(x)}}\leq\sqrt{\frac{2}{\beta}}.
\]
Since \(s\leq2\eta/q_j(x)\), we have
\[
s\sqrt{p_j(x)}
\leq\frac{2\sqrt2\eta}{\sqrt\beta}
=\frac{2\sqrt2\eta_0}{\log(2k)}
\left(\frac{k\log(2k)}{T}\right)^{1/4}\leq1,
\ \
s\leq\frac{2\eta}{\beta}=\frac{2\eta_0\sqrt{k}}{\log(2k)}.
\]
Here \(T\geq4k\log(2k)\) and \(\eta_0\leq1/16\) give
\(s\sqrt{p_j(x)}\leq2\eta_0/\log(2k)\leq1\).

We first establish an upper bound on \(p_j(x+s e_j)\).
Taking \(\ell=j\) in \eqref{eq:app-probability-change}
and using \(s\sqrt{p_j(x)}\leq1\), we obtain
\[
\begin{aligned}
\frac{1}{\sqrt{p_j(x+s e_j)}}\geq\frac{1}{\sqrt{p_j(x)}}-\frac{s}{2}=\frac{1-s\sqrt{p_j(x)}/2}{\sqrt{p_j(x)}}\geq\frac{1}{2\sqrt{p_j(x)}}>0.
\end{aligned}
\]
Taking reciprocals and squaring both sides yields
\[
p_j(x+s e_j)
\leq\frac{p_j(x)}{(1-s\sqrt{p_j(x)}/2)^2}
\leq4p_j(x).
\]

We next establish a lower bound on \(p_i(x+s e_j)\)
for every \(i\neq j\). Since \(p_i(x)\leq1\) and
\(s\leq2\eta_0\sqrt{k}/\log(2k)\), we have
\[
1+\frac{s\sqrt{p_i(x)}}{2}
\leq1+\frac{\eta_0\sqrt{k}}{\log(2k)}
\leq2\sqrt{k},
\]
where the last inequality follows from
\(\eta_0\leq1/16\) and \(k\geq2\).
Taking \(\ell=i\) in \eqref{eq:app-probability-change},
we obtain
\[
\begin{aligned}
\frac{1}{\sqrt{p_i(x+s e_j)}}
&\leq\frac{1}{\sqrt{p_i(x)}}+\frac{s}{2}=\frac{1+s\sqrt{p_i(x)}/2}{\sqrt{p_i(x)}}\leq\frac{2\sqrt{k}}{\sqrt{p_i(x)}}.
\end{aligned}
\]
Taking reciprocals and squaring both sides yields
\[
p_i(x+s e_j)
\geq\frac{p_i(x)}{(1+s\sqrt{p_i(x)}/2)^2}
\geq\frac{p_i(x)}{4k}.
\]

We now use the bounds on the selection probabilities to
bound the corresponding curvature ratios.
By \eqref{eq:inverse-curvature}, for every \(v\in(0,1)\),
we have
\[
\begin{aligned}
v^{5/3}\phi''(v)
&=\frac{v^{5/3}}
{\min\{k^{1/6}v^{5/3},v^{3/2}\}}=\max\{k^{-1/6},v^{1/6}\}.
\end{aligned}
\]
Therefore, \(v^{5/3}\phi''(v)\) is nondecreasing in \(v\).

For arm \(j\), by Lemma~\ref{lem:selection-sensitivity}
and the upper bound on \(p_j(x+s e_j)\) established above,
we have
\[
p_j(x)\leq p_j(x+s e_j)\leq4p_j(x).
\]
Since \(v^{5/3}\phi''(v)\) is nondecreasing in \(v\), we have $p_j(x)^{5/3}\phi''(p_j(x))
\leq
p_j(x+s e_j)^{5/3}\phi''(p_j(x+s e_j))$.

Dividing both sides by
\(p_j(x)^{5/3}\phi''(p_j(x+s e_j))>0\), we obtain
\[
\begin{aligned}
\frac{\phi''(p_j(x))}
{\phi''(p_j(x+s e_j))}
&\leq
\left(\frac{p_j(x+s e_j)}{p_j(x)}\right)^{5/3}\leq4^{5/3}.
\end{aligned}
\]

For every arm \(i\neq j\), by
Lemma~\ref{lem:selection-sensitivity} and the lower bound
on \(p_i(x+s e_j)\) established above, we have
\[
\frac{p_i(x)}{4k}\leq p_i(x+s e_j)\leq p_i(x).
\]
The monotonicity of \(v^{5/3}\phi''(v)\) implies that $p_i(x)^{5/3}\phi''(p_i(x))
\geq
p_i(x+s e_j)^{5/3}\phi''(p_i(x+s e_j))$.

Dividing both sides by
\(p_i(x)^{5/3}\phi''(p_i(x+s e_j))>0\), we obtain
\[
\begin{aligned}
\frac{\phi''(p_i(x))}
{\phi''(p_i(x+s e_j))}
&\geq
\left(\frac{p_i(x+s e_j)}{p_i(x)}\right)^{5/3}\geq(4k)^{-5/3}.
\end{aligned}
\]

Finally, substituting these curvature bounds into the
derivative inequalities established at the beginning of
the proof, we obtain
\[
\begin{aligned}
\frac{\partial_{x_j}p_j(x+s e_j)}
{\partial_{x_j}p_j(x)}
&\leq\frac{\phi''(p_j(x))}
{\phi''(p_j(x+s e_j))}
\leq4^{5/3},\\
\frac{|\partial_{x_j}p_i(x+s e_j)|}
{|\partial_{x_j}p_i(x)|}
&\geq\frac{\phi''(p_i(x))}
{\phi''(p_i(x+s e_j))}
\geq(4k)^{-5/3}
\ \text{for }i\neq j.
\end{aligned}
\]
Since \(\partial_{x_j}p_j(x)>0\) and
\(|\partial_{x_j}p_i(x)|>0\) for \(i\neq j\) by
Lemma~\ref{lem:selection-sensitivity}, multiplying both
sides of each inequality by its respective denominator
yields
\[
\begin{aligned}
\partial_{x_j}p_j(x+s e_j)
&\leq4^{5/3}\partial_{x_j}p_j(x),\ |\partial_{x_j}p_i(x+s e_j)|\geq(4k)^{-5/3}|\partial_{x_j}p_i(x)|
\ \text{for }i\neq j.
\end{aligned}
\]
It remains to prove the sharper bounds for
\(0<\eta_0\leq1/100\). By the derivative and curvature
comparisons above, it suffices to show that
\[
p_j(x+s e_j)\leq1.02p_j(x),\
p_i(x+s e_j)\geq0.98p_i(x)
\ \text{for every }i\neq j,
\]
since \(1.02^{5/3}<1.05\) and \(0.98^{5/3}>0.95\).
For arm \(j\), recall that $s\sqrt{p_j(x)}
\leq\frac{2\eta_0}{\log(2k)}
\leq\frac{1}{50\log4}<0.015$.

Using the upper bound on \(p_j(x+s e_j)\) obtained
from \eqref{eq:app-probability-change}, we have
\[
\frac{p_j(x+s e_j)}{p_j(x)}
\leq\frac{1}{(1-s\sqrt{p_j(x)}/2)^2}
\leq\frac{1}{(1-0.015/2)^2}
<1.02.
\]

For every \(i\neq j\), we bound the decrease in \(p_i\)
in terms of \(s\sqrt{p_j(x)}\).
For every \(0\leq v\leq s\), the symmetry of the
Jacobian in \eqref{eq:selection-gradient} and the bound
\(1/\phi''(p)\leq p^{3/2}\) in \eqref{eq:inverse-curvature}
give
\[
\begin{aligned}
|\partial_{x_j}p_i(x+v e_j)|
&=|\partial_{x_i}p_j(x+v e_j)|\leq\min\left\{
\frac{1}{\phi''(p_i(x+v e_j))},
\frac{1}{\phi''(p_j(x+v e_j))}
\right\}\\
&\leq\min\{p_i(x+v e_j),p_j(x+v e_j)\}^{3/2}\leq p_i(x+v e_j)\sqrt{p_j(x+v e_j)}.
\end{aligned}
\]
Since \(p_i(x+v e_j)\leq p_i(x)\) and
\(p_j(x+v e_j)\leq p_j(x+s e_j)\leq1.02p_j(x)\),
integrating over \(v\in[0,s]\) yields
\[
\begin{aligned}
p_i(x)-p_i(x+s e_j)
&=-\int_0^s\partial_{x_j}p_i(x+v e_j)\ dv=\int_0^s|\partial_{x_j}p_i(x+v e_j)|\ dv\\
&\leq s p_i(x)\sqrt{1.02p_j(x)}\leq0.015\sqrt{1.02}p_i(x)
\leq0.02p_i(x).
\end{aligned}
\]
Consequently, \(p_i(x+s e_j)\geq0.98p_i(x)\).
Substituting the two probability bounds into the
derivative and curvature comparisons above, we obtain
\[
\begin{aligned}
\frac{\partial_{x_j}p_j(x+s e_j)}
{\partial_{x_j}p_j(x)}
&\leq\frac{\phi''(p_j(x))}
{\phi''(p_j(x+s e_j))}
\leq\left(\frac{p_j(x+s e_j)}{p_j(x)}\right)^{5/3}
\leq1.02^{5/3}<1.05,\\
\frac{|\partial_{x_j}p_i(x+s e_j)|}
{|\partial_{x_j}p_i(x)|}
&\geq\frac{\phi''(p_i(x))}
{\phi''(p_i(x+s e_j))}
\geq\left(\frac{p_i(x+s e_j)}{p_i(x)}\right)^{5/3}
\geq0.98^{5/3}>0.95
\ \text{for }i\neq j.
\end{aligned}
\]
Multiplying the first inequality by
\(\partial_{x_j}p_j(x)>0\) and the second by
\(|\partial_{x_j}p_i(x)|>0\) proves the two sharper bounds.
\end{proof}

\begin{proof}[Proof of Lemma~\ref{lem:martingale-representation}]
Fix \(u\in[n]\). Our goal is to show that
\(\{Y_t\}_{t=u}^{n+1}\) is a martingale and that
\[
\frac{\partial f_u(x_u,b)}{\partial x_i}
=
\alpha\EE_u\left[
\sum_{t=u}^n r_{t,i}
\dotp{\nabla_x p_i(x_t)}{Y_t}
\right].
\]
To establish \eqref{eq:score-representation}, it suffices
to prove that, for every \(t=u,\ldots,n\),
\[
\begin{aligned}
\dotp{\nabla_x f_t(x_t,b)}{Y_t}
&=\alpha r_{t,i}\dotp{\nabla_x p_i(x_t)}{Y_t}+\EE_t\left[
\dotp{\nabla_x f_{t+1}(x_{t+1},b)}{Y_{t+1}}
\right].
\end{aligned}
\]

To see why, suppose that the above recursion holds.
Taking conditional expectations with respect to \(\cF_u\)
on both sides and applying the tower property, we obtain
\[
\begin{aligned}
&\EE_u\left[\dotp{\nabla_x f_t(x_t,b)}{Y_t}\right]
-\EE_u\left[
\dotp{\nabla_x f_{t+1}(x_{t+1},b)}{Y_{t+1}}
\right]=\alpha r_{t,i}
\EE_u\left[\dotp{\nabla_x p_i(x_t)}{Y_t}\right].
\end{aligned}
\]
Summing over \(t=u,\ldots,n\), we obtain
\[
\begin{aligned}
\alpha\EE_u\left[
\sum_{t=u}^n r_{t,i}
\dotp{\nabla_x p_i(x_t)}{Y_t}
\right]&=\sum_{t=u}^n\EE_u\left[
\dotp{\nabla_x f_t(x_t,b)}{Y_t}
-\dotp{\nabla_x f_{t+1}(x_{t+1},b)}{Y_{t+1}}
\right]\\
&=\EE_u\left[\dotp{\nabla_x f_u(x_u,b)}{Y_u}\right]
-\EE_u\left[
\dotp{\nabla_x f_{n+1}(x_{n+1},b)}{Y_{n+1}}
\right]\\
&=\dotp{\nabla_x f_u(x_u,b)}{e_i}=\frac{\partial f_u(x_u,b)}{\partial x_i},
\end{aligned}
\]
where the third equality follows from \(Y_u=e_i\),
the \(\cF_u\)-measurability of \(x_u\), and
\(f_{n+1}\equiv0\).

It therefore remains to establish the martingale property
and the above recursion.

\emph{Step I. Establishing the martingale property.}

The recursion starts at \(Y_u=e_i\). If \(Y_t\) is
\(\cF_t\)-measurable, then \(Y_{t+1}\) is a function of
\(x_t,Y_t,I_t,V_t\) and the observed reward, so it is
\(\cF_{t+1}\)-measurable. By \eqref{eq:gradient-norm}
and \eqref{eq:inverse-curvature},
\(\norm{\nabla_x q_j(x_t)}_1=2\alpha\partial_{x_j}p_j(x_t)\leq2\).
Using \(q_{t,j}\geq\beta\) in the recursion gives
\[
\begin{aligned}
\norm{Y_{t+1}}_\infty
&\leq\norm{Y_t}_\infty+
\frac{2\eta}{\beta^2}
\norm{\nabla_x q_{I_t}(x_t)}_1\norm{Y_t}_\infty\leq\left(1+\frac{4\eta}{\beta^2}\right)\norm{Y_t}_\infty
\leq\left(1+\frac{4\eta}{\beta^2}\right)^{t+1-u}.
\end{aligned}
\]
Thus \(Y_t\) is integrable. Conditional on \(\cF_t\) and
\(I_t\), only \(1-2V_t\) is random in the increment, and
its conditional mean is \(\int_0^1(1-2v)\ dv=0\). Hence $\EE_t[Y_{t+1}-Y_t]
=\EE_t\big[\EE[Y_{t+1}-Y_t\mid\cF_t,I_t]\big]=0$.
This proves the martingale property.

\emph{Step II. Establishing the recursion.}

To establish the recursion, we differentiate
\eqref{eq:continuation-recursion} with respect to the
score vector \(x\) while holding the bid profile \(b\)
fixed. Fix \(t\in\{u,\ldots,n\}\), \(x\in\RR^k\), and
a direction \(y\in\RR^k\). We will first derive an
expression for \(\dotp{\nabla_x f_t(x,b)}{y}\) and then
evaluate it at \(x=x_t\) and \(y=Y_t\).

For a fixed arm \(j\) and \(v\in[0,1]\), the directional
derivative of the updated score vector is
\[
\begin{aligned}
&\left.\frac{d}{ds}\left(
x+sy+\frac{2\eta v b_jr_{t,j}}{q_j(x+sy)}e_j\right)\right|_{s=0}=y-\frac{2\eta v b_jr_{t,j}}{q_j(x)^2}
\dotp{\nabla_x q_j(x)}{y}e_j.
\end{aligned}
\]

Applying the chain rule to \(f_{t+1}\) and using the
directional derivative of the updated score vector
established above, we obtain
\[
\begin{aligned}
&\left.\frac{d}{ds}f_{t+1}\left(
x+sy+\frac{2\eta v b_jr_{t,j}}{q_j(x+sy)}e_j,b
\right)\right|_{s=0}=\left\langle
\nabla_x f_{t+1}\left(
x+\frac{2\eta v b_jr_{t,j}}{q_j(x)}e_j,b
\right),
y-\frac{2\eta v b_jr_{t,j}}{q_j(x)^2}
\dotp{\nabla_x q_j(x)}{y}e_j
\right\rangle\\
&=\left\langle
\nabla_x f_{t+1}\left(
x+\frac{2\eta v b_jr_{t,j}}{q_j(x)}e_j,b
\right),y
\right\rangle-\frac{2\eta v b_jr_{t,j}}{q_j(x)^2}
\dotp{\nabla_x q_j(x)}{y}
\partial_{x_j}f_{t+1}\left(
x+\frac{2\eta v b_jr_{t,j}}{q_j(x)}e_j,b
\right).
\end{aligned}
\]

To apply integration by parts with respect to \(v\),
we rewrite the second term using
\[
\begin{aligned}
&\frac{d}{dv}f_{t+1}\left(
x+\frac{2\eta v b_jr_{t,j}}{q_j(x)}e_j,b
\right)=\frac{2\eta b_jr_{t,j}}{q_j(x)}
\partial_{x_j}f_{t+1}\left(
x+\frac{2\eta v b_jr_{t,j}}{q_j(x)}e_j,b
\right).
\end{aligned}
\]
Multiplying the directional derivative by \(q_j(x)\)
as in \eqref{eq:continuation-recursion} and substituting
the above identity, we obtain
\[
\begin{aligned}
&q_j(x)\left.\frac{d}{ds}f_{t+1}\left(
x+sy+\frac{2\eta v b_jr_{t,j}}{q_j(x+sy)}e_j,b
\right)\right|_{s=0}\\
&=q_j(x)\left\langle
\nabla_x f_{t+1}\left(
x+\frac{2\eta v b_jr_{t,j}}{q_j(x)}e_j,b
\right),y
\right\rangle-v\dotp{\nabla_x q_j(x)}{y}
\frac{d}{dv}f_{t+1}\left(
x+\frac{2\eta v b_jr_{t,j}}{q_j(x)}e_j,b
\right).
\end{aligned}
\]

We now compute the directional derivative of the integral
term in \eqref{eq:continuation-recursion}.
Since \(f_{t+1}\) is continuously differentiable in its
score argument and \(q_j(x)\geq\beta>0\), the directional
derivative of the integrand is locally bounded uniformly
over \(v\in[0,1]\). We can therefore differentiate under
the integral. Applying the product rule and substituting
the directional derivative calculated above, we obtain

\begin{align}\label{ineq:1}
&\left.\frac{d}{ds}\left[
q_j(x+sy)\int_0^1 f_{t+1}\left(
x+sy+\frac{2\eta v b_jr_{t,j}}{q_j(x+sy)}e_j,b
\right)\ dv
\right]\right|_{s=0}\nonumber\\
=&\dotp{\nabla_x q_j(x)}{y}
\int_0^1 f_{t+1}\left(
x+\frac{2\eta v b_jr_{t,j}}{q_j(x)}e_j,b
\right)\ dv+q_j(x)\int_0^1
\left.\frac{d}{ds}f_{t+1}\left(
x+sy+\frac{2\eta v b_jr_{t,j}}{q_j(x+sy)}e_j,b
\right)\right|_{s=0}\ dv\nonumber\\
=&q_j(x)\int_0^1
\left\langle\nabla_x f_{t+1}\left(
x+\frac{2\eta v b_jr_{t,j}}{q_j(x)}e_j,b
\right),y\right\rangle\ dv+\dotp{\nabla_x q_j(x)}{y}
\int_0^1 f_{t+1}\left(
x+\frac{2\eta v b_jr_{t,j}}{q_j(x)}e_j,b
\right)\ dv\nonumber\\
&\ -\dotp{\nabla_x q_j(x)}{y}
\int_0^1 v\frac{d}{dv}f_{t+1}\left(
x+\frac{2\eta v b_jr_{t,j}}{q_j(x)}e_j,b
\right)\ dv.
\end{align}

To combine the last two integrals, we apply integration
by parts. Since
\(\frac{d}{dv}(v-1)=1\), we have
\[
\begin{aligned}
&\int_0^1 f_{t+1}\left(
x+\frac{2\eta v b_jr_{t,j}}{q_j(x)}e_j,b
\right)\ dv=\int_0^1 f_{t+1}\left(
x+\frac{2\eta v b_jr_{t,j}}{q_j(x)}e_j,b
\right)\frac{d}{dv}(v-1)\ dv\\
=&\left[(v-1)f_{t+1}\left(
x+\frac{2\eta v b_jr_{t,j}}{q_j(x)}e_j,b
\right)\right]_{v=0}^{v=1}-\int_0^1(v-1)\frac{d}{dv}f_{t+1}\left(
x+\frac{2\eta v b_jr_{t,j}}{q_j(x)}e_j,b
\right)\ dv\\
=&f_{t+1}(x,b)
+\int_0^1(1-v)\frac{d}{dv}f_{t+1}\left(
x+\frac{2\eta v b_jr_{t,j}}{q_j(x)}e_j,b
\right)\ dv.
\end{aligned}
\]
Consequently,
\[
\begin{aligned}
&\int_0^1 f_{t+1}\left(
x+\frac{2\eta v b_jr_{t,j}}{q_j(x)}e_j,b
\right)\ dv-\int_0^1 v\frac{d}{dv}f_{t+1}\left(
x+\frac{2\eta v b_jr_{t,j}}{q_j(x)}e_j,b
\right)\ dv\\
=&f_{t+1}(x,b)
+\int_0^1(1-2v)\frac{d}{dv}f_{t+1}\left(
x+\frac{2\eta v b_jr_{t,j}}{q_j(x)}e_j,b
\right)\ dv\\
=&f_{t+1}(x,b)
+\frac{2\eta b_jr_{t,j}}{q_j(x)}
\int_0^1(1-2v)\partial_{x_j}f_{t+1}\left(
x+\frac{2\eta v b_jr_{t,j}}{q_j(x)}e_j,b
\right)\ dv,
\end{aligned}
\]
where the last equality follows from the derivative with
respect to \(v\) calculated above.

Substituting the above integral identity into
\eqref{ineq:1}, we obtain
\[
\begin{aligned}
&\left.\frac{d}{ds}\left[
q_j(x+sy)\int_0^1 f_{t+1}\left(
x+sy+\frac{2\eta v b_jr_{t,j}}{q_j(x+sy)}e_j,b
\right)\ dv
\right]\right|_{s=0}\\
&=q_j(x)\int_0^1
\left\langle\nabla_x f_{t+1}\left(
x+\frac{2\eta v b_jr_{t,j}}{q_j(x)}e_j,b
\right),y\right\rangle\ dv\\
&\ +\dotp{\nabla_x q_j(x)}{y}
\left[\int_0^1 f_{t+1}\left(
x+\frac{2\eta v b_jr_{t,j}}{q_j(x)}e_j,b
\right)\ dv
-\int_0^1 v\frac{d}{dv}f_{t+1}\left(
x+\frac{2\eta v b_jr_{t,j}}{q_j(x)}e_j,b
\right)\ dv\right]\\
&=q_j(x)\int_0^1
\left\langle\nabla_x f_{t+1}\left(
x+\frac{2\eta v b_jr_{t,j}}{q_j(x)}e_j,b
\right),y\right\rangle\ dv\\
&\ +\dotp{\nabla_x q_j(x)}{y}
\left[f_{t+1}(x,b)
+\frac{2\eta b_jr_{t,j}}{q_j(x)}
\int_0^1(1-2v)\partial_{x_j}f_{t+1}\left(
x+\frac{2\eta v b_jr_{t,j}}{q_j(x)}e_j,b
\right)\ dv\right]\\
&=q_j(x)\int_0^1
\left\langle\nabla_x f_{t+1}\left(
x+\frac{2\eta v b_jr_{t,j}}{q_j(x)}e_j,b
\right),y\right\rangle\ dv+\dotp{\nabla_x q_j(x)}{y}f_{t+1}(x,b)\\
&\ +\frac{2\eta b_jr_{t,j}}{q_j(x)}
\dotp{\nabla_x q_j(x)}{y}
\int_0^1(1-2v)\partial_{x_j}f_{t+1}\left(
x+\frac{2\eta v b_jr_{t,j}}{q_j(x)}e_j,b
\right)\ dv.
\end{aligned}
\]

Recall from \eqref{eq:continuation-recursion} that
\[
\begin{aligned}
\dotp{\nabla_x f_t(x,b)}{y}&=\left.\frac{d}{ds}f_t(x+sy,b)\right|_{s=0}\\
&=\left.\frac{d}{ds}\left[
r_{t,i}q_i(x+sy)
+\sum_{j=1}^k q_j(x+sy)
\int_0^1 f_{t+1}\left(
x+sy+\frac{2\eta v b_jr_{t,j}}{q_j(x+sy)}e_j,b
\right)\ dv
\right]\right|_{s=0}\\
&=r_{t,i}\dotp{\nabla_x q_i(x)}{y}+\sum_{j=1}^k
\left.\frac{d}{ds}\left[
q_j(x+sy)\int_0^1 f_{t+1}\left(
x+sy+\frac{2\eta v b_jr_{t,j}}{q_j(x+sy)}e_j,b
\right)\ dv
\right]\right|_{s=0}.
\end{aligned}
\]
Substituting the directional derivative calculated above,
we obtain
\[
\begin{aligned}
\dotp{\nabla_x f_t(x,b)}{y}
&=r_{t,i}\dotp{\nabla_x q_i(x)}{y}+\sum_{j=1}^k q_j(x)\int_0^1
\left\langle\nabla_x f_{t+1}\left(
x+\frac{2\eta v b_jr_{t,j}}{q_j(x)}e_j,b
\right),y\right\rangle\ dv\\
&\ +\sum_{j=1}^k
\dotp{\nabla_x q_j(x)}{y}f_{t+1}(x,b)\\
&\ +\sum_{j=1}^k
\frac{2\eta b_jr_{t,j}}{q_j(x)}
\dotp{\nabla_x q_j(x)}{y}
\int_0^1(1-2v)\partial_{x_j}f_{t+1}\left(
x+\frac{2\eta v b_jr_{t,j}}{q_j(x)}e_j,b
\right)\ dv.
\end{aligned}
\]
Since \(f_{t+1}(x,b)\) is independent of \(j\) and
\(\sum_{j=1}^k q_j(x)=1\) for every \(x\in\RR^k\),
the third term on the right-hand side satisfies
\[
\begin{aligned}
\sum_{j=1}^k\dotp{\nabla_x q_j(x)}{y}f_{t+1}(x,b)
&=f_{t+1}(x,b)
\left\langle\sum_{j=1}^k\nabla_x q_j(x),y\right\rangle=f_{t+1}(x,b)
\left\langle\nabla_x\left(\sum_{j=1}^kq_j(x)\right),y\right\rangle=0.
\end{aligned}
\]
Therefore,
\begin{equation}
\label{eq:app-directional}
\begin{aligned}
\dotp{\nabla_x f_t(x,b)}{y}&=r_{t,i}\dotp{\nabla_x q_i(x)}{y}+\sum_{j=1}^k q_j(x)\int_0^1
\left\langle\nabla_x f_{t+1}\left(
x+\frac{2\eta v b_jr_{t,j}}{q_j(x)}e_j,b
\right),y\right\rangle\ dv\\
&+\sum_{j=1}^k
\frac{2\eta b_jr_{t,j}}{q_j(x)}
\dotp{\nabla_x q_j(x)}{y}
\int_0^1(1-2v)\partial_{x_j}f_{t+1}\left(
x+\frac{2\eta v b_jr_{t,j}}{q_j(x)}e_j,b
\right)\ dv.
\end{aligned}
\end{equation}

We now set \(x=x_t\) and \(y=Y_t\) in
\eqref{eq:app-directional}. To establish the desired
recursion, we show that the sum of the last two terms
on the right-hand side of \eqref{eq:app-directional}
equals $\EE_t\left[
\dotp{\nabla_x f_{t+1}(x_{t+1},b)}{Y_{t+1}}
\right]$.

Recall that
\[
\begin{aligned}
x_{t+1}
&=x_t+\frac{2\eta V_t b_{I_t}r_{t,I_t}}
{q_{t,I_t}}e_{I_t},\\
Y_{t+1}
&=Y_t+
\frac{2\eta b_{I_t}r_{t,I_t}(1-2V_t)}
{q_{t,I_t}^2}
\dotp{\nabla_x q_{I_t}(x_t)}{Y_t}e_{I_t}.
\end{aligned}
\]
Substituting the expression for \(Y_{t+1}\) into the
conditional expectation, we obtain
\[
\begin{aligned}
&\EE_t\left[
\dotp{\nabla_x f_{t+1}(x_{t+1},b)}{Y_{t+1}}
\right]\\
=&\EE_t\left[
\dotp{\nabla_x f_{t+1}(x_{t+1},b)}{Y_t}
\right]+\EE_t\left[
\frac{2\eta b_{I_t}r_{t,I_t}(1-2V_t)}
{q_{t,I_t}^2}
\dotp{\nabla_x q_{I_t}(x_t)}{Y_t}
\dotp{\nabla_x f_{t+1}(x_{t+1},b)}{e_{I_t}}
\right]\\
&=\EE_t\left[
\dotp{\nabla_x f_{t+1}(x_{t+1},b)}{Y_t}
\right]+\EE_t\left[
\frac{2\eta b_{I_t}r_{t,I_t}(1-2V_t)}
{q_{t,I_t}^2}
\dotp{\nabla_x q_{I_t}(x_t)}{Y_t}
\partial_{x_{I_t}}f_{t+1}(x_{t+1},b)
\right].
\end{aligned}
\]

Conditional on \(\cF_t\), both \(x_t\) and \(Y_t\) are
fixed. Moreover, \(\PP_t(I_t=j)=q_{t,j}\), and
\(V_t\sim\operatorname{Unif}[0,1]\) is independent of
\(I_t\) and \(\cF_t\).
Therefore, substituting the expression for \(x_{t+1}\)
and taking expectations over \(I_t\) and \(V_t\), we have
\[
\begin{aligned}
&\EE_t\left[
\dotp{\nabla_x f_{t+1}(x_{t+1},b)}{Y_t}
\right]=\sum_{j=1}^k q_{t,j}\int_0^1
\left\langle\nabla_x f_{t+1}\left(
x_t+\frac{2\eta v b_jr_{t,j}}{q_{t,j}}e_j,b
\right),Y_t\right\rangle\ dv.
\end{aligned}
\]
Similarly,
\[
\begin{aligned}
&\EE_t\left[
\frac{2\eta b_{I_t}r_{t,I_t}(1-2V_t)}
{q_{t,I_t}^2}
\dotp{\nabla_x q_{I_t}(x_t)}{Y_t}
\partial_{x_{I_t}}f_{t+1}(x_{t+1},b)
\right]\\
&=\sum_{j=1}^k q_{t,j}\int_0^1
\frac{2\eta b_jr_{t,j}(1-2v)}{q_{t,j}^2}
\dotp{\nabla_x q_j(x_t)}{Y_t}\cdot\partial_{x_j}f_{t+1}\left(
x_t+\frac{2\eta v b_jr_{t,j}}{q_{t,j}}e_j,b
\right)\ dv\\
&=\sum_{j=1}^k
\frac{2\eta b_jr_{t,j}}{q_{t,j}}
\dotp{\nabla_x q_j(x_t)}{Y_t}
\int_0^1(1-2v)\partial_{x_j}f_{t+1}\left(
x_t+\frac{2\eta v b_jr_{t,j}}{q_{t,j}}e_j,b
\right)\ dv.
\end{aligned}
\]

Substituting these two identities into
\eqref{eq:app-directional} with \(x=x_t\) and \(y=Y_t\),
and using \(q_i(x)=\alpha p_i(x)+\beta\), we obtain
\[
\begin{aligned}
\dotp{\nabla_x f_t(x_t,b)}{Y_t}&=r_{t,i}\dotp{\nabla_x q_i(x_t)}{Y_t}+\EE_t\left[
\dotp{\nabla_x f_{t+1}(x_{t+1},b)}{Y_{t+1}}
\right]\\
&=\alpha r_{t,i}\dotp{\nabla_x p_i(x_t)}{Y_t}+\EE_t\left[
\dotp{\nabla_x f_{t+1}(x_{t+1},b)}{Y_{t+1}}
\right].
\end{aligned}
\]
This establishes the desired recursion and hence
\eqref{eq:score-representation}, completing the proof.
\end{proof}

The proof of Lemma~\ref{lem:score-moment} requires a bound on
the largest deviation of a martingale over both time and
coordinates. We have the following lemma.

\begin{lemma}
\label{lem:martingale-maximal}
Fix integer $u$ such that $1\le u\le n$. Let \(d\geq2\), \(m=19\log(2d)\), and let
\((N_t)_{t=u}^{n+1}\) be an \(\RR^d\)-valued martingale
with respect to \((\cF_t)_{t=u}^{n+1}\), with \(N_u=0\)
and bounded increments. Conditional on \(\cF_t\), suppose
each \(N_{t+1,j}-N_{t,j}\) has a distribution that is a
mixture of a point mass at zero and a uniform distribution
on an interval centered at zero. The mixture weights and
intervals may depend on \(\cF_t\). A uniform distribution on
\([0,0]\) denotes a point mass at zero.
Then, almost surely,
\begingroup
\small
\begin{align}
&\EE_u\left[\max_{u\leq s\leq n+1}\norm{N_s}_\infty^m\right]^{1/m}\label{eq:app-maximal}\\
\leq& 20\EE_u\left[
\textstyle\max\Big\{
\frac{\log(2d)}{0.65}\max_t
\operatorname{ess\,sup}(\norm{N_{t+1}-N_t}_\infty\mid\cF_t),
\ \sqrt{\frac{3\log(2d)}8\max_j
\sum_t\EE_t[(N_{t+1,j}-N_{t,j})^2]}
\Big\}^{m}
\right]^{1/m},\notag
\end{align}
\endgroup
where \(t\) ranges from \(u\) to \(n\) and \(j\in[d]\).
The conditional essential supremum is the smallest
\(\cF_t\)-measurable upper bound on the size of the next
increment, up to events of probability zero.
\end{lemma}

\begin{proof}[Proof of Lemma~\ref{lem:martingale-maximal}] Throughout the proof, we write
\(\PP_t(\cdot)=\PP(\cdot\mid\cF_t)\).
Our goal is to bound the conditional \(m\)-th moment of
the largest deviation of \(N_s\) over all times and coordinates.
We first show how a comparison of the tail probabilities
at \(3z\) and \(z\) implies \eqref{eq:app-maximal}.
To prove this comparison, we bound the additional deviation
required to reach \(3z\) after the first crossing of \(z\).

\emph{Step I. Reducing the moment bound to a recursive tail inequality.}

Unless otherwise specified, the indices \(s,t,j\) range over
\(u\leq s\leq n+1\), \(u\leq t\leq n\), and \(j\in[d]\),
respectively. Recall that
\[
\EE_u\left[\max_s\norm{N_s}_\infty^m\right]
=\int_0^\infty mz^{m-1}
\PP_u\left(\max_s\norm{N_s}_\infty\geq z\right)\ dz.
\]
To prove \eqref{eq:app-maximal}, it suffices to establish
the following inequality for every \(z>0\).
\begingroup
\small
\begin{align}
&\PP_u\left(\max_s\norm{N_s}_\infty\geq3z\right)
\leq 2d\exp(1.95-24.12\log(2d))
\PP_u\left(\max_s\norm{N_s}_\infty\geq z\right)
\label{eq:recursive-tail-bound}\\
&\ +\PP_u\left(
\textstyle\max\Big\{
\frac{\log(2d)}{0.65}\max_t
\operatorname{ess\,sup}(\norm{N_{t+1}-N_t}_\infty\mid\cF_t),
\ \sqrt{\frac{3\log(2d)}8\max_j
\sum_t\EE_t[(N_{t+1,j}-N_{t,j})^2]}
\Big\}>\frac{2z}{13}\right).\notag
\end{align}
\endgroup

To see why, suppose that \eqref{eq:recursive-tail-bound} holds.
For every \(a\geq0\),
\[
\begin{aligned}
\int_0^\infty mz^{m-1}\one_{\{a\geq3z\}}\ dz
&=\int_0^{a/3}mz^{m-1}\ dz
=3^{-m}a^m,\\
\int_0^\infty mz^{m-1}\one_{\{a>2z/13\}}\ dz
&=\int_0^{13a/2}mz^{m-1}\ dz
=\left(\frac{13}{2}\right)^m a^m.
\end{aligned}
\]
Apply the first identity to \(\max_s\norm{N_s}_\infty\)
and the second to the maximum in the last probability in
\eqref{eq:recursive-tail-bound}. By conditional Tonelli's
theorem, integrating \eqref{eq:recursive-tail-bound} against
\(mz^{m-1}\ dz\) gives
\begingroup
\small
\[
\begin{aligned}
&3^{-m}\EE_u\left[\max_s\norm{N_s}_\infty^m\right]\\
&\leq 2d\exp(1.95-24.12\log(2d))
\EE_u\left[\max_s\norm{N_s}_\infty^m\right]\\
&\ +\left(\tfrac{13}{2}\right)^m\EE_u\left[
\textstyle\max\Big\{
\frac{\log(2d)}{0.65}\max_t
\operatorname{ess\,sup}(\norm{N_{t+1}-N_t}_\infty\mid\cF_t),
\ \sqrt{\frac{3\log(2d)}8\max_j
\sum_t\EE_t[(N_{t+1,j}-N_{t,j})^2]}
\Big\}^m\right].
\end{aligned}
\]
\endgroup
To isolate \(\EE_u[\max_s\norm{N_s}_\infty^m]\), observe that
the first term on the right-hand side of the integrated
inequality is at most one third of the left-hand side.
Indeed,
\[
2d\exp(1.95-24.12\log(2d))
\leq\frac13\cdot 3^{-m}.
\]
Subtracting this first term from both sides, we obtain
\begingroup
\small
\[
\begin{aligned}
&\frac23\cdot 3^{-m}
\EE_u\left[\max_s\norm{N_s}_\infty^m\right]\\
&\leq
\left(3^{-m}-2d\exp(1.95-24.12\log(2d))\right)
\EE_u\left[\max_s\norm{N_s}_\infty^m\right]\\
&\leq\left(\tfrac{13}{2}\right)^m\EE_u\left[
\textstyle\max\Big\{
\frac{\log(2d)}{0.65}\max_t
\operatorname{ess\,sup}(\norm{N_{t+1}-N_t}_\infty\mid\cF_t),
\ \sqrt{\frac{3\log(2d)}8\max_j
\sum_t\EE_t[(N_{t+1,j}-N_{t,j})^2]}
\Big\}^m\right].
\end{aligned}
\]
\endgroup
After dividing both sides by \(\frac23\cdot 3^{-m}\)
and taking \(m\)-th roots, the coefficient on the right
is bounded by
$\left(\frac{(13/2)^m}{(2/3)\cdot 3^{-m}}\right)^{1/m}=\left(\frac32\left(\frac{39}{2}\right)^m\right)^{1/m}=\frac{39}{2}\left(\frac32\right)^{1/m}\leq\frac{39}{2}\left(\frac32\right)^{1/26}
<20$, where the first inequality follows from
\(m=19\log(2d)\geq19\log 4>26\).
Therefore,
\begingroup
\small
\[
\begin{aligned}
&\EE_u\left[\max_s\norm{N_s}_\infty^m\right]^{1/m}\\
\leq&20\EE_u\left[
\textstyle\max\Big\{
\frac{\log(2d)}{0.65}\max_t
\operatorname{ess\,sup}(\norm{N_{t+1}-N_t}_\infty\mid\cF_t),
\ \sqrt{\frac{3\log(2d)}8\max_j
\sum_t\EE_t[(N_{t+1,j}-N_{t,j})^2]}
\Big\}^m\right]^{1/m}.
\end{aligned}
\]
\endgroup
This proves \eqref{eq:app-maximal} under the assumption
that \eqref{eq:recursive-tail-bound} holds.
It remains to prove \eqref{eq:recursive-tail-bound}
for every \(z>0\).

\emph{Step II. Reducing \eqref{eq:recursive-tail-bound}
to a bound on the deviation after the first crossing of \(z\).}

Fix \(z>0\). Our goal is to prove
\eqref{eq:recursive-tail-bound}.
Consider the following two inequalities.
\begin{align}
\max_t\operatorname*{ess\,sup}
\big(\norm{N_{t+1}-N_t}_\infty\mid\cF_t\big)
&\leq\frac{0.65}{\log(2d)}\frac{2z}{13}
=\frac{z}{10\log(2d)},
\label{eq:increment-condition}\\
\max_j\sum_t\EE_t[(N_{t+1,j}-N_{t,j})^2]
&\leq\frac{8}{3\log(2d)}
\left(\frac{2z}{13}\right)^2
=\frac{32z^2}{507\log(2d)}.
\label{eq:variance-condition}
\end{align}
Let \(\mathcal E_1\) and \(\mathcal E_2\) denote the events
that \eqref{eq:increment-condition} and
\eqref{eq:variance-condition} hold, respectively.
Observe that the second term on the right-hand side of
\eqref{eq:recursive-tail-bound} is exactly
\(\PP_u(\mathcal E_1^c\cup\mathcal E_2^c)\).
Therefore,
\[
\begin{aligned}
\PP_u\left(\max_s\norm{N_s}_\infty\geq3z\right)&=\PP_u\left(
\max_s\norm{N_s}_\infty\geq3z,\
\mathcal E_1\cap\mathcal E_2
\right)+\PP_u\left(
\max_s\norm{N_s}_\infty\geq3z,\
\mathcal E_1^c\cup\mathcal E_2^c
\right)\\
&\leq\PP_u\left(
\max_s\norm{N_s}_\infty\geq3z,\
\mathcal E_1\cap\mathcal E_2
\right)
+\PP_u\left(\mathcal E_1^c\cup\mathcal E_2^c\right).
\end{aligned}
\]
Consequently, to establish \eqref{eq:recursive-tail-bound},
it suffices to prove
\[
\begin{aligned}
&\PP_u\left(
\max_s\norm{N_s}_\infty\geq3z,\
\mathcal E_1\cap\mathcal E_2
\right)\leq
2d\exp\big(1.95-24.12\log(2d)\big)
\PP_u\left(\max_s\norm{N_s}_\infty\geq z\right).
\end{aligned}
\]

To compare the two probabilities, we decompose both
events according to the first time that
\(\norm{N_s}_\infty\) reaches or exceeds \(z\).
Specifically, define the stopping time
\[
\tau=\inf\left\{
s\in\{u,\ldots,n+1\}:\norm{N_s}_\infty\geq z
\right\},
\]
where \(\inf\varnothing=\infty\).
Since \(N_u=0\) and \(z>0\), we have
\[
\begin{aligned}
\PP_u\left(\max_s\norm{N_s}_\infty\geq z\right)
&=\PP_u(\tau<\infty)=\sum_{h=u+1}^{n+1}\PP_u(\tau=h).
\end{aligned}
\]
Moreover, since \(\norm{N_s}_\infty\geq3z\)
implies that \(\tau\leq s\), we have
\[
\begin{aligned}
&\PP_u\left(
\max_s\norm{N_s}_\infty\geq3z,\
\mathcal E_1\cap\mathcal E_2
\right)=\PP_u\left(
\max_s\norm{N_s}_\infty\geq3z,\
\mathcal E_1\cap\mathcal E_2,\
\tau<\infty
\right)\\
=&\sum_{h=u+1}^{n+1}
\PP_u\left(
\max_s\norm{N_s}_\infty\geq3z,\
\mathcal E_1\cap\mathcal E_2,\
\tau=h
\right)=\sum_{h=u+1}^{n+1}
\PP_u\left(
\max_{h\leq s\leq n+1}\norm{N_s}_\infty\geq3z,\
\mathcal E_1\cap\mathcal E_2,\
\tau=h
\right),
\end{aligned}
\]
where the last equality follows from
\(\norm{N_s}_\infty<z\) for every \(s<h\)
on the event \(\{\tau=h\}\).

Comparing the two sums, it suffices to prove that,
for every \(h\in\{u+1,\ldots,n+1\}\),
\begin{equation}
\label{eq:fixed-crossing-bound}
\begin{aligned}
&\PP_u\left(
\max_{h\leq s\leq n+1}\norm{N_s}_\infty\geq3z,\
\mathcal E_1\cap\mathcal E_2,\
\tau=h
\right)\leq 2d\exp\big(1.95-24.12\log(2d)\big)
\PP_u(\tau=h).
\end{aligned}
\end{equation}

To establish \eqref{eq:fixed-crossing-bound}, fix
\(h\in\{u+1,\ldots,n+1\}\).
We first determine how far the martingale must move
from \(N_h\) for its norm to reach \(3z\).

On the event \(\{\tau=h\}\), the definition of \(\tau\)
implies that $\norm{N_{h-1}}_\infty<z\leq\norm{N_h}_\infty$. Moreover, on the event \(\mathcal E_1\), by
\eqref{eq:increment-condition}, we have
\[
\begin{aligned}
\norm{N_h-N_{h-1}}_\infty
&\leq\operatorname*{ess\,sup}
\big(\norm{N_h-N_{h-1}}_\infty\mid\cF_{h-1}\big)\leq\max_t\operatorname*{ess\,sup}
\big(\norm{N_{t+1}-N_t}_\infty\mid\cF_t\big)\leq\frac{z}{10\log(2d)}.
\end{aligned}
\]
Combining the above two inequalities, on the event
\(\{\tau=h\}\cap\mathcal E_1\), we obtain
\[
\begin{aligned}
\norm{N_h}_\infty
&\leq\norm{N_{h-1}}_\infty
+\norm{N_h-N_{h-1}}_\infty\leq z+\frac{z}{10\log(2d)}.
\end{aligned}
\]
Consequently, if \(\norm{N_s}_\infty\geq3z\)
for some \(s\geq h\), then
\[
\begin{aligned}
\norm{N_s-N_h}_\infty
&\geq\norm{N_s}_\infty-\norm{N_h}_\infty\geq3z-\left(z+\frac{z}{10\log(2d)}\right)=2z-\frac{z}{10\log(2d)}.
\end{aligned}
\]
Therefore, the probability on the left-hand side of
\eqref{eq:fixed-crossing-bound} satisfies
\[
\begin{aligned}
&\PP_u\left(
\max_{h\leq s\leq n+1}\norm{N_s}_\infty\geq3z,
\mathcal E_1\cap\mathcal E_2,
\tau=h
\right)\\
\leq&\PP_u\left(
\max_{h\leq s\leq n+1}\norm{N_s-N_h}_\infty
\geq2z-\frac{z}{10\log(2d)},
\mathcal E_1\cap\mathcal E_2,
\tau=h
\right).
\end{aligned}
\]

To bound the latter probability, we express the
infinity norm in terms of the increments of each
coordinate. For every \(s\geq h\), we have
\[
\begin{aligned}
\norm{N_s-N_h}_\infty
&=\max_{j\in[d]}|N_{s,j}-N_{h,j}|=\max_{j\in[d]}\max_{\sigma\in\{-1,1\}}
\sigma(N_{s,j}-N_{h,j})=\max_{j\in[d]}\max_{\sigma\in\{-1,1\}}
\sum_{t=h}^{s-1}\sigma(N_{t+1,j}-N_{t,j}).
\end{aligned}
\]
Hence, whenever
\(\norm{N_s-N_h}_\infty\geq2z-z/(10\log(2d))\),
at least one of the \(2d\) choices of \(j\) and
\(\sigma\) satisfies
\[
\sum_{t=h}^{s-1}\sigma(N_{t+1,j}-N_{t,j})
\geq2z-\frac{z}{10\log(2d)}.
\]
By the union bound, to establish
\eqref{eq:fixed-crossing-bound}, it suffices to prove
that, for every \(j\in[d]\) and \(\sigma\in\{-1,1\}\),
\begin{equation}
\label{eq:coordinate-crossing-bound}
\begin{aligned}
&\PP_u\left(
\max_{h\leq s\leq n+1}
\sum_{t=h}^{s-1}\sigma(N_{t+1,j}-N_{t,j})
\geq2z-\frac{z}{10\log(2d)},\
\mathcal E_1\cap\mathcal E_2,\
\tau=h
\right)\\
\leq&\exp\big(1.95-24.12\log(2d)\big)
\PP_u(\tau=h).
\end{aligned}
\end{equation}

\emph{Step III. Constructing an exponential supermartingale.}

Fix \(h\in\{u+1,\ldots,n+1\}\), \(j\in[d]\), and
\(\sigma\in\{-1,1\}\).
Recall from Step II that our goal is to establish
\eqref{eq:coordinate-crossing-bound}, i.e.,
\[
\begin{aligned}
&\PP_u\left(
\max_{h\leq s\leq n+1}
\sum_{t=h}^{s-1}\sigma(N_{t+1,j}-N_{t,j})
\geq2z-\frac{z}{10\log(2d)},\
\mathcal E_1\cap\mathcal E_2,\
\tau=h
\right)\\
&\leq\exp\big(1.95-24.12\log(2d)\big)
\PP_u(\tau=h).
\end{aligned}
\]
Observe that the event \(\{\tau=h\}\) is determined by
the martingale up to time \(h\), whereas the partial sums
in the above probability involve only increments after
time \(h\). To obtain the factor \(\PP_u(\tau=h)\) on
the right-hand side of \eqref{eq:coordinate-crossing-bound},
we first condition on \(\cF_h\).

By the definition of \(\tau\), $\{\tau=h\}
=\left\{\max_{u\leq s<h}\norm{N_s}_\infty<z\right\}
\cap\left\{\norm{N_h}_\infty\geq z\right\}
\in\cF_h$.

Thus, \(\one_{\{\tau=h\}}\) is \(\cF_h\)-measurable.
Writing \(\PP_h(\cdot)=\PP(\cdot\mid\cF_h)\), we obtain
\[
\begin{aligned}
&\PP_u\left(
\max_{h\leq s\leq n+1}
\sum_{t=h}^{s-1}\sigma(N_{t+1,j}-N_{t,j})
\geq2z-\frac{z}{10\log(2d)},\
\mathcal E_1\cap\mathcal E_2,\ \tau=h
\right)\\
=&\EE_u\left[\PP_h\left(
\max_{h\leq s\leq n+1}
\sum_{t=h}^{s-1}\sigma(N_{t+1,j}-N_{t,j})
\geq2z-\frac{z}{10\log(2d)},\
\mathcal E_1\cap\mathcal E_2,\ \tau=h
\right)\right]\\
=&\EE_u\left[\one_{\{\tau=h\}}\PP_h\left(
\max_{h\leq s\leq n+1}
\sum_{t=h}^{s-1}\sigma(N_{t+1,j}-N_{t,j})
\geq2z-\frac{z}{10\log(2d)},\
\mathcal E_1\cap\mathcal E_2
\right)\right].
\end{aligned}
\]
The first equality follows from the tower property since
\(\cF_u\subseteq\cF_h\). The second equality follows from
the \(\cF_h\)-measurability of \(\one_{\{\tau=h\}}\).

Therefore, to establish \eqref{eq:coordinate-crossing-bound},
it suffices to prove that, almost surely,
\begin{equation}
\label{eq:conditional-crossing-bound}
\begin{aligned}
&\PP_h\left(
\max_{h\leq s\leq n+1}
\sum_{t=h}^{s-1}\sigma(N_{t+1,j}-N_{t,j})
\geq2z-\frac{z}{10\log(2d)},\
\mathcal E_1\cap\mathcal E_2
\right)\leq\exp\big(1.95-24.12\log(2d)\big).
\end{aligned}
\end{equation}
Indeed, if \eqref{eq:conditional-crossing-bound} is true, multiplying both sides of
\eqref{eq:conditional-crossing-bound} by
\(\one_{\{\tau=h\}}\) and taking conditional expectations
given \(\cF_u\), we obtain
\[
\begin{aligned}
&\EE_u\left[\one_{\{\tau=h\}}\PP_h\left(
\max_{h\leq s\leq n+1}
\sum_{t=h}^{s-1}\sigma(N_{t+1,j}-N_{t,j})
\geq2z-\frac{z}{10\log(2d)},\
\mathcal E_1\cap\mathcal E_2
\right)\right]\\
&\leq\exp\big(1.95-24.12\log(2d)\big)
\EE_u\left[\one_{\{\tau=h\}}\right]=\exp\big(1.95-24.12\log(2d)\big)\PP_u(\tau=h),
\end{aligned}
\]
which establishes \eqref{eq:coordinate-crossing-bound}.
It remains to prove \eqref{eq:conditional-crossing-bound}.

To prove \eqref{eq:conditional-crossing-bound}, we seek
to construct a nonnegative supermartingale starting at
one at time \(h\) that reaches at least
\(\exp(24.12\log(2d)-1.95)\) whenever the event on the
left-hand side of \eqref{eq:conditional-crossing-bound}
occurs. By the optional stopping theorem, the conditional
probability of reaching this threshold is at most
$\frac{1}{\exp(24.12\log(2d)-1.95)}
=\exp\big(1.95-24.12\log(2d)\big)$, which is precisely the desired upper bound.

To determine the form of such a supermartingale,
suppose that the event on the left-hand side of
\eqref{eq:conditional-crossing-bound} occurs.
Then, there exists \(s\in\{h,\ldots,n+1\}\) such that
\[
\sum_{t=h}^{s-1}\sigma(N_{t+1,j}-N_{t,j})
\geq2z-\frac{z}{10\log(2d)}.
\]
Moreover, since \(\mathcal E_2\) holds, by
\eqref{eq:variance-condition}, we have
\[
\begin{aligned}
\sum_{t=h}^{s-1}\EE_t[(N_{t+1,j}-N_{t,j})^2]
&\leq\sum_{t=u}^{n}\EE_t[(N_{t+1,j}-N_{t,j})^2]\leq\max_{j\in[d]}
\sum_{t=u}^{n}\EE_t[(N_{t+1,j}-N_{t,j})^2]\leq\frac{32z^2}{507\log(2d)}.
\end{aligned}
\]
Combining the above two inequalities, for any
\(\theta>0\), we obtain
\[
\begin{aligned}
&\theta\sum_{t=h}^{s-1}\sigma(N_{t+1,j}-N_{t,j})
-0.62\theta^2
\sum_{t=h}^{s-1}\EE_t[(N_{t+1,j}-N_{t,j})^2]\geq\theta\left(2z-\frac{z}{10\log(2d)}\right)
-0.62\theta^2\frac{32z^2}{507\log(2d)}.
\end{aligned}
\]
In particular, taking \(\theta=19.5\log(2d)/z\), we have
\[
\begin{aligned}
&\theta\left(2z-\frac{z}{10\log(2d)}\right)
-0.62\theta^2\frac{32z^2}{507\log(2d)}\\
=&\frac{19.5\log(2d)}{z}
\left(2z-\frac{z}{10\log(2d)}\right)
-0.62\frac{19.5^2\log^2(2d)}{z^2}
\frac{32z^2}{507\log(2d)}\\
=&39\log(2d)-1.95
-0.62\frac{19.5^2\cdot32}{507}\log(2d)=39\log(2d)-1.95-14.88\log(2d)=24.12\log(2d)-1.95.
\end{aligned}
\]
Exponentiating both sides, we obtain
\[
\begin{aligned}
&\exp\left(
\theta\sum_{t=h}^{s-1}\sigma(N_{t+1,j}-N_{t,j})
-0.62\theta^2
\sum_{t=h}^{s-1}\EE_t[(N_{t+1,j}-N_{t,j})^2]
\right)\geq\exp\big(24.12\log(2d)-1.95\big).
\end{aligned}
\]

The preceding inequality establishes that the exponential
process reaches the desired threshold whenever the event
in \eqref{eq:conditional-crossing-bound} occurs.
To apply the optional stopping theorem, we still need
to establish the supermartingale property.

To this end, observe that from time \(t\) to time \(t+1\),
the exponential process is multiplied by
\[
\exp\left(
\theta\sigma(N_{t+1,j}-N_{t,j})
-0.62\theta^2\EE_t[(N_{t+1,j}-N_{t,j})^2]
\right).
\]
For the exponential process to be a supermartingale,
we need to show that, for every \(h\leq t\leq n\),
\[
\EE_t\left[
\exp\left(
\theta\sigma(N_{t+1,j}-N_{t,j})
-0.62\theta^2\EE_t[(N_{t+1,j}-N_{t,j})^2]
\right)
\right]\leq1.
\]
Since \(\EE_t[(N_{t+1,j}-N_{t,j})^2]\) is
\(\cF_t\)-measurable, we have
\[
\begin{aligned}
&\EE_t\left[
\exp\left(
\theta\sigma(N_{t+1,j}-N_{t,j})
-0.62\theta^2\EE_t[(N_{t+1,j}-N_{t,j})^2]
\right)
\right]\\
=&\exp\left(
-0.62\theta^2\EE_t[(N_{t+1,j}-N_{t,j})^2]
\right)
\EE_t\left[e^{\theta\sigma(N_{t+1,j}-N_{t,j})}\right].
\end{aligned}
\]
Thus, the supermartingale property is equivalent to
\[
\EE_t\left[e^{\theta\sigma(N_{t+1,j}-N_{t,j})}\right]
\leq\exp\left(
0.62\theta^2\EE_t[(N_{t+1,j}-N_{t,j})^2]
\right).
\]

The difficulty is that our exponential moment estimate
below requires
\(\theta|N_{t+1,j}-N_{t,j}|\leq2\).
Indeed, for \(\theta=19.5\log(2d)/z\), on the event
\(\mathcal E_1\), we have
\[
\begin{aligned}
\theta|N_{t+1,j}-N_{t,j}|
&\leq\theta\norm{N_{t+1}-N_t}_\infty\leq\frac{19.5\log(2d)}{z}
\frac{z}{10\log(2d)}=1.95<2.
\end{aligned}
\]
However, the same bound need not hold outside
\(\mathcal E_1\). Moreover, conditioning on
\(\mathcal E_1\) could change the conditional distribution
of the current increment, since the increment bounds
in subsequent rounds may depend on the current increment.

To overcome this issue, recall that the event
in \eqref{eq:conditional-crossing-bound} is contained
in \(\mathcal E_1\). It therefore suffices to construct
a nonnegative supermartingale that agrees with the
preceding exponential process on \(\mathcal E_1\).

Specifically, for every \(h\leq t\leq n\), define
\[
X_t=\sigma(N_{t+1,j}-N_{t,j})
\one_{\left\{
\operatorname*{ess\,sup}
(\norm{N_{t+1}-N_t}_\infty\mid\cF_t)
\leq z/(10\log(2d))
\right\}}.
\]
By construction, we have $|X_t|\leq\frac{z}{10\log(2d)}
\ \text{almost surely}$.
Moreover, the indicator is \(\cF_t\)-measurable,
\[
\begin{aligned}
\EE_t[X_t]
&=\sigma\one_{\left\{
\operatorname*{ess\,sup}
(\norm{N_{t+1}-N_t}_\infty\mid\cF_t)
\leq z/(10\log(2d))
\right\}}
\EE_t[N_{t+1,j}-N_{t,j}]=0,
\end{aligned}
\]
where the last equality follows from the martingale
property of \(N_t\). Similarly, since \(\sigma^2=1\)
and the indicator equals its square, we have
\[
\begin{aligned}
\EE_t[X_t^2]
&=\one_{\left\{
\operatorname*{ess\,sup}
(\norm{N_{t+1}-N_t}_\infty\mid\cF_t)
\leq z/(10\log(2d))
\right\}}
\EE_t[(N_{t+1,j}-N_{t,j})^2]\leq\EE_t[(N_{t+1,j}-N_{t,j})^2].
\end{aligned}
\]

On the event \(\mathcal E_1\), the indicator in the
definition of \(X_t\) equals one for every \(t\).
Consequently, for every \(h\leq s\leq n+1\),
\[
\begin{aligned}
\sum_{t=h}^{s-1}X_t
&=\sum_{t=h}^{s-1}\sigma(N_{t+1,j}-N_{t,j}),\ 
\sum_{t=h}^{s-1}\EE_t[X_t^2]=\sum_{t=h}^{s-1}\EE_t[(N_{t+1,j}-N_{t,j})^2].
\end{aligned}
\]
Thus, replacing the original signed increments
by \(X_t\) preserves both terms in the exponent on
\(\mathcal E_1\).

It remains to prove that, for every
\(0<\theta\leq19.5\log(2d)/z\), the process
\[
\exp\left(
\theta\sum_{t=h}^{s-1}X_t
-0.62\theta^2\sum_{t=h}^{s-1}\EE_t[X_t^2]
\right),
\ \ h\leq s\leq n+1,
\]
is a supermartingale. By the preceding derivation,
it suffices to establish that
\begin{equation}
\label{eq:conditional-mgf-bound}
\EE_t[e^{\theta X_t}]
\leq\exp\big(0.62\theta^2\EE_t[X_t^2]\big).
\end{equation}

To prove \eqref{eq:conditional-mgf-bound}, since
\(1+x\leq e^x\), it suffices to show that
\[
\EE_t[e^{\theta X_t}-1]
\leq0.62\theta^2\EE_t[X_t^2].
\]
Recall that the conditional distribution of
\(N_{t+1,j}-N_{t,j}\) is a mixture of a point mass
at zero and a uniform distribution on an interval
centered at zero. Since the indicator in the definition
of \(X_t\) is \(\cF_t\)-measurable and the conditional
distribution of \(N_{t+1,j}-N_{t,j}\) is symmetric,
\(X_t\) also has a conditional distribution of this form.

If \(\EE_t[X_t^2]=0\), then \(X_t=0\) conditionally
almost surely, and both sides vanish.
Otherwise, the uniform component has positive conditional
weight and support \([-a,a]\) for some \(a>0\).
Since \(|X_t|\leq z/(10\log(2d))\), we have
\[
0<\theta a
\leq\frac{19.5\log(2d)}{z}
\frac{z}{10\log(2d)}
=1.95<2.
\]

The point mass at zero contributes zero to both
\(\EE_t[e^{\theta X_t}-1]\) and \(\EE_t[X_t^2]\).
Hence, the conditional weight of the uniform component
cancels when taking the ratio of these two expectations.
For the uniform component, we have
\[
\begin{aligned}
\frac{1}{2a}\int_{-a}^a(e^{\theta x}-1)\ dx
&=\frac{1}{2a}
\left[\frac{e^{\theta x}}{\theta}-x\right]_{-a}^a=\frac{e^{\theta a}-e^{-\theta a}}{2\theta a}-1=\frac{\sinh(\theta a)}{\theta a}-1,\ \frac{1}{2a}\int_{-a}^a x^2\ dx=\frac{a^2}{3}.
\end{aligned}
\]
Using the power series expansion of \(\sinh\)
and the fact that \(\theta a\leq2\), we obtain
\[
\begin{aligned}
\frac{\EE_t[e^{\theta X_t}-1]}{\theta^2\EE_t[X_t^2]}
=&\frac{\sinh(\theta a)/(\theta a)-1}
{\theta^2a^2/3}=\frac{3}{\theta^2a^2}
\sum_{\ell=1}^{\infty}
\frac{(\theta a)^{2\ell}}{(2\ell+1)!}=3\sum_{\ell=1}^{\infty}
\frac{(\theta a)^{2\ell-2}}{(2\ell+1)!}\\
\leq&3\sum_{\ell=1}^{\infty}
\frac{2^{2\ell-2}}{(2\ell+1)!}=\frac34\sum_{\ell=1}^{\infty}
\frac{2^{2\ell}}{(2\ell+1)!}=\frac34\left(\frac{\sinh 2}{2}-1\right)<0.62.
\end{aligned}
\]
Multiplying both sides by \(\theta^2\EE_t[X_t^2]\)
and adding one, we obtain
\[
\begin{aligned}
\EE_t[e^{\theta X_t}]
&\leq1+0.62\theta^2\EE_t[X_t^2]\leq\exp\big(0.62\theta^2\EE_t[X_t^2]\big),
\end{aligned}
\]
which establishes \eqref{eq:conditional-mgf-bound}.
We now verify the supermartingale property.
By \eqref{eq:conditional-mgf-bound}, we have
\[
\begin{aligned}
\EE_t\left[
\exp\big(\theta X_t-0.62\theta^2\EE_t[X_t^2]\big)
\right]&=\exp\big(-0.62\theta^2\EE_t[X_t^2]\big)
\EE_t[e^{\theta X_t}]\\
&\leq\exp\big(-0.62\theta^2\EE_t[X_t^2]\big)
\exp\big(0.62\theta^2\EE_t[X_t^2]\big)=1.
\end{aligned}
\]
For every \(h\leq s\leq n\), both
\(\sum_{t=h}^{s-1}X_t\) and
\(\sum_{t=h}^{s-1}\EE_t[X_t^2]\) are
\(\cF_s\)-measurable. Therefore,
\[
\begin{aligned}
\EE_s\left[\exp\left(
\theta\sum_{t=h}^{s}X_t
-0.62\theta^2\sum_{t=h}^{s}\EE_t[X_t^2]
\right)\right]&=\EE_s\left[
\exp\left(
\theta\sum_{t=h}^{s-1}X_t
-0.62\theta^2\sum_{t=h}^{s-1}\EE_t[X_t^2]
\right)
e^{\theta X_s-0.62\theta^2\EE_s[X_s^2]}
\right]\\
&=\exp\left(
\theta\sum_{t=h}^{s-1}X_t
-0.62\theta^2\sum_{t=h}^{s-1}\EE_t[X_t^2]
\right)
\EE_s\left[
e^{\theta X_s-0.62\theta^2\EE_s[X_s^2]}
\right]\\
&\leq\exp\left(
\theta\sum_{t=h}^{s-1}X_t
-0.62\theta^2\sum_{t=h}^{s-1}\EE_t[X_t^2]
\right).
\end{aligned}
\]
Thus, the process $\exp\left(
\theta\sum_{t=h}^{s-1}X_t
-0.62\theta^2\sum_{t=h}^{s-1}\EE_t[X_t^2]
\right),
\ \ h\leq s\leq n+1$, is a nonnegative supermartingale. At \(s=h\), both
sums are empty, so its initial value is one.

We now return to \eqref{eq:conditional-crossing-bound}.
Recall that replacing the original signed increments
by \(X_t\) preserves both sums in the exponent on
\(\mathcal E_1\). Therefore, whenever the event on
the left-hand side of \eqref{eq:conditional-crossing-bound}
occurs, there exists \(s\in\{h,\ldots,n+1\}\) such that
\[
\begin{aligned}
\sum_{t=h}^{s-1}X_t
=\sum_{t=h}^{s-1}\sigma(N_{t+1,j}-N_{t,j})\geq2z-\frac{z}{10\log(2d)},\ 
\sum_{t=h}^{s-1}\EE_t[X_t^2]=\sum_{t=h}^{s-1}\EE_t[(N_{t+1,j}-N_{t,j})^2]\leq\frac{32z^2}{507\log(2d)}.
\end{aligned}
\]
By our calculation at the beginning of this step,
taking \(\theta=19.5\log(2d)/z\), we obtain
\[
\begin{aligned}
\exp\left(
\theta\sum_{t=h}^{s-1}X_t
-0.62\theta^2\sum_{t=h}^{s-1}\EE_t[X_t^2]
\right)
&\geq\exp\left(
\theta\left(2z-\frac{z}{10\log(2d)}\right)
-0.62\theta^2\frac{32z^2}{507\log(2d)}
\right)\\
&=\exp\big(24.12\log(2d)-1.95\big).
\end{aligned}
\]
Thus, we have constructed a nonnegative supermartingale
that starts at one and reaches at least
\(\exp(24.12\log(2d)-1.95)\) whenever the event in
\eqref{eq:conditional-crossing-bound} occurs.
In the next step, we apply the optional stopping theorem
to this supermartingale to establish
\eqref{eq:conditional-crossing-bound}.

\emph{Step IV. Establishing
\eqref{eq:conditional-crossing-bound}.}

Recall from Step III that, for
\(\theta=19.5\log(2d)/z\), the exponential
supermartingale reaches at least
\(\exp(24.12\log(2d)-1.95)\) whenever the following
two inequalities hold simultaneously:
\[
\sum_{t=h}^{s-1}X_t
\geq2z-\frac{z}{10\log(2d)},\
\ \sum_{t=h}^{s-1}\EE_t[X_t^2]
\leq\frac{32z^2}{507\log(2d)}.
\]
To apply the optional stopping theorem, we stop the
supermartingale at the first time that both inequalities
hold. Specifically, define
\[
\nu=\inf\left\{
s\in\{h,\ldots,n+1\}:
\sum_{t=h}^{s-1}X_t
\geq2z-\frac{z}{10\log(2d)},\
\sum_{t=h}^{s-1}\EE_t[X_t^2]
\leq\frac{32z^2}{507\log(2d)}
\right\},
\]
where \(\inf\varnothing=\infty\).

By Step III, whenever the event on the left-hand side
of \eqref{eq:conditional-crossing-bound} occurs, there
exists \(s\in\{h,\ldots,n+1\}\) satisfying both
inequalities. Hence, \(\nu\leq s<\infty\), and therefore
\begin{align}\label{ineq:2}
&\PP_h\left(
\max_{h\leq s\leq n+1}
\sum_{t=h}^{s-1}\sigma(N_{t+1,j}-N_{t,j})
\geq2z-\frac{z}{10\log(2d)},\
\mathcal E_1\cap\mathcal E_2
\right)\leq\PP_h(\nu<\infty).
\end{align}
Consequently, to establish
\eqref{eq:conditional-crossing-bound},
it suffices to prove that
\begin{equation}
\label{eq:stopping-probability-bound}
\PP_h(\nu<\infty)
\leq\exp\big(1.95-24.12\log(2d)\big).
\end{equation}

We first verify that \(\nu\) is a stopping time.
For every \(h\leq s\leq n+1\), we have
\[
\begin{aligned}
\{\nu\leq s\}
=\bigcup_{\ell=h}^{s}
\left\{
\sum_{t=h}^{\ell-1}X_t
\geq2z-\frac{z}{10\log(2d)},\
\sum_{t=h}^{\ell-1}\EE_t[X_t^2]
\leq\frac{32z^2}{507\log(2d)}
\right\}.
\end{aligned}
\]
Since \(X_t\) is \(\cF_{t+1}\)-measurable and
\(\EE_t[X_t^2]\) is \(\cF_t\)-measurable,
both sums inside the union are
\(\cF_\ell\)-measurable. Moreover,
\(\cF_\ell\subseteq\cF_s\) for every \(\ell\leq s\).
It follows that
\(\{\nu\leq s\}\in\cF_s\).
Thus, \(\nu\) is a stopping time, and
\(\nu\wedge(n+1)\) is a bounded stopping time.

To establish \eqref{eq:stopping-probability-bound},
we derive an upper bound and a lower bound on the
conditional expectation of the exponential supermartingale
at time \(\nu\wedge(n+1)\).

Recall from Step III that the exponential supermartingale
starts at one at time \(h\). Since
\(h\leq\nu\wedge(n+1)\leq n+1\), applying the optional
stopping theorem, we obtain
\[
\EE_h\left[\exp\left(
\theta\sum_{t=h}^{(\nu\wedge(n+1))-1}X_t
-0.62\theta^2
\sum_{t=h}^{(\nu\wedge(n+1))-1}\EE_t[X_t^2]
\right)\right]\leq1.
\]

We next derive a lower bound on the same conditional
expectation. On the event \(\{\nu<\infty\}\), we have
\(\nu\wedge(n+1)=\nu\), and by the definition of \(\nu\),
\[
\sum_{t=h}^{\nu-1}X_t
\geq2z-\frac{z}{10\log(2d)},\
\ \sum_{t=h}^{\nu-1}\EE_t[X_t^2]
\leq\frac{32z^2}{507\log(2d)}.
\]
Therefore, by Step III, on the event
\(\{\nu<\infty\}\), we have
\[
\exp\left(
\theta\sum_{t=h}^{\nu-1}X_t
-0.62\theta^2\sum_{t=h}^{\nu-1}\EE_t[X_t^2]
\right)
\geq\exp\big(24.12\log(2d)-1.95\big).
\]
On the event \(\{\nu=\infty\}\), the exponential
supermartingale remains nonnegative.
Combining the two cases, we obtain
\[
\begin{aligned}
\exp\left(
\theta\sum_{t=h}^{(\nu\wedge(n+1))-1}X_t
-0.62\theta^2
\sum_{t=h}^{(\nu\wedge(n+1))-1}\EE_t[X_t^2]
\right)\geq\one_{\{\nu<\infty\}}
\exp\big(24.12\log(2d)-1.95\big).
\end{aligned}
\]

Taking conditional expectations given \(\cF_h\)
and combining the upper and lower bounds, we obtain
\[
\begin{aligned}
1
&\geq\EE_h\left[\exp\left(
\theta\sum_{t=h}^{(\nu\wedge(n+1))-1}X_t
-0.62\theta^2
\sum_{t=h}^{(\nu\wedge(n+1))-1}\EE_t[X_t^2]
\right)\right]\\
&\geq\EE_h\left[
\one_{\{\nu<\infty\}}
\exp\big(24.12\log(2d)-1.95\big)
\right]\\
&=\exp\big(24.12\log(2d)-1.95\big)
\EE_h\left[\one_{\{\nu<\infty\}}\right]=\exp\big(24.12\log(2d)-1.95\big)
\PP_h(\nu<\infty).
\end{aligned}
\]
Dividing both sides by
\(\exp(24.12\log(2d)-1.95)\), we obtain
\[
\PP_h(\nu<\infty)
\leq\exp\big(1.95-24.12\log(2d)\big),
\]
which establishes \eqref{eq:stopping-probability-bound}.
Consequently, combining this with \eqref{ineq:2}, we get
\[
\begin{aligned}
\PP_h\big(
\max_{h\leq s\leq n+1}
\sum_{t=h}^{s-1}\sigma(N_{t+1,j}-N_{t,j})
\geq2z-\frac{z}{10\log(2d)},
\mathcal E_1\cap\mathcal E_2
\big)\leq\exp(1.95-24.12\log(2d)).
\end{aligned}
\]
This completes the proof of
\eqref{eq:conditional-crossing-bound}. 
 
By Step III, \eqref{eq:conditional-crossing-bound}
implies \eqref{eq:coordinate-crossing-bound}.
As shown in Step II, applying the union bound over
the \(2d\) choices of \(j\) and \(\sigma\) establishes
\eqref{eq:fixed-crossing-bound}. Summing over all
\(h\in\{u+1,\ldots,n+1\}\) and adding
\(\PP_u(\mathcal E_1^c\cup\mathcal E_2^c)\)
then establishes \eqref{eq:recursive-tail-bound}.
Finally, by Step I, \eqref{eq:recursive-tail-bound}
implies \eqref{eq:app-maximal}, completing the proof
of Lemma~\ref{lem:martingale-maximal}.
\end{proof}

\begin{proof}[Proof of Lemma~\ref{lem:score-moment}]
Fix \(u\in[n]\) with \(\sum_{t=u}^n r_{t,i}>0\)
and condition on \(\cF_u\).
Recall that our goal is to establish
\eqref{eq:relative-moment}, i.e.,
\[
\EE_u\left[
\max_{u\leq s\leq n+1}\norm{Y_s-e_i}_\infty^m
\right]
\leq
\left(\frac{29}{60}\right)^m
\frac{
\EE_u\left[\sum_{t=u}^n
r_{t,i}\partial_{x_i}p_i(x_t)\right]
}{
\sum_{t=u}^n r_{t,i}
},
\]
where \(m=19\log(2k)\).

The main difficulty is that score updates to any of
the \(k\) arms can contribute to the fluctuations of
\(Y_t\), whereas the right-hand side of
\eqref{eq:relative-moment} depends only on the
reward-weighted sensitivity of arm \(i\)'s selection
probability to its own score.

To address this difficulty, we first establish the
following intermediate bound.
\[
\begin{aligned}
&3^m\EE_u\left[
\max_{u\leq s\leq n+1}\norm{Y_s-e_i}_\infty^m
\right]\\
\leq &k^{15/4}\EE_u\Biggl[
\biggl(
\underbrace{
\frac{b_i}{T}\sum_{t=u}^n
r_{t,i}\partial_{x_i}p_i(x_t)
}_{\text{Term I}}
+
\underbrace{
\frac1T\sum_{t=u}^n\sum_{j\neq i}
b_jr_{t,j}|\partial_{x_j}p_i(x_t)|
}_{\text{Term II}}
\biggr)^{5/2}
\Biggr]
+\underbrace{(2k\beta)^{m/2}}_{\text{Term III}}.
\end{aligned}
\]

In Step I, we establish the above inequality by applying
Lemma~\ref{lem:martingale-maximal} to the martingale
\(Y_t-e_i\). Term I can be directly bounded by the
reward-weighted sensitivity of arm \(i\) to its own score.
Indeed, since \(b_i\sum_{t=u}^n r_{t,i}\leq T\), we have
\[
\frac{b_i}{T}\sum_{t=u}^n
r_{t,i}\partial_{x_i}p_i(x_t)
\leq
\frac{\sum_{t=u}^n r_{t,i}\partial_{x_i}p_i(x_t)}
{\sum_{t=u}^n r_{t,i}}.
\]

In Step II, we bound Term II by exploiting the fact
that updates to competing arms decrease \(p_i\), whereas
updates to arm \(i\) increase \(p_i\). Specifically,
since \(p_i(x_{n+1})\geq0\), we have
\[
\begin{aligned}
&\sum_{t=u}^n\one_{\{I_t\neq i\}}
\big(p_i(x_t)-p_i(x_{t+1})\big)\leq p_i(x_u)+
\sum_{t=u}^n\one_{\{I_t=i\}}
\big(p_i(x_{t+1})-p_i(x_t)\big).
\end{aligned}
\]
Using Lemma~\ref{lem:one-step-stability}, we relate
the conditional expected change in \(p_i\) to the
partial derivatives appearing in Terms I and II.
We then apply the Azuma-Hoeffding inequality to
control the sum of martingale differences
\[
\sum_{t=u}^n
\bigl(p_i(x_{t+1})-\EE_t[p_i(x_{t+1})]\bigr),
\]
which, together with the bound on Term I, allows us
to bound the conditional \(5/2\)-moment of the sum
of Terms I and II.

In Step III, we bound Term III and the remaining
additive error from Step II. To this end, we establish
that, along every sample path, $\partial_{x_i}p_i(x_t)
\geq\frac12 k^{-3/2}(1+4\eta T)^{-5/2}$. 

We then use this lower bound to control both terms
by the reward-weighted sensitivity of arm \(i\) to
its own score and complete the proof of
\eqref{eq:relative-moment}.

\emph{Step I. Deriving the bound involving Terms I--III.}

Recall that we fix an arm \(i\in[k]\) and a round
\(u\in[n]\) with \(\sum_{t=u}^n r_{t,i}>0\).
In Lemma~\ref{lem:martingale-representation}, we
characterize the effect of perturbing arm \(i\)'s
score at the beginning of round \(u\) through the
martingale \((Y_t)_{t=u}^{n+1}\), initialized at
\(Y_u=e_i\), where \(e_i\) is the \(i\)-th standard
basis vector of \(\RR^k\).

To apply Lemma~\ref{lem:martingale-maximal}, we require
a martingale starting at zero. Taking \(d=k\) and
\(N_t=Y_t-e_i\), we have $N_u=Y_u-e_i=0$ and, for every \(u\leq t\leq n\), $\EE_t[N_{t+1}]
=\EE_t[Y_{t+1}]-e_i
=Y_t-e_i
=N_t$.

Hence, \((N_t)_{t=u}^{n+1}\) is a martingale starting
at zero.
By \eqref{eq:app-maximal}, to establish the bound
involving Terms I--III, we need to control the following
two quantities.
\[
\max_{u\leq t\leq n}
\operatorname*{ess\,sup}
\big(\norm{Y_{t+1}-Y_t}_\infty\mid\cF_t\big)
\ \ \text{and}\ \
\max_{j\in[k]}\sum_{t=u}^n
\EE_t[(Y_{t+1,j}-Y_{t,j})^2].
\]
The first bound will yield Term III, whereas the second
will yield Terms I and II.

Recall from Lemma~\ref{lem:martingale-representation}
that, since \(\nabla_xq_j(x_t)=\alpha\nabla_xp_j(x_t)\),
the increment in coordinate \(j\) satisfies
\[
Y_{t+1,j}-Y_{t,j}
=\one_{\{I_t=j\}}(1-2V_t)
\frac{2\eta\alpha b_jr_{t,j}}{q_{t,j}^2}
\dotp{\nabla_xp_j(x_t)}{Y_t}.
\]

We first verify that the above increment satisfies
the conditional distribution assumption in
Lemma~\ref{lem:martingale-maximal}.
Conditional on \(\cF_t\), the only random factors
in the above expression are \(\one_{\{I_t=j\}}\)
and \(1-2V_t\). Since
\[
\one_{\{I_t=j\}}\mid\cF_t
\sim\operatorname{Bernoulli}(q_{t,j}),\
\ 1-2V_t\sim\operatorname{Unif}[-1,1],
\]
and these two random variables are conditionally
independent given \(\cF_t\), the conditional distribution
of \(Y_{t+1,j}-Y_{t,j}\) is a mixture of a point mass
at zero and a uniform distribution centered at zero,
with weights \(1-q_{t,j}\) and \(q_{t,j}\), respectively.

We next bound
\[
\max_{u\leq t\leq n}
\operatorname*{ess\,sup}
\big(\norm{Y_{t+1}-Y_t}_\infty\mid\cF_t\big).
\]
Since \(\one_{\{I_t=j\}}|1-2V_t|\leq1\), we have
\[
\begin{aligned}
\norm{Y_{t+1}-Y_t}_\infty
&=\max_{j\in[k]}|Y_{t+1,j}-Y_{t,j}|=\max_{j\in[k]}
\one_{\{I_t=j\}}|1-2V_t|
\frac{2\eta\alpha b_jr_{t,j}}{q_{t,j}^2}
\left|\dotp{\nabla_xp_j(x_t)}{Y_t}\right|   \\
&\leq\max_{j\in[k]}
\frac{2\eta\alpha b_jr_{t,j}}{q_{t,j}^2}
\left|\dotp{\nabla_xp_j(x_t)}{Y_t}\right|.
\end{aligned}
\]
Since the right-hand side is \(\cF_t\)-measurable,
taking the conditional essential supremum on both
sides yields
\[
\operatorname*{ess\,sup}
\big(\norm{Y_{t+1}-Y_t}_\infty\mid\cF_t\big)
\leq\max_{j\in[k]}
\frac{2\eta\alpha b_jr_{t,j}}{q_{t,j}^2}
\left|\dotp{\nabla_xp_j(x_t)}{Y_t}\right|.
\]

To bound the inner product in the preceding inequality,
we decompose \(Y_t=e_i+(Y_t-e_i)\).
By H\"older's inequality, we have
\[
\begin{aligned}
\left|\dotp{\nabla_x p_j(x_t)}{Y_t}\right|
&=\left|\dotp{\nabla_x p_j(x_t)}{e_i}
+\dotp{\nabla_x p_j(x_t)}{Y_t-e_i}\right|\\
&=\left|\partial_{x_i}p_j(x_t)
+\dotp{\nabla_x p_j(x_t)}{Y_t-e_i}\right|\leq|\partial_{x_i}p_j(x_t)|
+\norm{\nabla_x p_j(x_t)}_1\norm{Y_t-e_i}_\infty.
\end{aligned}
\]
By \eqref{eq:selection-gradient}, \eqref{eq:gradient-norm},
and \eqref{eq:inverse-curvature}, we have
\[
\begin{aligned}
|\partial_{x_i}p_j(x_t)|
&\leq\frac{1}{\phi''(p_{t,j})}
\leq p_{t,j}^{3/2},\ 
\norm{\nabla_x p_j(x_t)}_1=2\partial_{x_j}p_j(x_t)
\leq\frac{2}{\phi''(p_{t,j})}
\leq2p_{t,j}^{3/2}.
\end{aligned}
\]
Substituting these two bounds into the preceding
inequality, we obtain
\[
\begin{aligned}
\left|\dotp{\nabla_x p_j(x_t)}{Y_t}\right|
&\leq p_{t,j}^{3/2}
+2p_{t,j}^{3/2}\norm{Y_t-e_i}_\infty=p_{t,j}^{3/2}
\left(1+2\norm{Y_t-e_i}_\infty\right).
\end{aligned}
\]
We now return to the conditional essential supremum
of the martingale increment.
Using the above inequality, \(b_jr_{t,j}\leq1\),
and \(q_{t,j}=\alpha p_{t,j}+\beta\), we obtain
\[
\begin{aligned}
&\operatorname*{ess\,sup}
\big(\norm{Y_{t+1}-Y_t}_\infty\mid\cF_t\big)\leq\max_{j\in[k]}
\frac{2\eta\alpha b_jr_{t,j}}{q_{t,j}^2}
\left|\dotp{\nabla_x p_j(x_t)}{Y_t}\right|\leq\max_{j\in[k]}
\frac{2\eta\alpha b_jr_{t,j}p_{t,j}^{3/2}}{q_{t,j}^2}
\left(1+2\norm{Y_t-e_i}_\infty\right)\\
&\leq2\eta\alpha
\max_{j\in[k]}
\frac{p_{t,j}^{3/2}}{(\alpha p_{t,j}+\beta)^2}
\left(1+2\norm{Y_t-e_i}_\infty\right)\leq2\eta\alpha
\left(\max_{v\geq0}
\frac{v^{3/2}}{(\alpha v+\beta)^2}\right)
\left(1+2\norm{Y_t-e_i}_\infty\right).
\end{aligned}
\]

To evaluate the maximum, observe that for \(v>0\),
\[
\begin{aligned}
\frac{d}{dv}\frac{v^{3/2}}{(\alpha v+\beta)^2}
&=\frac{3\sqrt{v}}{2(\alpha v+\beta)^2}
-\frac{2\alpha v^{3/2}}{(\alpha v+\beta)^3}=\frac{\sqrt v(3\beta-\alpha v)}
{2(\alpha v+\beta)^3}.
\end{aligned}
\]
The derivative changes sign from positive to negative
at \(v=3\beta/\alpha\). Therefore,
\[
\begin{aligned}
2\eta\alpha\max_{v\geq0}
\frac{v^{3/2}}{(\alpha v+\beta)^2}
&=2\eta\alpha
\frac{(3\beta/\alpha)^{3/2}}{(4\beta)^2}=\frac{3\sqrt{3}}{8}
\frac{\eta}{\sqrt{\alpha\beta}}.
\end{aligned}
\]
Recall that our choice of \(\eta\) and \(\beta\)
satisfies
\[
\begin{aligned}
\eta=\frac{\eta_0}{\sqrt{T\log(2k)}}=\frac{\eta_0\sqrt{k}}{\log(2k)}
\sqrt{\frac{\log(2k)}{kT}}=\frac{\eta_0\sqrt{k}\beta}{\log(2k)}.
\end{aligned}
\]
Substituting this identity and using
\(3\sqrt{3}/8<0.65\), we obtain
\[
\begin{aligned}
\operatorname*{ess\,sup}
\big(\norm{Y_{t+1}-Y_t}_\infty\mid\cF_t\big)\leq&\frac{3\sqrt{3}}{8}
\frac{\eta}{\sqrt{\alpha\beta}}
\left(1+2\norm{Y_t-e_i}_\infty\right)\\
=&\frac{3\sqrt{3}}{8}
\frac{\eta_0}{\log(2k)}
\sqrt{\frac{k\beta}{\alpha}}
\left(1+2\norm{Y_t-e_i}_\infty\right)\leq\frac{0.65\eta_0}{\log(2k)}
\sqrt{\frac{k\beta}{\alpha}}
\left(1+2\norm{Y_t-e_i}_\infty\right).
\end{aligned}
\]
Since \(\alpha\geq1/2\) and \(k\beta\leq1/2\),
we have $\sqrt{\frac{k\beta}{\alpha}}
\leq\sqrt{2k\beta}\leq1$.

Taking the maximum over \(u\leq t\leq n\)
and multiplying both sides by \(\log(2k)/0.65\),
we obtain the desired bound on the first quantity
in \eqref{eq:app-maximal},
\begin{equation}
\label{eq:app-jump}
\begin{aligned}
&\frac{\log(2k)}{0.65}\max_{u\leq t\leq n}
\operatorname*{ess\,sup}
\big(\norm{Y_{t+1}-Y_t}_\infty\mid\cF_t\big)\leq\eta_0\sqrt{\frac{k\beta}{\alpha}}
\left(1+2\max_{u\leq t\leq n}
\norm{Y_t-e_i}_\infty\right)\\
&=\eta_0\left(
\sqrt{\frac{k\beta}{\alpha}}
+2\sqrt{\frac{k\beta}{\alpha}}
\max_{u\leq t\leq n}\norm{Y_t-e_i}_\infty
\right)\leq\eta_0\left(
\sqrt{2k\beta}
+2\max_{u\leq s\leq n+1}\norm{Y_s-e_i}_\infty
\right).
\end{aligned}
\end{equation}

To verify the bounded-increment assumption of
Lemma~\ref{lem:martingale-maximal}, recall from the
proof of Lemma~\ref{lem:martingale-representation}
that $\norm{Y_t}_\infty
\leq\left(1+\frac{4\eta}{\beta^2}\right)^{t-u}$.
Since \(t+1-u\leq T\), we have
\[
\begin{aligned}
\norm{Y_{t+1}-Y_t}_\infty
&\leq\norm{Y_{t+1}}_\infty+\norm{Y_t}_\infty\leq\left(1+\frac{4\eta}{\beta^2}\right)^{t+1-u}
+\left(1+\frac{4\eta}{\beta^2}\right)^{t-u}\leq2\left(1+\frac{4\eta}{\beta^2}\right)^T.
\end{aligned}
\]
We have now verified all the assumptions of
Lemma~\ref{lem:martingale-maximal} and established
in \eqref{eq:app-jump} that
\[
\begin{aligned}
&\frac{\log(2k)}{0.65}\max_{u\leq t\leq n}
\operatorname*{ess\,sup}
\big(\norm{Y_{t+1}-Y_t}_\infty\mid\cF_t\big)\leq\eta_0\left(
\sqrt{2k\beta}
+2\max_{u\leq s\leq n+1}\norm{Y_s-e_i}_\infty
\right).
\end{aligned}
\]
In particular, raising the exploration component
\(\sqrt{2k\beta}\) to the \(m\)-th power yields
\((2k\beta)^{m/2}\), which is precisely Term III.
To complete Step I, it remains to bound the cumulative
conditional variance $\max_{j\in[k]}\sum_{t=u}^n
\EE_t[(Y_{t+1,j}-Y_{t,j})^2]$ in terms of Terms I and II and subsequently apply
Lemma~\ref{lem:martingale-maximal}.

Fix \(j\in[k]\). We first compute the conditional
second moment of the martingale increment in
coordinate \(j\). Recall that
\[
Y_{t+1,j}-Y_{t,j}
=\one_{\{I_t=j\}}(1-2V_t)
\frac{2\eta\alpha b_jr_{t,j}}{q_{t,j}^2}
\dotp{\nabla_xp_j(x_t)}{Y_t}.
\]
Since \(V_t\) is independent of \(\cF_t\) and \(I_t\),
we have
\[
\begin{aligned}
\EE_t\left[\one_{\{I_t=j\}}(1-2V_t)^2\right]
&=\EE_t\left[\one_{\{I_t=j\}}\right]
\EE\left[(1-2V_t)^2\right]=q_{t,j}\int_0^1(1-2v)^2\ dv=\frac{q_{t,j}}{3}.
\end{aligned}
\]
Therefore,
\[
\begin{aligned}
&\EE_t[(Y_{t+1,j}-Y_{t,j})^2]=\frac{4\eta^2\alpha^2b_j^2r_{t,j}^2}{q_{t,j}^4}
\dotp{\nabla_xp_j(x_t)}{Y_t}^2
\EE_t\left[\one_{\{I_t=j\}}(1-2V_t)^2\right]=\frac{4\eta^2\alpha^2b_j^2r_{t,j}^2}{3q_{t,j}^3}
\dotp{\nabla_xp_j(x_t)}{Y_t}^2.
\end{aligned}
\]
Taking square roots on both sides yields $\EE_t[(Y_{t+1,j}-Y_{t,j})^2]^{1/2}
=\frac{2\eta\alpha b_jr_{t,j}}
{\sqrt{3}q_{t,j}^{3/2}}
\left|\dotp{\nabla_xp_j(x_t)}{Y_t}\right|$.

To relate the conditional second moment to Terms I
and II, we use the symmetry of the Jacobian in
\eqref{eq:selection-gradient}, which implies that $\partial_{x_i}p_j(x_t)=\partial_{x_j}p_i(x_t)$.

Decomposing \(Y_t=e_i+(Y_t-e_i)\) and applying
H\"older's inequality, we obtain
\[
\begin{aligned}
\left|\dotp{\nabla_xp_j(x_t)}{Y_t}\right|
&\leq|\partial_{x_i}p_j(x_t)|
+\norm{\nabla_xp_j(x_t)}_1
\norm{Y_t-e_i}_\infty\\
&=|\partial_{x_j}p_i(x_t)|
+2\partial_{x_j}p_j(x_t)
\norm{Y_t-e_i}_\infty\leq|\partial_{x_j}p_i(x_t)|
+\frac{2\norm{Y_t-e_i}_\infty}
{\phi''(p_{t,j})},
\end{aligned}
\]
where the equality follows from
\eqref{eq:gradient-norm} and the last inequality
follows from \eqref{eq:selection-gradient}.

Substituting the upper bound on
\(\left|\dotp{\nabla_xp_j(x_t)}{Y_t}\right|\)
into the expression for
\(\EE_t[(Y_{t+1,j}-Y_{t,j})^2]^{1/2}\)
and applying \(b_jr_{t,j}\leq1\) only to the term
involving \(\norm{Y_t-e_i}_\infty\), we obtain
\[
\begin{aligned}
\EE_t[(Y_{t+1,j}-Y_{t,j})^2]^{1/2}&\leq\frac{2\eta\alpha b_jr_{t,j}}
{\sqrt{3}q_{t,j}^{3/2}}
\left(
|\partial_{x_j}p_i(x_t)|
+\frac{2\norm{Y_t-e_i}_\infty}
{\phi''(p_{t,j})}
\right)\\&\leq\frac{2\eta}{\sqrt{3}}
\left(
\frac{\alpha b_jr_{t,j}|\partial_{x_j}p_i(x_t)|}
{q_{t,j}^{3/2}}
+
\frac{2\alpha\norm{Y_t-e_i}_\infty}
{q_{t,j}^{3/2}\phi''(p_{t,j})}
\right).
\end{aligned}
\]
For the fixed coordinate \(j\), the square root of the
cumulative conditional variance is the Euclidean norm of
the conditional standard deviations over \(t=u,\ldots,n\).
Applying the triangle inequality to the two terms in the
preceding bound, we obtain
\[
\begin{aligned}
\frac{\sqrt{3}}{2\eta}
\left(\sum_{t=u}^n\EE_t[(Y_{t+1,j}-Y_{t,j})^2]\right)^{1/2}&\leq\left[\sum_{t=u}^n\left(
\frac{\alpha b_jr_{t,j}|\partial_{x_j}p_i(x_t)|}
{q_{t,j}^{3/2}}
+\frac{2\alpha\norm{Y_t-e_i}_\infty}
{q_{t,j}^{3/2}\phi''(p_{t,j})}
\right)^2\right]^{1/2}\\
&\leq\left(\sum_{t=u}^n
\frac{\alpha^2(b_jr_{t,j}|\partial_{x_j}p_i(x_t)|)^2}
{q_{t,j}^3}\right)^{1/2}
+2\left(\sum_{t=u}^n
\frac{\alpha^2\norm{Y_t-e_i}_\infty^2}
{q_{t,j}^3\phi''(p_{t,j})^2}\right)^{1/2}.
\end{aligned}
\]

We first bound the sum involving \(\norm{Y_t-e_i}_\infty\).
By \eqref{eq:inverse-curvature},
\(1/\phi''(p_{t,j})\leq p_{t,j}^{3/2}\).
Since \(q_{t,j}\geq\alpha p_{t,j}\) and \(\alpha\geq1/2\),
$\frac{\alpha^2}{q_{t,j}^3\phi''(p_{t,j})^2}
\leq\frac{\alpha^2p_{t,j}^3}{(\alpha p_{t,j})^3}
=\frac1\alpha\leq2$. It follows that
\[
\begin{aligned}
2\left(\sum_{t=u}^n
\frac{\alpha^2\norm{Y_t-e_i}_\infty^2}
{q_{t,j}^3\phi''(p_{t,j})^2}\right)^{1/2}
&\leq2\left(2\sum_{t=u}^n\norm{Y_t-e_i}_\infty^2\right)^{1/2}\leq2\sqrt{2T}\max_{u\leq s\leq n+1}\norm{Y_s-e_i}_\infty,
\end{aligned}
\]
where the last inequality uses \(n-u+1\leq T\).

We next bound the sum involving
\(b_jr_{t,j}|\partial_{x_j}p_i(x_t)|\).
By \eqref{eq:selection-gradient} and \(b_jr_{t,j}\leq1\),
\[
b_jr_{t,j}|\partial_{x_j}p_i(x_t)|
\leq|\partial_{x_j}p_i(x_t)|
=|\partial_{x_i}p_j(x_t)|
\leq\frac1{\phi''(p_{t,j})}.
\]
Thus, for every \(t\), $$\frac{\alpha^2(b_jr_{t,j}|\partial_{x_j}p_i(x_t)|)^2}
{q_{t,j}^3}
\leq\frac{\alpha^2}{q_{t,j}^3\phi''(p_{t,j})^2}
\leq2.$$

This uniform bound loses the dependence on
\(b_jr_{t,j}|\partial_{x_j}p_i(x_t)|\) needed for Terms I
and II. To retain this dependence, we use the second bound
\(1/\phi''(p_{t,j})\leq k^{1/6}p_{t,j}^{5/3}\)
from \eqref{eq:inverse-curvature}.
Since \(q_{t,j}^3\geq\alpha^3p_{t,j}^3\) and
\((5/3)(9/5)=3\), raising the inverse curvature bound
to the power \(9/5\) produces the factor \(p_{t,j}^3\)
needed to cancel the denominator.
Using \(2=1/5+9/5\), we obtain
\[
\begin{aligned}
\frac{\alpha^2(b_jr_{t,j}|\partial_{x_j}p_i(x_t)|)^2}
{q_{t,j}^3}&=(b_jr_{t,j}|\partial_{x_j}p_i(x_t)|)^{1/5}
\frac{\alpha^2(b_jr_{t,j}|\partial_{x_j}p_i(x_t)|)^{9/5}}
{q_{t,j}^3}\\
&\leq(b_jr_{t,j}|\partial_{x_j}p_i(x_t)|)^{1/5}
\frac{\alpha^2(k^{1/6}p_{t,j}^{5/3})^{9/5}}
{(\alpha p_{t,j})^3}\\
&=\frac{k^{3/10}}{\alpha}
(b_jr_{t,j}|\partial_{x_j}p_i(x_t)|)^{1/5}\leq2k^{3/10}
(b_jr_{t,j}|\partial_{x_j}p_i(x_t)|)^{1/5}.
\end{aligned}
\]

Summing over \(t\) and dividing by \(T\), we obtain
\[
\begin{aligned}
\frac1T\sum_{t=u}^n
\frac{\alpha^2(b_jr_{t,j}|\partial_{x_j}p_i(x_t)|)^2}
{q_{t,j}^3}\leq\frac{2k^{3/10}}{T}\sum_{t=u}^n
(b_jr_{t,j}|\partial_{x_j}p_i(x_t)|)^{1/5}\leq2k^{3/10}\left(
\frac1T\sum_{t=u}^n b_jr_{t,j}|\partial_{x_j}p_i(x_t)|
\right)^{1/5}.
\end{aligned}
\]
The last inequality follows from Jensen's inequality
for the concave function \(v^{1/5}\), after adding
\(T-(n-u+1)\) zeros to the sum.

Alternatively, summing the uniform bound of \(2\) over
\(t\) and dividing by \(T\), we obtain
\[
\frac1T\sum_{t=u}^n
\frac{\alpha^2(b_jr_{t,j}|\partial_{x_j}p_i(x_t)|)^2}
{q_{t,j}^3}
\leq\frac{2(n-u+1)}{T}\leq2.
\]
Taking the smaller of the two bounds, multiplying by
\(T\), and taking square roots, we obtain
\[
\begin{aligned}
&\left(\sum_{t=u}^n
\frac{\alpha^2(b_jr_{t,j}|\partial_{x_j}p_i(x_t)|)^2}
{q_{t,j}^3}\right)^{1/2}\leq\sqrt{2T}\min\left\{1,k^{3/20}\left(
\frac1T\sum_{t=u}^n b_jr_{t,j}|\partial_{x_j}p_i(x_t)|
\right)^{1/10}\right\}.
\end{aligned}
\]

Substituting both estimates into the bound on the
cumulative conditional variance, we obtain
\[
\begin{aligned}
&\left(\sum_{t=u}^n\EE_t[(Y_{t+1,j}-Y_{t,j})^2]\right)^{1/2}\\
&\leq\frac{2\eta\sqrt{2T}}{\sqrt{3}}
\Biggl[
\min\left\{1,k^{3/20}\left(
\frac1T\sum_{t=u}^n b_jr_{t,j}|\partial_{x_j}p_i(x_t)|
\right)^{1/10}\right\}
+2\max_{u\leq s\leq n+1}\norm{Y_s-e_i}_\infty
\Biggr].
\end{aligned}
\]
Since every summand is nonnegative,
\[
\max_{j\in[k]}\frac1T\sum_{t=u}^n
b_jr_{t,j}|\partial_{x_j}p_i(x_t)|
\leq\frac1T\sum_{t=u}^n\sum_{j=1}^k
b_jr_{t,j}|\partial_{x_j}p_i(x_t)|.
\]
The right-hand side equals the sum of Terms I and II
because \(\partial_{x_i}p_i(x_t)\geq0\).
Taking the maximum over \(j\), multiplying by
\(\sqrt{3\log(2k)/8}\), and using $\sqrt{\frac{3\log(2k)}8}\frac{2\eta\sqrt{2T}}{\sqrt3}
=\eta\sqrt{T\log(2k)}=\eta_0$, we obtain
\begin{equation}
\label{eq:app-variation}
\begin{aligned}
&\left(\frac{3\log(2k)}8\max_{j\in[k]}
\sum_{t=u}^n\EE_t[(Y_{t+1,j}-Y_{t,j})^2]\right)^{1/2}\\
&\leq\eta_0\min\left\{1,k^{3/20}
\left(\frac1T\sum_{t=u}^n\sum_{j=1}^k
b_jr_{t,j}|\partial_{x_j}p_i(x_t)|\right)^{1/10}\right\}
+2\eta_0\max_{u\leq s\leq n+1}\norm{Y_s-e_i}_\infty.
\end{aligned}
\end{equation}
We now apply Lemma~\ref{lem:martingale-maximal} with
\(d=k\) and \(N_t=Y_t-e_i\).
Observe that the upper bounds in \eqref{eq:app-jump}
and \eqref{eq:app-variation} share the additive term $2\eta_0\max_{u\leq s\leq n+1}\norm{Y_s-e_i}_\infty.$

We can therefore take this term outside the maximum
in \eqref{eq:app-maximal}. Recalling that
\[
\frac1T\sum_{t=u}^n\sum_{j=1}^k
b_jr_{t,j}|\partial_{x_j}p_i(x_t)|
=\text{Term I}+\text{Term II},
\]
and substituting \eqref{eq:app-jump} and
\eqref{eq:app-variation} into \eqref{eq:app-maximal},
we obtain
\[
\begin{aligned}
&\EE_u\left[
\max_{u\leq s\leq n+1}\norm{Y_s-e_i}_\infty^m
\right]^{1/m}\\
&\leq 20\eta_0\EE_u\left[
\Bigl(2\max_{u\leq s\leq n+1}\norm{Y_s-e_i}_\infty
+\max\bigl\{\sqrt{2k\beta},
\min\{1,k^{3/20}(\text{Term I}+\text{Term II})^{1/10}\}
\bigr\}\Bigr)^m
\right]^{1/m}.
\end{aligned}
\]

To move the maximum deviation to the left-hand side,
we first separate the two summands using the conditional
\(L^m\) triangle inequality. We obtain
\[
\begin{aligned}
&\EE_u\left[
\max_{u\leq s\leq n+1}\norm{Y_s-e_i}_\infty^m
\right]^{1/m}\\
\leq& 40\eta_0\EE_u\left[
\max_{u\leq s\leq n+1}\norm{Y_s-e_i}_\infty^m
\right]^{\frac1m}+20\eta_0\EE_u\left[
\max\bigl\{\sqrt{2k\beta},
\min\{1,k^{3/20}(\text{Term I}+\text{Term II})^{1/10}\}
\bigr\}^m\right]^{\frac1m}.
\end{aligned}
\]
Subtracting the first term on the right-hand side from
both sides and dividing by \(20\eta_0>0\), we obtain
\[
\begin{aligned}
&\frac{1-40\eta_0}{20\eta_0}
\EE_u\left[
\max_{u\leq s\leq n+1}\norm{Y_s-e_i}_\infty^m
\right]^{1/m}\leq\EE_u\left[
\max\bigl\{\sqrt{2k\beta},
\min\{1,k^{3/20}(\text{Term I}+\text{Term II})^{1/10}\}
\bigr\}^m\right]^{1/m}.
\end{aligned}
\]
Since \(0<\eta_0\leq1/100\), $\frac{1-40\eta_0}{20\eta_0}
=\frac{1}{20\eta_0}-2
\geq 5-2=3$.

Replacing the coefficient on the left-hand side by
its lower bound of \(3\) and raising both sides to
the power \(m\), we obtain
\[
\begin{aligned}
3^m\EE_u\left[
\max_{u\leq s\leq n+1}\norm{Y_s-e_i}_\infty^m
\right]&\leq\EE_u\left[
\max\bigl\{\sqrt{2k\beta},
\min\{1,k^{3/20}(\text{Term I}+\text{Term II})^{1/10}\}
\bigr\}^m\right]\\
&=\EE_u\left[
\max\bigl\{(2k\beta)^{m/2},
\min\{1,k^{3/20}(\text{Term I}+\text{Term II})^{1/10}\}^m
\bigr\}\right]\\
&\leq (2k\beta)^{m/2}
+\EE_u\left[
\min\{1,k^{3/20}(\text{Term I}+\text{Term II})^{1/10}\}^m
\right],
\end{aligned}
\]
where the last inequality follows from the fact that
the maximum of two nonnegative numbers is at most
their sum. The first term is exactly Term III.

It remains to bound the conditional expectation by
\(k^{15/4}\EE_u[(\text{Term I}+\text{Term II})^{5/2}]\).
Recall that the uniform bound established above ensures
that
\[
0\leq
\min\{1,k^{3/20}(\text{Term I}+\text{Term II})^{1/10}\}
\leq1.
\]
Since \(m=19\log(2k)\geq19\log4>25\), decreasing the
exponent from \(m\) to \(25\) gives an upper bound.
We choose \(25\) because \(25/10=5/2\). Specifically,
\[
\begin{aligned}
&\min\{1,k^{3/20}(\text{Term I}+\text{Term II})^{1/10}\}^m\leq\min\{1,k^{3/20}(\text{Term I}+\text{Term II})^{1/10}\}^{25}\\
\leq&\bigl(k^{3/20}
(\text{Term I}+\text{Term II})^{1/10}\bigr)^{25}=k^{(3/20)\cdot25}
(\text{Term I}+\text{Term II})^{25/10}=k^{\frac{15}{4}}(\text{Term I}+\text{Term II})^{\frac52}.
\end{aligned}
\]
Taking conditional expectations given \(\cF_u\) and
substituting into the preceding moment bound, we obtain
\begin{equation}
\label{eq:app-reduction}
\begin{aligned}
3^m\EE_u\left[
\max_{u\leq s\leq n+1}\norm{Y_s-e_i}_\infty^m
\right]&\leq k^{15/4}\EE_u\left[
(\text{Term I}+\text{Term II})^{5/2}
\right]+\text{Term III}\\
&=k^{15/4}\EE_u\left[
\left(\frac1T\sum_{t=u}^n\sum_{j=1}^k
b_jr_{t,j}|\partial_{x_j}p_i(x_t)|\right)^{5/2}
\right]+(2k\beta)^{m/2}.
\end{aligned}
\end{equation}
This establishes the desired inequality in Step I.

\emph{Step II. Bounding Terms I and II.}

We first bound the conditional \(5/2\)-moment of Term I.
By Lemma~\ref{lem:selection-sensitivity},
\[
0\leq\partial_{x_i}p_i(x_t)
\leq\frac{1}{\phi''(p_{t,i})}
\leq p_{t,i}^{3/2}\leq1.
\]
Since \(b_i\in[0,1]\) and
\(0<\sum_{t=u}^n r_{t,i}\leq T\), we have
\[
\begin{aligned}
(\text{Term I})^{5/2}
&=\left(
\frac{b_i}{T}\sum_{t=u}^n
r_{t,i}\partial_{x_i}p_i(x_t)
\right)^{5/2}=\left(\frac{b_i\sum_{t=u}^n r_{t,i}}{T}\right)^{5/2}
\left(
\frac{\sum_{t=u}^n r_{t,i}\partial_{x_i}p_i(x_t)}
{\sum_{t=u}^n r_{t,i}}
\right)^{5/2}\\
&\leq\left(
\frac{\sum_{t=u}^n r_{t,i}\partial_{x_i}p_i(x_t)}
{\sum_{t=u}^n r_{t,i}}
\right)^{5/2}\leq
\frac{\sum_{t=u}^n r_{t,i}\partial_{x_i}p_i(x_t)}
{\sum_{t=u}^n r_{t,i}},
\end{aligned}
\]
where the last inequality follows from the fact that
the reward-weighted average of
\(\partial_{x_i}p_i(x_t)\) belongs to \([0,1]\).
Taking conditional expectations given \(\cF_u\) and
recalling that the reward table is fixed, we obtain
\begin{equation}
\label{eq:app-term-I}
\EE_u\left[(\text{Term I})^{5/2}\right]
\leq
\frac{\EE_u\left[
\sum_{t=u}^n r_{t,i}\partial_{x_i}p_i(x_t)
\right]}
{\sum_{t=u}^n r_{t,i}}.
\end{equation}

We next bound Term II in terms of Term I.
To compare the decrease in \(p_i\) due to competing arms
with the increase due to arm \(i\), we first compute
the change in \(p_i\) in round \(t\).

Since only \(\widehat g_{t,I_t}\) can be nonzero and
\(0\leq\eta\widehat g_{t,j}\leq2\eta/q_{t,j}\) by
Lemma~\ref{lem:randomized-estimator}, we have
\[
\begin{aligned}
\frac{p_i(x_{t+1})-p_i(x_t)}{\eta}
&=\frac1\eta\sum_{j=1}^k\int_0^{\eta\widehat g_{t,j}}
\partial_{x_j}p_i(x_t+s e_j)\ ds\leq1.05\widehat g_{t,i}\partial_{x_i}p_i(x_t)
-0.95\sum_{j\neq i}\widehat g_{t,j}|\partial_{x_j}p_i(x_t)|.
\end{aligned}
\]
The inequality follows from Lemma~\ref{lem:one-step-stability}
with \(\eta_0\leq1/100\). For \(j\neq i\), the derivative
is negative, so the lower bound on its magnitude gives
\(\partial_{x_j}p_i(x_t+s e_j)
\leq-0.95|\partial_{x_j}p_i(x_t)|\).

Since \(x_t\) is \(\cF_t\)-measurable and
\(\EE_t[\widehat g_{t,j}]=b_jr_{t,j}\) by
Lemma~\ref{lem:randomized-estimator}, taking conditional
expectations given \(\cF_t\) yields
\[
\frac{\EE_t[p_i(x_{t+1})]-p_i(x_t)}{\eta}
\leq1.05b_ir_{t,i}\partial_{x_i}p_i(x_t)
-0.95\sum_{j\neq i}b_jr_{t,j}|\partial_{x_j}p_i(x_t)|.
\]
Multiplying by \(\eta\), summing over \(t=u,\ldots,n\),
and moving the sum over \(j\neq i\) to the left-hand side,
we obtain
\[
\begin{aligned}
0.95\eta T\cdot\text{Term II}
&\leq1.05\eta T\cdot\text{Term I}
+\sum_{t=u}^n\bigl(p_i(x_t)-\EE_t[p_i(x_{t+1})]\bigr)\\
&=1.05\eta T\cdot\text{Term I}
+\sum_{t=u}^n\bigl(p_i(x_t)-p_i(x_{t+1})\bigr)+\sum_{t=u}^n\bigl(p_i(x_{t+1})-\EE_t[p_i(x_{t+1})]\bigr)\\
&=1.05\eta T\cdot\text{Term I}
+p_i(x_u)-p_i(x_{n+1})+\sum_{t=u}^n\bigl(p_i(x_{t+1})-\EE_t[p_i(x_{t+1})]\bigr).
\end{aligned}
\]
Adding \(0.95\eta T\cdot\text{Term I}\) to both sides
and using \(p_i(x_u)-p_i(x_{n+1})\leq1\), we obtain
\begin{equation}
\label{eq:app-term-II}
\begin{aligned}
&0.95\eta T(\text{Term I}+\text{Term II})\leq2\eta T\cdot\text{Term I}+1
+\left|\sum_{t=u}^n
\bigl(p_i(x_{t+1})-\EE_t[p_i(x_{t+1})]\bigr)\right|.
\end{aligned}
\end{equation}

To bound the conditional \(5/2\)-moment of the last sum,
we first bound the change in \(p_i\) in a single round.
By \eqref{eq:selection-gradient} and
\eqref{eq:inverse-curvature},
\[
|\partial_{x_j}p_i(x)|
=|\partial_{x_i}p_j(x)|
\leq\frac1{\phi''(p_j(x))}
\leq p_j(x).
\]
On \(\{I_t=j\}\), Lemma~\ref{lem:randomized-estimator}
gives \(0\leq\eta\widehat g_{t,j}\leq2\eta/q_{t,j}\).
Since \(\eta_0\leq1/100\), Lemma~\ref{lem:one-step-stability}
implies that
\[
p_j(x_t+s e_j)\leq1.02p_{t,j}
\ \text{for every }0\leq s\leq\eta\widehat g_{t,j}.
\]
Consequently,
\[
\begin{aligned}
|p_i(x_{t+1})-p_i(x_t)|
=&\left|\int_0^{\eta\widehat g_{t,j}}
\partial_{x_j}p_i(x_t+s e_j)\ ds\right|\leq\int_0^{\eta\widehat g_{t,j}}p_j(x_t+s e_j)\ ds\\
\leq&1.02\eta\widehat g_{t,j}p_{t,j}\leq2.04\eta\frac{p_{t,j}}{q_{t,j}}
\leq4.08\eta\leq4.2\eta,
\end{aligned}
\]
where \(q_{t,j}\geq p_{t,j}/2\).

Conditional on \(\cF_t\), \(p_i(x_{t+1})\) lies in
\([p_i(x_t)-4.2\eta,p_i(x_t)+4.2\eta]\).
Subtracting \(\EE_t[p_i(x_{t+1})]\) preserves the interval
length \(8.4\eta\) and gives a martingale difference.
Since \(n-u+1\leq T\), the conditional Azuma–Hoeffding inequality for increments with bounded conditional ranges gives,
for every \(z>0\),
\[
\PP_u\left(
\left|\sum_{t=u}^n
\bigl(p_i(x_{t+1})-\EE_t[p_i(x_{t+1})]\bigr)\right|
\geq z\right)
\leq2\exp\left(-\frac{2z^2}{(8.4\eta)^2T}\right).
\]
Integrating this tail bound against \(4z^3\ dz\) and
substituting \(v=2z^2/((8.4\eta)^2T)\), we obtain
\[
\begin{aligned}
&\EE_u\left[\left|\sum_{t=u}^n
\bigl(p_i(x_{t+1})-\EE_t[p_i(x_{t+1})]\bigr)\right|^4\right]\\
&\leq8\int_0^\infty z^3
\exp\left(-\frac{2z^2}{(8.4\eta)^2T}\right)\ dz
=(8.4\eta)^4T^2\int_0^\infty v e^{-v}\ dv
=(8.4\eta\sqrt T)^4.
\end{aligned}
\]

Applying the conditional \(L^{5/2}\) triangle inequality
to \eqref{eq:app-term-II} and bounding the conditional
\(L^{5/2}\) norm of the sum by its conditional \(L^4\)
norm, we obtain
\[
\begin{aligned}
&0.95\eta T\EE_u\left[
(\text{Term I}+\text{Term II})^{\frac52}\right]^{\frac25}\leq2\eta T\EE_u[(\text{Term I})^{\frac52}]^{\frac25}
+1 +\EE_u\big[\big|\sum_{t=u}^n
(p_i(x_{t+1})-\EE_t[p_i(x_{t+1})])\big|^4\big]^{\frac14}\\
&\leq2\eta T\EE_u[(\text{Term I})^{5/2}]^{2/5}
+1+8.4\eta\sqrt T.
\end{aligned}
\]
Dividing by \(0.95\eta T\) and using \eqref{eq:app-term-I}
gives
\[
\begin{aligned}
&\EE_u\left[(\text{Term I}+\text{Term II})^{5/2}\right]^{2/5}\leq\frac{2}{0.95}\left(
\frac{\EE_u[\sum_{t=u}^n r_{t,i}\partial_{x_i}p_i(x_t)]}
{\sum_{t=u}^n r_{t,i}}\right)^{2/5}
+\frac{1+8.4\eta\sqrt T}{0.95\eta T}.
\end{aligned}
\]
For \(\eta T>1\), we use
\[
\frac{2}{0.95}<2.2,\
\frac{1+8.4\eta\sqrt T}{0.95}
=\frac{1+8.4\eta_0/\sqrt{\log(2k)}}{0.95}
\leq\frac{1+8.4/(100\sqrt{\log4})}{0.95}<1.2.
\]
For \(\eta T\leq1\), the bound
\(|\partial_{x_j}p_i(x_t)|\leq p_{t,j}\) gives
\[
\text{Term I}+\text{Term II}
=\frac1T\sum_{t=u}^n\sum_{j=1}^k
b_jr_{t,j}|\partial_{x_j}p_i(x_t)|
\leq\frac1T\sum_{t=u}^n\sum_{j=1}^k p_{t,j}
=\frac{n-u+1}{T}\leq1.
\]
Thus the conditional \(L^{5/2}\) norm is at most one
when \(\eta T\leq1\). Combining the two cases, we obtain
\begin{equation}
\label{eq:app-sensitivity}
\begin{aligned}
&\EE_u\left[(\text{Term I}+\text{Term II})^{5/2}\right]^{2/5}\leq2.2\left(
\frac{\EE_u[\sum_{t=u}^n r_{t,i}\partial_{x_i}p_i(x_t)]}
{\sum_{t=u}^n r_{t,i}}\right)^{2/5}
+1.2\min\{1,(\eta T)^{-1}\}.
\end{aligned}
\end{equation}

\emph{Step III. Bounding Term III and the remaining error
in Step II.}

Recall that our goal is to establish
\eqref{eq:relative-moment}. By \eqref{eq:app-reduction},
it suffices to show that
\[
\begin{aligned}
&k^{15/4}\EE_u\left[
(\text{Term I}+\text{Term II})^{5/2}
\right]+\text{Term III}\leq1.45^m
\frac{\EE_u\left[
\sum_{t=u}^n r_{t,i}\partial_{x_i}p_i(x_t)
\right]}
{\sum_{t=u}^n r_{t,i}},
\end{aligned}
\]
since \(1.45/3=29/60\).

In view of \eqref{eq:app-sensitivity}, it remains to
bound the additive error
\(1.2\min\{1,(\eta T)^{-1}\}\)
and \(\text{Term III}=(2k\beta)^{m/2}\)
in terms of the reward-weighted average sensitivity
of arm \(i\).

To this end, we first establish that, for every
\(t\in[T]\),
\begin{equation}
\label{eq:app-sensitivity-lower}
\partial_{x_i}p_i(x_t)
\geq\frac12 k^{-3/2}(1+4\eta T)^{-5/2}.
\end{equation}
If this is true, multiplying both sides of
\eqref{eq:app-sensitivity-lower} by \(r_{t,i}\),
summing over \(t=u,\ldots,n\), and taking conditional
expectations given \(\cF_u\), we would then obtain
\begin{equation}
\label{eq:app-average-sensitivity-lower}
\frac{\EE_u\left[
\sum_{t=u}^n r_{t,i}\partial_{x_i}p_i(x_t)
\right]}
{\sum_{t=u}^n r_{t,i}}
\geq\frac12 k^{-3/2}(1+4\eta T)^{-5/2}.
\end{equation}
We will use \eqref{eq:app-average-sensitivity-lower}
to bound both remaining terms.

We now prove \eqref{eq:app-sensitivity-lower}.
By Lemma~\ref{lem:selection-sensitivity}, we have
\[
\begin{aligned}
\partial_{x_i}p_i(x_t)
&=\frac1{\phi''(p_{t,i})}
\left(
1-\frac{1/\phi''(p_{t,i})}
{\sum_{j=1}^k1/\phi''(p_{t,j})}
\right)=\frac{
\frac1{\phi''(p_{t,i})}
\sum_{j\neq i}\frac1{\phi''(p_{t,j})}
}{
\frac1{\phi''(p_{t,i})}
+\sum_{j\neq i}\frac1{\phi''(p_{t,j})}
}\\
&\geq\frac12\min\left\{
\frac1{\phi''(p_{t,i})},
\sum_{j\neq i}\frac1{\phi''(p_{t,j})}
\right\}\geq\frac12\min_{\ell\in[k]}
\frac1{\phi''(p_{t,\ell})},
\end{aligned}
\]
where the first inequality follows from bounding the
denominator by twice the larger of its two summands,
and the second inequality follows from \(k\geq2\).

Therefore, to establish \eqref{eq:app-sensitivity-lower},
it suffices to show that, for every \(\ell\in[k]\),
\[
\frac1{\phi''(p_{t,\ell})}
\geq k^{-3/2}(1+4\eta T)^{-5/2}.
\]
Recall from \eqref{eq:inverse-curvature} that
\(1/\phi''(v)\) is increasing in \(v\) and satisfies $\frac1{\phi''(v)}=k^{1/6}v^{5/3}
\ \text{for }0<v\leq1/k$.
Since \(k^{-1}(1+4\eta T)^{-3/2}\leq1/k\), we have
\[
\begin{aligned}
\frac1{\phi''(k^{-1}(1+4\eta T)^{-3/2})}=k^{1/6}
\left(k^{-1}(1+4\eta T)^{-3/2}\right)^{5/3}=k^{-3/2}(1+4\eta T)^{-5/2}.
\end{aligned}
\]
Hence, it suffices to establish that
\begin{equation}
\label{eq:app-probability-lower}
p_{t,\ell}\geq k^{-1}(1+4\eta T)^{-3/2}
\end{equation}
for every \(t\in[T]\) and \(\ell\in[k]\).

By algebra, we see that
\eqref{eq:app-probability-lower} is equivalent to $p_{t,\ell}^{-2/3}
\leq k^{2/3}(1+4\eta T)$.

Since \(x_1=0\), the symmetry of the regularizer and
the uniqueness of the FTRL solution imply that
\(p_{1,\ell}=1/k\). Consequently,
\[
\begin{aligned}
p_{t,\ell}^{-2/3}
&=p_{1,\ell}^{-2/3}
+\sum_{\tau=1}^{t-1}
\left(p_{\tau+1,\ell}^{-2/3}
-p_{\tau,\ell}^{-2/3}\right)=k^{2/3}
+\sum_{\tau=1}^{t-1}
\left(p_{\tau+1,\ell}^{-2/3}
-p_{\tau,\ell}^{-2/3}\right).
\end{aligned}
\]
It therefore suffices to prove that, for every
\(t\in[T]\) and \(\ell\in[k]\),
\begin{equation}
\label{eq:app-one-step-probability}
p_{t+1,\ell}^{-2/3}-p_{t,\ell}^{-2/3}
\leq4\eta k^{2/3}.
\end{equation}
Indeed, substituting \eqref{eq:app-one-step-probability}
into the preceding identity gives
\[
p_{t,\ell}^{-2/3}
\leq k^{2/3}+4\eta k^{2/3}(t-1)
\leq k^{2/3}(1+4\eta T),
\]
which establishes \eqref{eq:app-probability-lower}
and hence \eqref{eq:app-sensitivity-lower}.

We now prove \eqref{eq:app-one-step-probability}.
Fix \(t\in[T]\) and \(\ell\in[k]\).
On the event \(\{I_t=j\}\), the score update satisfies
\(x_{t+1}=x_t+\eta\widehat g_{t,j}e_j\).
By the fundamental theorem of calculus,
\[
p_{t+1,\ell}^{-2/3}-p_{t,\ell}^{-2/3}
=\int_0^{\eta\widehat g_{t,j}}
\frac{d}{ds}p_\ell(x_t+s e_j)^{-2/3}\ ds.
\]
By Lemma~\ref{lem:randomized-estimator} and
\(q_{t,j}\geq p_{t,j}/2\), we have $0\leq\eta\widehat g_{t,j}
\leq\frac{2\eta}{q_{t,j}}
\leq\frac{4\eta}{p_{t,j}}$.

Therefore, to establish \eqref{eq:app-one-step-probability},
it suffices to show that
\begin{equation}
\label{eq:app-probability-derivative}
\frac{d}{ds}p_\ell(x_t+s e_j)^{-2/3}
\leq k^{2/3}p_{t,j}
\ \text{for every }0\leq s\leq\frac{2\eta}{q_{t,j}}.
\end{equation}

By the chain rule and \eqref{eq:selection-gradient},
\[
\begin{aligned}
\frac{d}{ds}p_\ell(x_t+s e_j)^{-2/3}&=-\frac23p_\ell(x_t+s e_j)^{-5/3}
\partial_{x_j}p_\ell(x_t+s e_j)\\
&=\frac23
\frac{p_\ell(x_t+s e_j)^{-5/3}}
{\phi''(p_\ell(x_t+s e_j))}
\left(
\frac{1/\phi''(p_j(x_t+s e_j))}
{\sum_{h=1}^k1/\phi''(p_h(x_t+s e_j))}
-\one_{\{\ell=j\}}
\right)\\
&\leq\frac23
\frac{p_\ell(x_t+s e_j)^{-5/3}}
{\phi''(p_\ell(x_t+s e_j))}
\frac{1/\phi''(p_j(x_t+s e_j))}
{\sum_{h=1}^k1/\phi''(p_h(x_t+s e_j))}.
\end{aligned}
\]
Recall from \eqref{eq:inverse-curvature} that, for every
\(v\in(0,1)\), $\frac{v^{-5/3}}{\phi''(v)}
=\min\{k^{1/6},v^{-1/6}\}\leq k^{1/6},
\ \frac1{\phi''(v)}\leq v^{3/2}\leq v$.

Substituting these two bounds into the preceding
inequality, we obtain
\[
\frac{d}{ds}p_\ell(x_t+s e_j)^{-2/3}
\leq\frac23 k^{1/6}
\frac{p_j(x_t+s e_j)}
{\sum_{h=1}^k1/\phi''(p_h(x_t+s e_j))}.
\]

To bound the denominator from below, we first show
that, for every \(v\geq0\), $\min\{v^{\frac53},v^{\frac32}\}\geq v-\frac14$.

Indeed, if \(0\leq v\leq1\), then we have $\min\{v^{5/3},v^{3/2}\}
=v^{5/3}\geq v^2
=\left(v-\frac12\right)^2+v-\frac14
\geq v-\frac14$.

If \(v\geq1\), then we have $\min\{v^{5/3},v^{3/2}\}
=v^{3/2}\geq v\geq v-\frac14$.

Consequently, by \eqref{eq:inverse-curvature}, for every
\(x\in\RR^k\), we have
\[
\begin{aligned}
\sum_{h=1}^k\frac1{\phi''(p_h(x))}
&=\sum_{h=1}^k
\min\left\{k^{1/6}p_h(x)^{5/3},p_h(x)^{3/2}\right\}=k^{-3/2}\sum_{h=1}^k
\min\left\{(kp_h(x))^{5/3},(kp_h(x))^{3/2}\right\}\\
&\geq k^{-3/2}\sum_{h=1}^k
\left(kp_h(x)-\frac14\right)=k^{-3/2}\left(k-\frac{k}{4}\right)
=\frac{3}{4\sqrt{k}},
\end{aligned}
\]
where the last equality uses
\(\sum_{h=1}^k p_h(x)=1\).

Applying this lower bound at \(x=x_t+s e_j\) and
using Lemma~\ref{lem:one-step-stability}, we obtain
\[
\begin{aligned}
\frac{d}{ds}p_\ell(x_t+s e_j)^{-2/3}
&\leq\frac23 k^{1/6}
\frac{p_j(x_t+s e_j)}
{\sum_{h=1}^k1/\phi''(p_h(x_t+s e_j))}\leq\frac23 k^{1/6}\frac{4\sqrt{k}}3
p_j(x_t+s e_j)\\
&=\frac89 k^{2/3}p_j(x_t+s e_j)\leq\frac89 k^{2/3}\cdot1.02p_{t,j}\leq k^{2/3}p_{t,j},
\end{aligned}
\]
which proves \eqref{eq:app-probability-derivative}.
Integrating both sides of
\eqref{eq:app-probability-derivative} over
\(s\in[0,\eta\widehat g_{t,j}]\), we obtain
\[
\begin{aligned}
p_{t+1,\ell}^{-2/3}-p_{t,\ell}^{-2/3}
&=\int_0^{\eta\widehat g_{t,j}}
\frac{d}{ds}p_\ell(x_t+s e_j)^{-2/3}\ ds\leq\int_0^{\eta\widehat g_{t,j}}
k^{2/3}p_{t,j}\ ds\leq k^{2/3}p_{t,j}\frac{4\eta}{p_{t,j}}=4\eta k^{2/3}.
\end{aligned}
\]
This proves \eqref{eq:app-one-step-probability}
and hence establishes
\eqref{eq:app-probability-lower},
\eqref{eq:app-sensitivity-lower}, and
\eqref{eq:app-average-sensitivity-lower}.

To bound the error in \eqref{eq:app-sensitivity} and
Term III, we raise \eqref{eq:app-average-sensitivity-lower}
to the power \(2/5\) and rearrange to obtain $$\frac{1}{1+4\eta T}
\leq 2^{2/5}k^{3/5}
\left(
\frac{\EE_u[\sum_{t=u}^n r_{t,i}\partial_{x_i}p_i(x_t)]}
{\sum_{t=u}^n r_{t,i}}
\right)^{2/5}.$$ Since \(1+4\eta T\leq5\max\{1,\eta T\}\), we have $1.2\min\{1,(\eta T)^{-1}\}
=\frac{1.2}{\max\{1,\eta T\}}
\leq\frac{6}{1+4\eta T}$. For Term III, recall that \(2k\beta\leq1\),
\(m\geq5\), and \(k\beta\eta T=\eta_0\sqrt{k}\).
Hence
\[
(\text{Term III})^{2/5}
=(2k\beta)^{m/5}\leq2k\beta
=\frac{2k\beta+8\eta_0\sqrt{k}}{1+4\eta T}
\leq\frac{1+0.08\sqrt{k}}{1+4\eta T}
\leq\frac{\sqrt{k}}{1+4\eta T},
\]
where we used \(\eta_0\leq1/100\) and \(k\geq2\).

To apply \eqref{eq:app-sensitivity}, we take the
\(2/5\) power of the sum in \eqref{eq:app-reduction}.
By subadditivity of \(v\mapsto v^{2/5}\) on
\([0,\infty)\) and the bounds above, we obtain
\[
\begin{aligned}
&\left(k^{15/4}\EE_u[(\text{Term I}+\text{Term II})^{5/2}]
+\text{Term III}\right)^{2/5}\leq k^{3/2}\EE_u[(\text{Term I}+\text{Term II})^{5/2}]^{2/5}
+(\text{Term III})^{2/5}\\
\leq& 2.2k^{3/2}\left(
\frac{\EE_u[\sum_{t=u}^n r_{t,i}\partial_{x_i}p_i(x_t)]}
{\sum_{t=u}^n r_{t,i}}\right)^{2/5}
+\frac{6k^{3/2}+\sqrt{k}}{1+4\eta T}\\
\leq& k^{3/2}\left(2.2+6.5\cdot2^{2/5}k^{3/5}\right)
\left(
\frac{\EE_u[\sum_{t=u}^n r_{t,i}\partial_{x_i}p_i(x_t)]}
{\sum_{t=u}^n r_{t,i}}\right)^{2/5}\leq 11k^{21/10}\left(
\frac{\EE_u[\sum_{t=u}^n r_{t,i}\partial_{x_i}p_i(x_t)]}
{\sum_{t=u}^n r_{t,i}}\right)^{2/5},
\end{aligned}
\]
where we used \(6+1/k\leq6.5\) and
\(2.2+6.5\cdot2^{2/5}<11\).

Raising the last bound to the power \(5/2\) and
using \eqref{eq:app-reduction}, we obtain
\[
\EE_u\left[\max_{u\leq s\leq n+1}
\norm{Y_s-e_i}_\infty^m\right]
\leq\frac{11^{5/2}k^{21/4}}{3^m}
\frac{\EE_u[\sum_{t=u}^n r_{t,i}\partial_{x_i}p_i(x_t)]}
{\sum_{t=u}^n r_{t,i}}.
\]
Finally, since \(m=19\log(2k)\),
\(19\log(1.45)>21/4\), and \(k\geq2\),
\[
\frac{1.45^m}{k^{21/4}}
=2^{19\log(1.45)}k^{19\log(1.45)-21/4}
\geq\frac{1.45^{19\log4}}{2^{21/4}}
>405>11^{5/2}.
\]
Thus \(11^{5/2}k^{21/4}/3^m\leq(1.45/3)^m=(29/60)^m\),
which proves \eqref{eq:relative-moment}.
\end{proof}
\end{document}